\pdfoutput=1
\documentclass[letterpaper,twocolumn,10pt]{article}
\usepackage{paperstyle}

\usepackage{fix-cm}
\usepackage{nicefrac}
\usepackage{siunitx}
\usepackage{array,framed}
\usepackage{booktabs}
\usepackage{
  color,
  float,
  epsfig,
  wrapfig,
  graphics,
  graphicx,
  subcaption
}
\usepackage{enumitem}
\usepackage{textcomp}
\usepackage{setspace}
\usepackage{latexsym,fancyhdr,url}
\usepackage{graphics}
\usepackage{xparse} %
\usepackage{xspace}
\usepackage{multirow}
\usepackage{csvsimple}
\usepackage{balance}
\usepackage{algorithm}
\usepackage{algpseudocode}
\algnewcommand{\ForOneLine}[2]{
  \State \algorithmicfor\ #1\ \algorithmicdo\ #2\ \textbf{end for}
}
\algnewcommand{\IfOneLine}[2]{
  \State \algorithmicif\ #1\ \algorithmicthen\ #2\ \textbf{end if}
}
\algnewcommand{\IfThenElseOL}[3]{
  \State \algorithmicif\ #1\ \algorithmicthen\ #2\ \algorithmicelse\ #3\ \textbf{end if}
}
\algrenewcommand\algorithmicrequire{\textbf{Input:}}
\algrenewcommand\algorithmicensure{\textbf{Output:}}
\usepackage{adjustbox}
\usepackage{
  tikz,
  pgfplots,
  pgfplotstable
}
\usepackage{hyperref}
\usetikzlibrary{
  shapes.geometric,
  arrows,
  external,
  pgfplots.groupplots,
  matrix
}
\pgfplotsset{compat=1.9}
\usepackage{mathtools,}

\DeclareMathAlphabet{\mathcal}{OMS}{cmsy}{m}{n}
\DeclareGraphicsExtensions{%
    .png,.PNG,%
    .pdf,.PDF,%
    .jpg,.mps,.jpeg,.jbig2,.jb2,.JPG,.JPEG,.JBIG2,.JB2}
\usepackage{amsthm}
\theoremstyle{plain}
\newtheorem{theorem}{Theorem}[section]
\newtheorem{lemma}[theorem]{Lemma}
\newtheorem{corollary}[theorem]{Corollary}
\newtheorem{proposition}[theorem]{Proposition}
\theoremstyle{definition}
\newtheorem{definition}[theorem]{Definition}

\newtheorem{remark}[theorem]{Remark}
\theoremstyle{plain}
\usepackage{xparse}
\newcommand{\bnm}{\begin{newmath}}
\newcommand{\enm}{\end{newmath}}

\newcommand{\bea}{\begin{eqnarray*}}%
\newcommand{\eea}{\end{eqnarray*}}%

\newcommand{\bne}{\begin{newequation}}
\newcommand{\ene}{\end{newequation}}

\newcommand{\bal}{\begin{newalign}}
\newcommand{\eal}{\end{newalign}}

\newenvironment{newalign}{\begin{align}%
\setlength{\abovedisplayskip}{4pt}%
\setlength{\belowdisplayskip}{4pt}%
\setlength{\abovedisplayshortskip}{6pt}%
\setlength{\belowdisplayshortskip}{6pt} }{\end{align}}

\newenvironment{newmath}{\begin{displaymath}%
\setlength{\abovedisplayskip}{4pt}%
\setlength{\belowdisplayskip}{4pt}%
\setlength{\abovedisplayshortskip}{6pt}%
\setlength{\belowdisplayshortskip}{6pt} }{\end{displaymath}}

\newenvironment{newequation}{\begin{equation}%
\setlength{\abovedisplayskip}{4pt}%
\setlength{\belowdisplayskip}{4pt}%
\setlength{\abovedisplayshortskip}{6pt}%
\setlength{\belowdisplayshortskip}{6pt} }{\end{equation}}

\newcounter{ctr}

\newcounter{mytable}
\def\mytable{\begin{centering}\refstepcounter{mytable}}
\def\endmytable{\end{centering}}

\newcounter{myfig}
\def\myfig{\begin{centering}\refstepcounter{myfig}}
\def\endmyfig{\end{centering}}

\newlength{\saveparindent}
\newlength{\saveparskip}
\newcommand{\E}{{\rm I\kern-.3em E}}

\def\negl{\mathsf{negl}}

\renewcommand{\eqref}[1]{\mbox{Equation~(\ref{#1})}}

\renewcommand{\u}{\ensuremath{u}}

\def \part {part}

\def \adv {{\mathcal A}}

\def \ext {{\sf ext}}

\renewcommand{\paragraph}[1]{\vspace*{6pt}\noindent\textbf{#1}\;}

\def \blackslug{\hbox{\hskip 1pt \vrule width 4pt height 8pt
    depth 1.5pt \hskip 1pt}}
\def \qed{\quad\blackslug\lower 8.5pt\null\par}

\newcommand\ignore[1]{}

\DeclareMathSymbol{\mlq}{\mathord}{operators}{``}
\DeclareMathSymbol{\mrq}{\mathord}{operators}{`'}

\newcommand{\rhf}[2]{R_{f, \gamma}}

\DeclareDocumentCommand{\edist}{o o}{
  \ensuremath{
    \IfNoValueTF{#1}{{d}}{{\sf d}(#1,#2)}
  }
}

\newcommand{\mathcmd}[1]{\ensuremath{#1}\xspace} %

\newcommand{\olrk}[1]{\ifx\nursymbol#1\else\!\!\mskip4.5mu plus 0.5mu\left(\mskip0.5mu plus0.5mu #1\mskip1.5mu plus0.5mu \right)\fi}

\newcommand{\x}{\mathcmd{x}}

\NewDocumentCommand{\indseq}{ O{1} O{r} }{{#1}\ldots {#2}}

\newcommand{\tool}{\textsf{NeedProof}\xspace}

\usepackage[lambda, advantage, operators, sets, adversary, landau, probability, notions, logic, ff, mm, primitives, events, complexity, oracles, asymptotics, keys]{cryptocode}

\usepackage{xcolor}
\usepackage[textwidth=120pt]{todonotes}

\newcommand{\prot}{\ensuremath{\mathsf{P}}\xspace}
\newcommand{\advan}[2]{\ensuremath{\mathsf{Adv}^{\textnormal{#1}}_{#2}}\xspace}

\newcommand{\experiment}[3]{\ensuremath{\mathsf{Exp}^{\MakeLowercase{\mathrm{#1}}}_{#3}({#2})}\xspace}

\usepackage{cleveref}
\crefname{assumption}{assumption}{assumptions}
\Crefname{assumption}{Assumption}{Assumptions}
\crefname{claim}{claim}{claims}
\Crefname{claim}{Claim}{Claims}
\crefname{fact}{fact}{facts}
\Crefname{fact}{Fact}{Facts}
\crefname{observation}{observation}{observations}
\Crefname{observation}{Observation}{Observations}
\crefname{definition}{definition}{definitions}
\Crefname{definition}{Definition}{Definitions}
\crefname{theorem}{theorem}{theorems}
\Crefname{theorem}{Theorem}{Theorems}
\crefname{lemma}{lemma}{lemmas}
\Crefname{lemma}{Lemma}{Lemmas}
\crefname{proposition}{proposition}{propositions}
\Crefname{proposition}{Proposition}{Propositions}
\crefname{corollary}{corollary}{corollaries}
\Crefname{corollary}{Corollary}{Corollaries}
\crefname{example}{example}{examples}
\Crefname{example}{Example}{Examples}
\crefname{remark}{remark}{remarks}
\Crefname{remark}{Remark}{Remarks}
\newcommand{\apppromptheader}[1]{%
    \colorbox[rgb]{0.23,0.34,0.60}{%
        \parbox[c][2.2em][c]{\dimexpr\linewidth-2\fboxsep\relax}{%
            \hspace{0.55em}\color{white}\large\bfseries #1%
        }%
    }%
}
\newcommand{\apppromptfield}[2]{%
    \noindent\textbf{#1} #2\par
}
\newcommand{\leakage}{\mathcal{L}}
\begin{document}

\date{}
\title{\Large \bf Verifiable Disclosure Necessity for\\
  Tool-Using Agents via Zero-Knowledge Proofs}

\author{
{\rm Mohammad M Maheri$^{1}$ \quad Alberto Centelles Hidalgo$^{1}$ \quad Hamed Haddadi$^{2}$ \quad Alex Davidson$^{3}$}\\
$^{1}$Imperial College London \quad $^{2}$University of Oxford\\
$^{3}$LASIGE, Faculdade de Ci\^encias, Universidade de Lisboa
}

\maketitle

\begin{abstract}
Large language model (LLM) agents decide which of a user's private
attributes flow to which tool and for what purpose. When an agent
over-requests because of reasoning errors, hallucinated dependencies,
or adversarial tool metadata, the user cannot verify that the disclosure
was necessary. Performing that check directly would expose the provider's
proprietary workflow and enlarge its attack surface. This leaves a central
requirement of contextual integrity unverifiable.

We present \tool, which makes disclosure necessity provable without
revealing the workflow. The agent registers a commitment to its workflow
graph once. Before a disclosure, it proves in zero knowledge that the
attributes already disclosed cannot reach the declared goal, the requested
set makes the goal reachable, and removing any requested attribute makes it
unreachable again. A request that could be shrunk therefore has no valid
proof. The graph's private dependencies and activation
route remain hidden, and the guarantee holds against a malicious prover
relative to the registered graph.

\tool combines typed AND/OR activation with a fixpoint certificate for
negative claims, avoiding assumptions about graph depth. Its sparse argument
registers edges as one-hot addresses and evaluates adjacency virtually through
sum-check, so prover work follows the live-edge list and activation state
rather than a dense adjacency matrix, and it grows with the number of
activation rounds and the largest in-degree. On one M3 Max thread, the clear prover
handles a hidden-graph clause over $262$K vertices in $24$ seconds with
$74$\,ms verification and scales to $16.8$M vertices. On $4{,}096$- and
$16{,}384$-vertex graphs, \tool generates complete zero-knowledge proofs
$51\times$ and $67\times$ faster, respectively, than a statement-matched Halo2 circuit on the same
graphs. On TMDB and UltraTool, the decision reaches
$0.979$ and $0.933$ $F_1$ with no privacy-harmful over-request, while LLM
planners over-request on $15$--$45\%$ of cases. Its decisions remain unchanged
under the evaluated tool-metadata poisoning. On UltraTool, the evaluated
request-rewriting attacks induce no privacy-harmful over-request but reduce
utility: the share of insufficient disclosures that are wrongly accepted as
sufficient rises from $14.4\%$ to at most $18.8\%$.
\end{abstract}

\section{Introduction}
Large language model (LLM) agents increasingly mediate between
users and complex digital ecosystems, pairing natural-language
reasoning with external tools and APIs~\cite{NeurIPS:SCGNY23,NeurIPS:YJWLYNP24}. Their utility comes not
from the model alone but from selecting tools, deciding when to
invoke them, and choosing which arguments to pass. This tool-centric
design also makes the LLM a privacy-critical decision maker: it
governs what user information is collected, which tool receives it,
and for what purpose~\cite{FCSC:QDWCWYXW25}. Because LLMs are imperfect and easily misled, an agent
may request or disclose more information than the task requires due
to reasoning errors, hallucinated dependencies, prompt ambiguity, or
adversarial manipulation such as prompt injection through retrieved
content or tool metadata~\cite{shi2025prompt,ACMCS:HeZYLZY26}.
Such over-disclosure violates \emph{contextual integrity}~\cite{nissenbaum2004privacy}:
the principle that information flows are appropriate only when
the right information is shared with the right recipient under
the right transmission conditions and for the right purpose. For
agentic systems, contextual integrity therefore demands more than
task completion: an agent should disclose only the user attributes the request strictly requires.

\paragraph{Our work.} We construct \tool, a framework for proving disclosure necessity
over a private workflow graph~\cite{goldreich1994definitions}. Before an
attribute is released, the agent proves that the declared goal is unreachable
from the attributes already disclosed and reachable after adding the requested
attribute. The proof is relative to a graph that is committed at
registration and can be audited through the roles of
\Cref{sec:problem-setting} and the layers of
\Cref{app:graph-integrity}. It certifies request-local structural necessity on
that graph: the request cannot be shrunk given what the user has disclosed. It
does not certify that the graph is authentic, that the instance reflects the
user's prompt, that the request is globally minimal, or that the later
execution follows the certified route. The verifier learns the clause outcome and the leakage profile, not the graph's dependencies or the witness route.

Proving the planner's full computation is too costly for this decision point, since GPU-accelerated proofs of LLM inference still take minutes at practical model sizes~\cite{sun2024zkllm}. \tool instead exploits workflow sparsity. Chunked one-hot edge addresses and Shout~\cite{setty2026twist,thaler2025sumcheck}, a sum-check argument for lookups into a committed table, replace dense adjacency, and every claim reduces to one opening of Dory~\cite{lee2021dory}, a polynomial commitment without trusted setup. NovaBlindFold, our transport built on Nova-style folding~\cite{kothapalli2022nova,kothapalli2024hypernova}, provides the measured zero-knowledge path (\Cref{sec:technical-overview}).

\paragraph{Contributions.}
\begin{itemize}
    \item \textbf{Disclosure necessity as a provable statement.} We define
    necessity of a requested attribute set on a committed workflow graph
    under synchronous AND/OR activation: one reachability clause plus one
    non-reachability clause per requested attribute, so a padded request
    has no proof (\Cref{sec:problem-setting,subsec:ci-on-zkp-graph}).

    \item \textbf{A sparse argument over a registered private graph.} A
    Shout-style sum-check evaluates adjacency virtually from once-registered
    one-hot edge addresses, and a fixpoint certificate settles the negative
    clauses without assuming a bound on the graph's depth. One clause costs
    the prover $O(dT+RKN)$, which is linear in $T$ for fixed address width
    plus an $O(RKN)$ activation term that grows with the round budget $R$
    and with the count alphabet $K$, set by the largest in-degree. It requires no dense adjacency
    commitment and no per-query restriction commitment
    (\Cref{subsec:zkp-generation-on-sparse}).

    \item \textbf{A bounded-memory prover with a scoped zero-knowledge
    transport.} Factors keep their native sizes and every evaluation claim
    ends in one Dory opening. NovaBlindFold hides the transcript under an
    explicit leakage profile while preserving the clear core's knowledge
    soundness. We prove completeness, knowledge soundness, and honest-verifier
    zero knowledge under the stated transport assumptions
    (\Cref{subsec:security-guarantees}).

    \item \textbf{Evaluation on both axes.} The clear core proves a clause
    over $262$K vertices in $24$\,s and scales to $16.8$M vertices. At
    $n=12$ and $n=14$, the two sizes measured for both systems, its clear
    online prover is $91$--$155\times$ faster than the statement-matched
    Halo2/IPA baseline, and its complete zero-knowledge prover path is
    $51$--$67\times$ faster. On
    TMDB and UltraTool the decision reaches $0.979$ and $0.933$ $F_1$ with
    no privacy-harmful over-request. It does not move under the evaluated
    tool-metadata poisoning. On UltraTool, the evaluated request rewriting
    induces no privacy-harmful over-request while raising the share of
    insufficient disclosures wrongly accepted as sufficient
    ($\mathrm{UnderFail}$) from $0.144$ to at most $0.188$
    (\Cref{sec:eval-zk,subsec:eval-ml}).
\end{itemize}

\begin{figure}[t]
    \centering
    \includegraphics[width=0.9\linewidth]{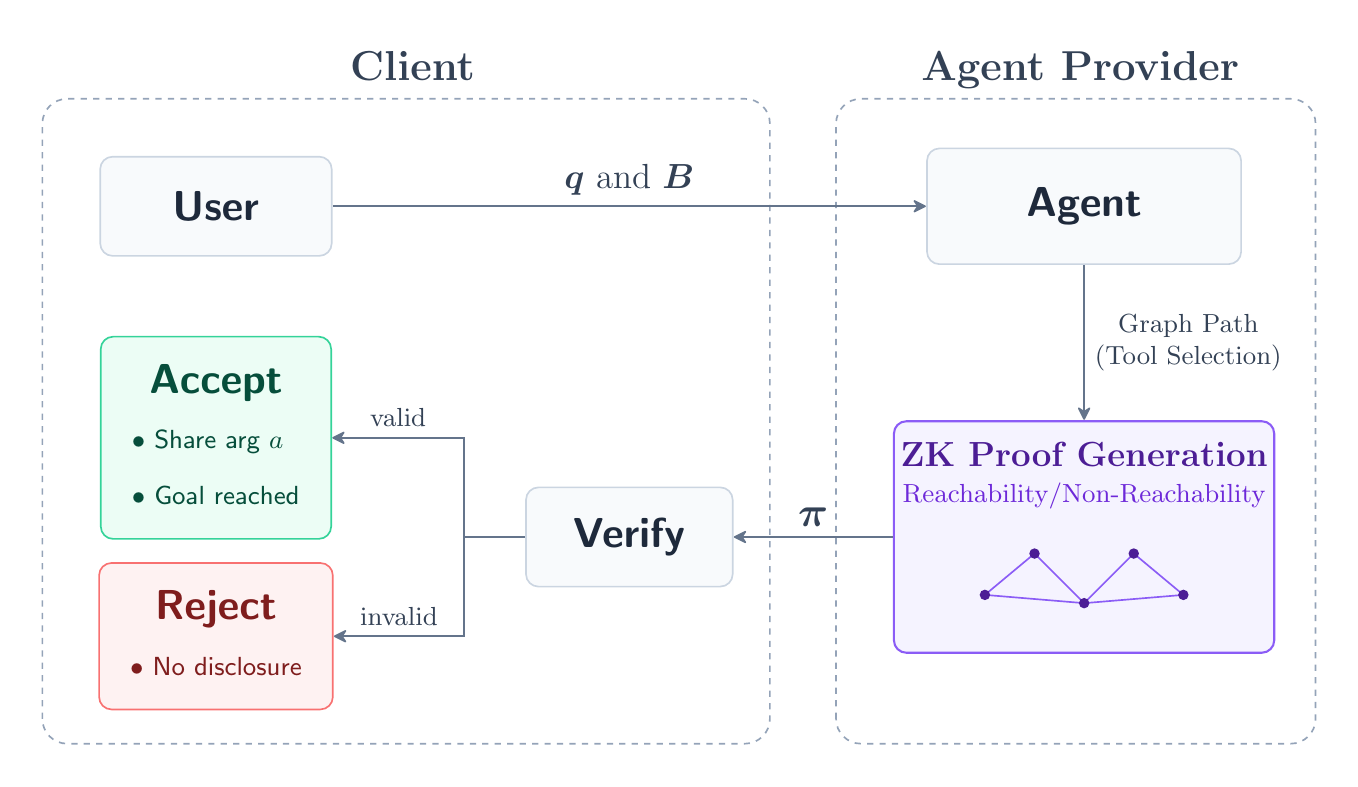}
    \caption{Overview of the online protocol of \tool. The client derives the disclosed attributes $B$ and the goal $t$ from the request $q$. The agent requests an attribute $a$, or a set $A$, and proves its necessity on the registered graph, and the client verifies the proof $\pi$ before the user discloses. The proof says nothing about the route that the agent later executes.}
    \label{fig:overview_framework}
\end{figure}

\subsection{Technical Overview}
\label{sec:technical-overview}
\paragraph{Contextual Integrity for Agent Toolchains.}
We make one requirement of contextual integrity checkable: the agent
proves, relative to its committed workflow graph, that the attributes it
requests are structurally necessary for the declared goal. This requires a precise statement to
prove. Prior work views tool planning through graph
structure~\cite{liu2024toolnet,liu2024controlllm,wu2024can}: tools are
linked by argument requirements, subtask dependencies, and recurring
orchestration patterns. We adopt this view and model the agent's tool
ecosystem as a fixed \emph{committed workflow graph} whose nodes are
source arguments, derived intermediates, tools, and terminal goals, and
whose edges encode dependencies. Disclosure necessity then becomes a
structural predicate over this graph: an attribute~$a$ is necessary,
relative to the currently disclosed set~$B$ and the requested goal~$t$,
exactly when (i)~$t$ is unreachable from~$B$ alone but (ii)~$t$ becomes
reachable from~$B \cup \{a\}$ under the graph's dependency-respecting
activation semantics (\Cref{fig:overview_framework}). This two-sided
reachability claim is amenable to cryptographic certification, but
raises an efficiency challenge. Realistic workflow graphs may contain
thousands of tools and argument types, so a proof system that scales
with a dense $N \times N$ adjacency representation is impractical. The
opportunity is that such graphs are typically sparse: each node has
only a handful of dependencies, so the number of edges $T$ is much
smaller than $N^2$. A practical proof system must exploit this sparsity while hiding the graph's structure.

\paragraph{Prior work and research gap.}
Existing tool-planning work optimizes task success and execution
quality, treating disclosure as a consequence of selected tools, while
agent-privacy mechanisms mainly rely on access control, filtering, or
behavioral training~\cite{shen2023hugginggpt,shen2024taskbench,bagdasarian2024airgapagent,ghalebikesabi2024operationalizing,zharmagambetov2025agentdam,lan2025ci_rl}. These approaches can reduce over-disclosure, but they do
not produce a checkable artifact that convinces a verifier
that a requested attribute is necessary. Conversely, existing ZKML
systems certify dense numerical computations such as inference,
training, or fine-tuning~\cite{liu2021zkcnn,sun2024zkllm,maheri2025telesparse,abbaszadeh2024zero,liao2026verilora,zheng2026zksl}.
Our object is a sparse, private dependency graph. \tool certifies the
disclosure-necessity predicate over that committed graph. In our adversarial
evaluation, LLM-centered selectors degrade under tool-metadata poisoning while
the graph-level reachability decision remains stable
(\Cref{subsec:eval-ml}).

\paragraph{Zero-knowledge agent verification via \tool.}
Rather than materialize an $N\times N$ adjacency matrix and per-round edge-accumulation tables, we register the graph as a sparse edge list. For each edge, we split the source and target vertex addresses into small chunks and
encode each chunk as a Boolean vector containing exactly one $1$ (also known as a \textit{one-hot} encoding). The
registration also binds the occupancy bits, vertex in-degrees, and
AND/OR activation labels. It is reused for every query until the graph
changes.

For each query, a Shout-style sum-check evaluates adjacency directly
from the registered edge list without materializing the adjacency
matrix. The prover also gives a one-hot encoding of each vertex's
active-input count in every round. One batched check verifies these
counts and confirms that each vertex follows its committed AND/OR
activation rule.

To reduce prover memory, we adapt Jolt's streaming, batching, and
claim-reduction techniques. The prover keeps each factor at its native
    size, avoids full-table copies, shares work across registration checks,
    and combines the resulting evaluation claims into one Dory opening.
    Compressed round messages further reduce proof size
    ~\cite{a16z2026jolt}.

The resulting clear argument constructs neither a dense adjacency
commitment nor a query-specific restriction commitment. Its prover
work is $O(dT+RKN)$, where $d=\lceil\log_2(N)/4\rceil$ is the number of
address chunks and $K$ is the padded active-input count alphabet. This is the cost of one reachability clause, and set necessity over $A$ has $|A|+2$ clauses. The first term is sparse graph access and the second is activation over $R$ rounds. $R$ follows the depth of the workflow and $K$ its largest in-degree, so deep graphs and vertices with many inputs raise the second term (\Cref{subsubsec:sparsity-ablation}). The clear transcript is not zero knowledge. The complete NovaBlindFold mode commits the witness and proves the same relation with a hidden transcript (\Cref{subsec:zk-blindfold}).

\paragraph{Proof-of-concept implementation.}
We implement \tool in Rust over BN254 with Dory commitments and compare
it with a baseline in Halo2 with the inner-product-argument backend
(Halo2/IPA), a general-purpose circuit proof system with native zero
knowledge and, like Dory, no trusted setup. The baseline proves the same
statement: it hides
the activation trace and binds every proof to the registered hidden
graph. The comparison isolates what the sparse construction buys.
\tool's prover cost follows the live edge count, the round budget, and the
count alphabet, whereas the
circuit-based baseline pays for its padded row capacity and runs out of
memory beyond $2^{14}$ vertices on a $96$\,GB machine, so the two can be
compared only in the range where both run (\Cref{sec:eval-zk}). On the
contextual-integrity benchmarks the decision layer is exact on the
committed graph, which leaves almost all of the residual error in a public front end
that anyone can replace, and \tool is the only method whose decisions do
not change under the evaluated tool-metadata poisoning (\Cref{subsec:eval-ml}).

\subsection{Wider Discussion and Limitations}
\label{sec:limitations}
A natural alternative to our approach would be to prove faithful
execution of the LLM planner itself, in the style of recent
zkLLM~\cite{sun2024zkllm} and related verifiable-inference
work~\cite{liu2021zkcnn,maheri2025telesparse}. Beyond the
substantial proving cost such systems incur even with GPU
acceleration~\cite{sun2024zkllm,USENIX:QSLLGCZ25}, two more fundamental
limitations apply in our setting. First, a proof of inference
certifies that the agent ran the model honestly on the inputs it
received, but not that those inputs were benign. Tool descriptions
and metadata are precisely the attacker-controlled surface in the
AMA threat model~\cite{mo2025attractive}, so a planner can be
proved faithful end to end and still be manipulated into
requesting unnecessary attributes. Second, the model itself may be
compromised through practical training-data
poisoning~\cite{carlini2024poisoning}, which a proof of faithful
execution does nothing to detect. This is why \tool keeps the
necessity decision outside any learned model. Its decision layer
is deterministic reachability over the committed graph, so a
compromised model can influence only the public-instance front
end, whose outputs \((B, t)\) are public and user-confirmable
before a proof runs, and the choice among certifiable requests, which the user sees before disclosing. We measure this surface directly: under the
AMA-style tool-metadata attack, the LLM baselines degrade while
\tool's decision reads only the committed graph
(\Cref{subsec:eval-ml}).

\subsection{Related Work}
\label{sec:related-work}

\paragraph{Contextual Integrity in Agentic AI.}
For agents, contextual integrity~\cite{nissenbaum2004privacy} asks
whether the model uses only what the task requires, not whatever the
prompt, memory, or retrieved context happens to
contain~\cite{ghalebikesabi2024operationalizing,ngong2025protecting}.
ConfAIde~\cite{mireshghallah2023confaide},
PrivacyLens~\cite{shao2024privacylens}, CI Bench~\cite{cheng2024ci_bench},
AgentDAM~\cite{zharmagambetov2025agentdam}, and
CIMemories~\cite{mireshghallah2025cimemories} benchmark that
distinction, and structured
supervisors~\cite{ghalebikesabi2024operationalizing}, architectural
isolation~\cite{bagdasarian2024airgapagent}, CI-specific prompting and
reinforcement learning~\cite{lan2025ci_rl}, and multi-agent
decomposition~\cite{li2025onetwothreecheck} reduce leakage inside the
acting system, usually at some cost in helpfulness. All of them treat
contextual integrity as a behavioral property of the model. We treat it as a verification problem: the agent proves each request
necessary relative to its committed workflow graph, without revealing that
graph.

\paragraph{ZKPs for Verifiable Machine Learning.}
Zero-knowledge proofs show that a computation ran correctly without
revealing its inputs~\cite{goldreich1994definitions}, and succinct
arguments keep the proofs small and cheap to
check~\cite{ITCS:BCCT12,kilian1992note,micali2000computationally}. In
machine learning they certify
inference~\cite{feng2021zen,liu2021zkcnn,lee2024vcnn,sun2024zkllm,maheri2025telesparse},
training and
fine-tuning~\cite{garg2023experimenting,abbaszadeh2024zero,tan2025founding,liao2026verilora,zheng2026zksl},
and unlearning~\cite{eisenhofer2025verifiable,weng2024proof,maheri2025zk}.
Proving is the bottleneck even with better
arithmetization~\cite{gabizon2019plonk,lu2024efficient}, custom
circuits~\cite{zcash-halo2}, and
lookups~\cite{hao2024scalable,maheri2025telesparse}, because the
workload is dense tensor arithmetic. Ours is a large but sparse
dependency graph whose structure is the secret, so the opportunity is sparsity and the privacy boundary is the graph, not the model.

\paragraph{Zero-Knowledge Proofs over Graphs and Logic Programs.}
Two published lines prove statements about relational data the verifier
never sees. Gro{\ss} certifies a graph under a Camenisch--Lysyanskaya
signature and proves topology predicates over it, including the absence
of a path between two disclosed
vertices~\cite{gross2014topology,gross2015committed}. Circuitree
compiles Datalog to constraints and proves that a public query follows
from public rules and secret facts~\cite{godden2022circuitree}. Neither
certifies disclosure necessity, which conjoins one reachability claim
with $|A|+1$ non-reachability claims under typed AND/OR activation.
Their one negative statement is undirected path non-existence, proved
by a cut, which has no counterpart for activation that needs all of a
tool's inputs. Circuitree publishes its rules inside the circuit and the
graph-signature line relies on an issuer to sign the hidden graph. Here
the wiring itself is the secret: the agent registers it once, proves it
well formed, and every later proof opens that registration, while the graph's authenticity rests on the registration-time roles of \Cref{sec:problem-setting}, including a registrar that sees the graph and signs its registration digest. Both lines
pay per edge or per assertion in generic machinery and stop at ten
thousand vertices or tens of rules, while our prover's graph access follows
the live edges and its clear core reaches $2^{24}$ vertices at bounded depth
and in-degree (\Cref{sec:eval-zk}).
\Cref{app:extended-related} gives the detailed comparison.

\section{Problem Setting}
\label{sec:problem-setting}

\paragraph{Parties.}
The online protocol has three parties. A \emph{user} \(U\) issues a request and decides whether to reveal additional information. An \emph{agent}, operated by the service provider, plans over tools and may ask for additional user information. A \emph{verifier} \(\mathcal{V}\) checks the proof and may be the user or a delegated auditor acting on the user's behalf. We call \emph{client} the user-side software that derives the public instance from the prompt, runs the verifier, and reads the transparency log; it is the party that the privacy analysis treats as semi-honest. Four further roles act when a graph is registered or audited: schema owners, an independent registrar, a transparency log, and a canary auditor. They are not parties to the online protocol; the client's only contact with them there is to read the log. The paragraph on establishing the committed graph below states what each is trusted for.

\begin{figure}
    \centering
    \includegraphics[width=0.9\linewidth]{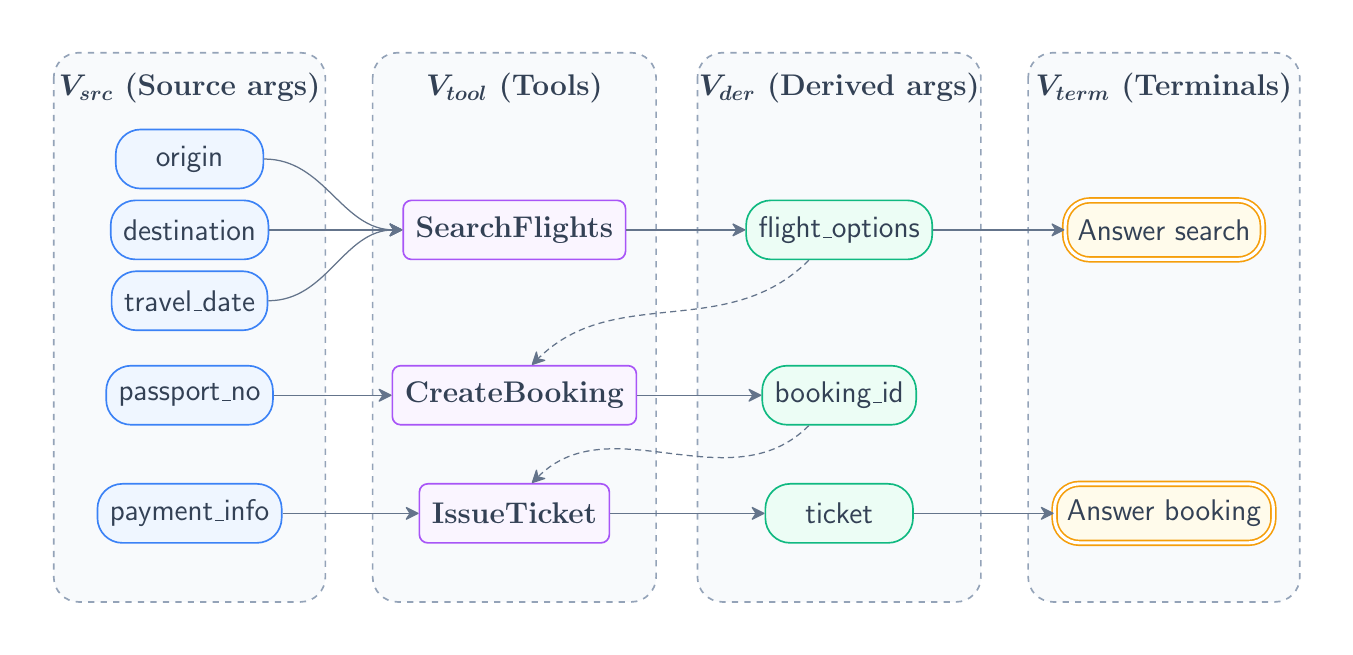}
    \caption{Running flight-booking example. From
\(B=\{\text{origin},\text{destination},\text{travel\_date}\}\) the
booking terminal is reachable only after both the passport number and
the payment information are added.}
    \label{fig:sample_graph}
\end{figure}

For example, if the request in \Cref{fig:sample_graph} is to book a
flight, \(B\) may contain the origin, destination, and travel date,
while \(t\) is the booking-confirmation terminal. From \(B\) alone
the task is blocked: \textsf{CreateBooking} cannot fire without the
passport number, and \textsf{IssueTicket} additionally requires the
payment information. The agent therefore requests the missing set
\(A=\{\text{passport\_no},\text{payment\_info}\}\) \emph{jointly},
and \tool certifies three facts about the committed graph without
revealing the internal booking workflow: (i) \(t\) is unreachable
from \(B\) alone, (ii) \(t\) becomes reachable from \(B\cup A\) via
\textsf{SearchFlights} \(\to\) flight options \(\to\)
\textsf{CreateBooking} \(\to\) booking id \(\to\)
\textsf{IssueTicket} \(\to\) ticket, and (iii) each element of \(A\)
is individually indispensable. Dropping the passport number blocks
\textsf{CreateBooking}, and dropping the payment information blocks
\textsf{IssueTicket}, so \(t\) is unreachable from
\(B\cup A\setminus\{a\}\) for every \(a\in A\). No
single-attribute request could be certified here: with only the
passport number added, the terminal remains unreachable because the
payment information is still missing.
\Cref{app:worked-example} follows a benchmark request through graph
construction, instance selection, the request, and verification.

\paragraph{Arguments and disclosure state.}
We distinguish two classes of argument nodes. Let \(V_{\mathrm{src}}\) denote \emph{source argument nodes}, that is, schema-level user attributes that may be disclosed directly in the current prompt, such as a person's name, a movie title, or a year filter. Let \(V_{\mathrm{der}}\) denote \emph{derived argument nodes}, that is, intermediate or final outputs produced internally by tools. Given a user prompt \(q\), the client specifies the prompt-conditioned source-argument set \(B \subseteq V_{\mathrm{src}}\) of source arguments already disclosed in the current prompt and therefore initially available to the agent. \(B\) depends only on the current prompt and does not accumulate across earlier prompts or prior sessions. Let \(\Gamma \subseteq V_{\mathrm{src}} \setminus B\) denote the set of \emph{candidate sensitive source arguments}, namely source arguments not yet disclosed and preferred by the user to remain hidden unless necessary for reaching the requested goal. For simplicity, we model sensitivity as a Boolean user-specified label.

We formulate the online decision problem for a nonempty requested set \(A \subseteq \Gamma\), certified jointly in one proof instance, with \(|A|=1\) the single-attribute case. Repeated single-attribute requests cannot replace the joint formulation, as the example shows: when two attributes are missing, adding either alone leaves the target unreachable.

\paragraph{Prompt-conditioned target instantiation.}
In addition to specifying \(B\), the client maps the prompt \(q\) to a public target terminal node \(t \in V_{\mathrm{term}}\), the final answer type requested by the user. Both \(B\) and \(t\) are selected from public label spaces, \(B\) from the public source-argument inventory and \(t\) from the public terminal-node catalog, and the agent does not choose them. Each online proof instance is thus determined by the client-selected pair \((B,t)\), after which reachability is checked over the committed graph. \Cref{subsec:ci-on-zkp-graph} describes the extraction and \Cref{app:instance-extraction-prompts} gives representative prompts. One agent registers one graph, so no graph is chosen per request, and the client selects only the instance \((B,t)\). Its front end predicts the terminal and accepts it only on an exact match with a label of the agent's public catalog. The user can confirm \((B,t)\) before any proof runs and sees \(A\) before disclosing anything. A request whose goal has no catalog label has no instance and receives no proof. A goal whose every route needs a tool that is not registered is unreachable under every disclosure, so no request for it can be certified. In these two cases an unsupported task fails closed. If the front end instead maps it to a catalog label, the proof is sound for that label, and only the user's confirmation catches the mismatch.

\paragraph{Committed workflow graph.}
The agent is associated with a fixed workflow graph \(G=(V,E)\) with \(V = V_{\mathrm{src}} \cup V_{\mathrm{der}} \cup V_{\mathrm{tool}} \cup V_{\mathrm{term}}\), where \(V_{\mathrm{tool}}\) is the set of tool nodes and \(V_{\mathrm{term}}\) the set of terminal nodes, and the four sets are disjoint. A terminal node is a publicly declared goal or capability that the agent can provide for some class of user requests.

The graph encodes dependencies through alternating argument and tool nodes, followed by a terminal layer. An edge from an argument node \(x \in V_{\mathrm{src}} \cup V_{\mathrm{der}}\) to a tool node \(\tau \in V_{\mathrm{tool}}\) means that \(x\) is required as input to \(\tau\). An edge from a tool node \(\tau\) to a derived-argument node \(y \in V_{\mathrm{der}}\) means that \(y\) can be produced as an output of \(\tau\). Dependencies between tools are captured through the corresponding derived-argument nodes. Finally, an edge from \(y \in V_{\mathrm{der}}\) to \(t \in V_{\mathrm{term}}\) means that producing \(y\) suffices to satisfy the public goal \(t\). A representative example is shown in \Cref{fig:sample_graph}.

The graph is global and reused across requests. Before handling requests, the agent registers \(G\) once: a graph registration record contains commitments to its adjacency structure and the per-vertex metadata (in-degrees, node types) that fixes the firing semantics, together with a proof that these committed tables are well formed (\Cref{sec:protocol}). Every later proof is relative to this registered graph.

\paragraph{Execution semantics.}
Availability propagates from \(B\) over the committed graph \(G\) in synchronous bounded rounds. Source arguments in \(B\) are initially active. Every round updates all vertices from the preceding active set: a tool becomes active once it has at least one input and all of its predecessor argument nodes were active, a successor derived argument becomes active in a later round, and a terminal becomes active in a later round once one of its predecessor final outputs was active. We write \(\mathsf{Reach}^{(R)}_G(B,t) \in \{0,1\}\) for the predicate that \(t\) becomes reachable within \(R\) rounds.

This is not ordinary graph reachability, because activation must respect tool dependency semantics and a tool may require multiple input arguments before it can be used. The methodology section makes this round-wise activation relation explicit, since it becomes part of the proof relation.

We use a bounded-round formulation because practical workflow graphs may contain cycles induced by reusable tools, repeated orchestration patterns, or schema feedback. Since activation is monotone, one may equivalently view the process as iterating to a fixed point. In practice, however, workflows for a single prompt typically have limited depth, so a modest public bound \(R\) suffices and aligns well with the proof system developed later.

\paragraph{Public and private information.}
For each proof instance, the public statement consists of the commitment to the global workflow graph \(G\), the already shared source-argument names \(B\), the requested sensitive source-argument set \(A\), the target terminal node \(t\), the public labels of source arguments and terminal nodes, and the round bound \(R\). The set \(A\) is public by nature: it \emph{is} the request itself, which the user must see in the clear in order to act on it. Everything else remains hidden unless explicitly revealed by the proof system, including the internal connectivity of the graph beyond the public interface, the internal identities and relations of tool nodes, and the internal witness certifying existence or non-existence of a valid dependency-respecting route to \(t\). Argument values are never part of the public statement.

\paragraph{Why the graph is private.}
The verifier may be any client, so a check that needs the graph in the clear would hand it to every user, and to every competitor who poses as one. What a purpose requires is not the secret: source and goal labels are public, each certified request reveals one requirement, and a provider may publish all of them (\Cref{app:graph-integrity}). What stays private from clients is how the provider meets them, namely which tools and vendors it integrates, how they are composed, and which routes exist. Vendor integrations can be bound by confidentiality agreements, for example with payment providers, and the composition tells an attacker which tool's output to target for a chosen goal. The scale is visible even on a small public corpus. Publishing the TMDB graph would expose $57$ tool identities, $236$ tool-to-tool dependencies (pairs of tools in which one consumes an output of the other), and, for $24$ of its $39$ goals, the single tool that every route crosses.

\paragraph{Graph binding assumption.}
All existence and non-existence claims are defined relative to the committed graph \(G\). We assume that \(G\) correctly captures the agent's tool inventory and dependency structure. No proof establishes this. It is supported offline by the registration-time roles described next. Once the provider commits, later responses across users and over time are judged against the same workflow structure. This stable reference prevents request-dependent graph changes from evading audit. \tool therefore certifies disclosure necessity relative to the audited committed graph. Graph construction and auditing remain offline prerequisites rather than online proof targets.

\paragraph{Establishing the committed graph.}
Three questions have to be kept apart, because different parties answer
them. \emph{Proof soundness}: an accepted proof implies that the request is
necessary on the registered graph for the instance \((B,t)\). This is
cryptographic and holds against a malicious agent (\Cref{thm:snc}).
\emph{Prompt-to-instance correctness}: whether \((B,t)\) reflects the user's
prompt is decided on the user's side, by the client's front end and the
user's confirmation, and no proof covers it. \emph{Graph authenticity}:
whether the registered graph is the provider's real workflow is not proved
either. The registration proof \(\pi_{\mathrm{wf}}\) is a cryptographic
well-formedness check. It shows that the committed tables form one consistent
typed graph and binds every later proof to it, and it says nothing about
where that graph came from.

Authenticity rests on four registration-time roles, each trusted for a stated
task. The provider holds none of these roles, except that it is the schema
owner of the tools it operates itself, which signed schemas therefore do not
constrain.
\begin{itemize}[leftmargin=1.1em,itemsep=1pt,topsep=2pt,parsep=0pt]
\item \emph{Schema owners} sign the schemas of the tools they operate, and
  each is trusted for the declared inputs and outputs of its own tools.
\item An independent \emph{registrar} receives the signed schemas, which are
  not published, verifies their signatures, recompiles the graph from them
  with the public deterministic compiler, accepts a registration only if the
  result equals the registered graph, and signs the digest of each
  registration that it accepts. It therefore sees the schemas, their signers,
  \(G\), and, when the record is blinded, the commitment randomness, and
  apart from the provider it is the only party that sees \(G\) as a whole;
  it acts once per registration and sees no user request. It is trusted by clients to make
  these checks honestly and by the provider to keep what it sees
  confidential.
\item A \emph{transparency log} holds the registration records and is trusted
  for append-only consistency, which clients check; a client pins a digest
  only if the registrar's signature on it verifies.
\item A third-party \emph{canary auditor} replays known-good requests as
  \tool proofs against the registration record and is trusted to choose and
  report its canaries honestly.
\end{itemize}
These roles give four layers of evidence for authenticity: compilation from
signed schemas (L1), the append-only log (L2), behavioral canary audits (L3),
and an optional published necessity profile (L4), which is to list every
irreducible set per profiled terminal and whose completeness the registrar
attests, so that, if it is complete, a padded requirement there is an overt
policy. For L3, a canary audit detects a corruption of the graph exactly
when the corruption alters the decision of a canary that the audit replays,
so what it covers is determined by its canary set. On TMDB the full suite
detected the three padding and deletion families of our first campaign in
every trial that used it, from one corrupted terminal to all of them; smaller
suites miss some. Of the paddings by one new required input, \(64\) canaries
selected by the coverage rule of \Cref{app:graph-integrity} detect every one
that changes a benchmark decision. The external evidence of the four layers is about the
graph's content and differs in kind from \(\pi_{\mathrm{wf}}\), which is a
proof about its form.
Soundness is relative to the registered record, including its public clamp
set \(V_0\) (\Cref{subsec:security-guarantees}), and rests on none of these
roles. The client verifies \(\pi_{\mathrm{wf}}\) itself; the record whose
digest it pinned then fixes one typed graph, whoever produced it
(\Cref{lem:graph-binding}); and no agent can prove a false necessity claim
against it, even holding \(G\) and the commitment randomness
(\Cref{thm:ks,thm:snc}). For the online proof, a client trusts the registrar
for authenticity only. Nor does the online proof depend on the completeness
of a profile: on a profiled terminal, a client that trusts the registrar's
completeness attestation can read necessity off the profile
(\Cref{lem:profile-completeness}), and an accepted online proof certifies the
same without that trust; on any other terminal, the online proof is the
client's only evidence of necessity.
\Cref{app:graph-integrity} gives the layers, the lemmas behind them,
the audit campaigns, and what they leave uncovered.

\subsection{Intuitive Goals and Requirements}
\label{sec:intuitive-goals}

The online interaction is as follows. From the user prompt
\(q\), the client selects the currently disclosed
source-argument set \(B\) and the target terminal node \(t\)
from the public label spaces. These values are then supplied
to the agent as public inputs to the proof instance. The agent
does not choose them. If the agent claims that a set \(A\) of
additional sensitive arguments is required, it must present \(A\)
jointly and provide cryptographic evidence for that request
relative to the client-selected pair \((B,t)\).

\paragraph{Necessity of a set of new sensitive arguments.}
When the agent asks for a set \(A\) of additional sensitive arguments,
the request is justified only if three things hold on the committed
graph. The goal must be unreachable from what the user has already
disclosed, so the request is not redundant. The goal must become
reachable once all of \(A\) is added, so the request suffices. And no
single element of \(A\) may be dropped without losing reachability, so
nothing in the request is padding. We write
\(\mathsf{SetNec}^{(R)}_G(B,A,t)=1\) when all three hold and give the
formal definition in \Cref{subsec:ci-on-zkp-graph}.

The third condition is what makes the predicate resistant to
over-collection. Activation is monotone, since adding arguments can
only activate more of the graph. If the goal stays unreachable after
any one element of \(A\) is removed, it stays unreachable after any
larger part of \(A\) is removed, so no proper subset of \(A\) does the
job. An agent that pads a request with one unnecessary attribute has no
valid proof to offer, because the condition for that attribute fails.
The guarantee is deliberately local. It certifies that \(A\) cannot be
shrunk given what the user has disclosed so far, not that \(A\) is the
only such set or the globally smallest one. When several irreducible sets exist, the agent chooses which one to request, and the user sees the chosen set before disclosing anything (\Cref{subsubsec:eval-request-sets}). A single-attribute request is the case \(|A|=1\), where the third condition coincides with the first.

\paragraph{Proof obligations.}
The agent therefore proves \(|A|+2\) statements about the same
committed graph: that the goal is unreachable from the current
disclosure, that it is reachable with all of \(A\), and, for each
element of \(A\), that it is unreachable when that element alone is
withheld. The verifier accepts only if every statement verifies. The
first statement follows from any of the per-element ones, but we keep
it because it rules out the empty request and can be checked without
appealing to monotonicity. An implementation may drop it.

\paragraph{Security objectives.}
The primary security objective is \emph{sound necessity certification}: a malicious agent should not convince the verifier that \(\mathsf{SetNec}^{(R)}_G(B,A,t)=1\) when any of its three conditions fails on the committed graph.

A secondary privacy objective is \emph{agent indistinguishability}:
verifying necessity should not reveal the internal workflow graph,
tool schema, witness route, or argument values beyond the public
leakage profile and the necessity answers the client queries. These
bits are observable in principle from the service's
input/output behavior. That residue is quantified rather than left
informal: over \(k\) adaptive single-terminal queries the answers amount to at
most \(\sum_{i=1}^{k}(|A_i|+2)\) bits of the reachability truth
table of \(G\) beyond the public leakage profile
(\Cref{lem:query-leakage}). A query over a terminal set \(T_i\) has \(|T_i|+1+|A_i|\) clause bits, and each of its non-reachability clauses also names a terminal (\Cref{subsec:ci-on-zkp-graph}).
This property holds against a semi-honest client trying to learn the
agent-managed secret graph \(G\) through protocol interaction.
A provider that also publishes a necessity profile
(\Cref{app:graph-integrity}) discloses, by its own choice, which attribute
sets reach each profiled terminal. The profile names no tool, wiring, or
route, and the privacy statements cover what lies beyond it
(\Cref{def:leakage-profile}).

\Cref{sec:threat-formalisation} gives the formal definitions, security games, and theorems showing that \tool satisfies both objectives under standard cryptographic assumptions.

\paragraph{Efficiency objective.}
The framework should remain practical for large fixed graphs, so the formulation should admit proof systems that exploit sparsity in the committed graph rather than scale with a dense representation.

\paragraph{Overall scope.}
\label{sec:scope}
The guarantee is structural and local to one request, which is what
makes it provable in zero knowledge. A proof shows that the committed
graph admits a dependency-respecting route to the goal, not which route
the agent later executes, and it reasons over argument \emph{names},
never their values, so no private value enters the proof system.
Necessity is judged for the requested set as a whole against the
current disclosure state. If the user declines an element, the agent
derives a new request against the new state and proves a fresh
instance, and \Cref{lem:query-leakage} bounds what a sequence of such
answers reveals. Necessity across a whole session is not modeled. The
graph is registered once, proven well formed, and audited as described
in \Cref{app:graph-integrity}, and it is fixed between registrations.
Adding, removing, or changing a tool changes the graph: the provider
recompiles and registers the new graph, the log records the new registration
(\Cref{lem:add-only}), and the registrar's comparison, the canary audit, and
the profile are redone for it. Until then a route through an unregistered
tool does not exist for the prover. A client that receives a proof against
the new registration checks that registration once, as it checked the first,
and pins it in place of the earlier one. Creating tools or changing schemas within a
request is outside the formulation. The proof also says nothing about whether
the final answer is correct or the tools behave honestly, and what a tool
does with a value after disclosure lies outside the protocol.

We make disclosure necessity auditable in two steps.
\Cref{subsec:ci-on-zkp-graph} expresses disclosure necessity as graph
reachability, and~\Cref{subsec:zkp-generation-on-sparse}
constructs an efficient zero-knowledge proof for that relation.

\section{Contextual Integrity on a Graph}
\label{subsec:ci-on-zkp-graph}

For a fixed tool ecosystem, the privacy question is whether a newly
requested attribute is structurally necessary for reaching the public
goal. We express that question as reachability over the committed
workflow graph, which turns contextual integrity from a qualitative
information-flow norm~\cite{nissenbaum2004privacy} into a statement a
proof system can check. This section fixes the statement. The next
section proves it.

\paragraph{The public instance.}
Before any proof runs, the client fixes the instance from the user
prompt \(q\): the disclosed source-argument set
\(B\subseteq V_{\mathrm{src}}\) and the target terminal
\(t\in V_{\mathrm{term}}\). The source-argument selector picks from a fixed inventory of
prompt-grounded input fields, and the terminal selector picks from a
fixed terminal catalog, so neither is open-ended generation. On TMDB a local
instruction-tuned model makes both selections with schema-aware
postprocessing, tuned for precision (\(0.986\) micro-precision) so that
attributes the user did not disclose are rarely asserted. On UltraTool
a retrieval and memory front end makes them with no per-request LLM
call. Prompt templates are in \Cref{app:instance-extraction-prompts}.
Once \(B\) and \(t\) are fixed, soundness is relative to that instance: a
selection error changes which claim is proved, never whether the proof of
that claim is sound.

\paragraph{What the graph represents.}
The four vertex classes of the committed graph \(G=(V,E)\) from
\Cref{sec:problem-setting} play different roles. Source
arguments \(V_{\mathrm{src}}\) are the only items whose disclosure the
user controls, so only they can appear in the candidate sensitive set
\(\Gamma\). Derived arguments \(V_{\mathrm{der}}\) are produced
internally, so they affect reachability but are not disclosure decisions. Tools \(V_{\mathrm{tool}}\) are the
transformations that available information enables, and the recipients
of that information. Terminals \(V_{\mathrm{term}}\) name the public
purpose of the request, the final answer type. In contextual-integrity terms, the information type is the disclosed argument
label, the recipient is the tool interface it enables, and the purpose
is the terminal.
A tool that serves several purposes lies on routes to several terminals,
and each terminal has its own irreducible sets, so what a request needs
depends on the goal and not on the tool alone. A tool node has one input
signature, so an endpoint whose required inputs differ by purpose is modeled
as one node per signature. The compiler may also add auxiliary
vertices when it splits a vertex of high in-degree (\Cref{lem:hub-split}).
They are typed like the vertex they serve and fire by its rule. They are not
in \(V\): the registered graph has the vertex set \(V\) together with these
auxiliary vertices, and they are never seeds or targets.

\paragraph{Bounded activation.}
Activation runs in synchronous rounds so that a proof can pin the
iteration count. Let \(\Gamma\subseteq V_{\mathrm{src}}\setminus B\) be
the source arguments not yet disclosed. For a start set
\(S\subseteq V_{\mathrm{src}}\) put \(\mathcal A^{(0)}(S)=S\) and, for
\(r=0,\ldots,R-1\), update every vertex from the same previous active
set:
\[
\begin{aligned}
\mathcal T^{(r)}&=\bigl\{\tau\in V_{\mathrm{tool}}:
  \emptyset\ne\mathrm{Pred}(\tau)\subseteq\mathcal A^{(r)}(S)\bigr\},\\
\mathcal O^{(r)}&=\bigl\{v\in V_{\mathrm{der}}\cup V_{\mathrm{term}}:
  \mathrm{Pred}(v)\cap\mathcal A^{(r)}(S)\ne\emptyset\bigr\},\\
\mathcal A^{(r+1)}(S)&=\mathcal A^{(r)}(S)\cup\mathcal T^{(r)}\cup\mathcal O^{(r)}.
\end{aligned}
\]
Here \(\mathrm{Pred}(\tau)\subseteq V_{\mathrm{src}}\cup V_{\mathrm{der}}\)
is the set of arguments tool \(\tau\) requires, and the predecessors of
a derived argument or terminal are the tools or values that produce it.
A tool fires only when it has at least one input and all of its inputs
were active in the previous round, so a tool without inputs never fires on
its own. A derived argument or terminal fires when any predecessor was.
Activation is monotone in two senses that the rest of the paper uses: a
vertex stays active once it fires, and enlarging the start set \(S\) never
deactivates a vertex. Both hold on one fixed graph. How activation changes
when the graph itself changes is a separate question
(\Cref{lem:extension-monotone}). Each round advances one edge: a tool that fires at round \(r{+}1\)
activates its output no earlier than round \(r{+}2\), and a terminal
behind it no earlier than round \(r{+}3\). \(R\) therefore counts
edge-propagation rounds, which is the recurrence of
\Cref{subsec:zkp-encoding} and of the implementation. Reachability is
membership in the last round,
\(\mathsf{Reach}^{(R)}_G(S,t)=1\iff t\in\mathcal A^{(R)}(S)\).
Monotonicity makes the process a bounded approximation of a fixed
point. If the last new activation happens
after \(d\) rounds, any \(R\ge d+1\) also produces the repeated layer
that the fixpoint certificate of \Cref{sec:protocol} needs. On an acyclic workflow, \(d\) is at most the longest dependency path from the seeds.

\paragraph{Set necessity.}
For a nonempty requested set \(A\subseteq\Gamma\),
\[
\begin{aligned}
\mathsf{SetNec}^{(R)}_G(B,A,t)=1
\Longleftrightarrow\,&
\mathsf{Reach}^{(R)}_G(B,t)=0 \\
&{}\wedge\,
\mathsf{Reach}^{(R)}_G(B\cup A,t)=1 \\
&{}\wedge\,
\forall a\in A: \\
&\quad
\mathsf{Reach}^{(R)}_G(B\cup A\setminus\{a\},t)=0.
\end{aligned}
\]
The three clauses are the conditions of \Cref{sec:intuitive-goals}:
non-redundancy, sufficiency, and per-element necessity. The third is
what defeats padding. By monotonicity, a set that contains one
unnecessary element has a per-element clause that fails, so no proof
exists for it. A request is certifiable precisely when the current
disclosure does not suffice, the full requested set does, and no
requested element is superfluous. Single-attribute necessity,
\(\mathsf{Nec}^{(R)}_G(B,a,t)=\mathsf{SetNec}^{(R)}_G(B,\{a\},t)\), is
the case \(|A|=1\).

\paragraph{Terminal sets.}
Some requests declare a set \(T\subseteq V_{\mathrm{term}}\) of goals that
must all be met, as UltraTool requests do. Reachability of a set is the
conjunction
\(\mathsf{Reach}^{(R)}_G(S,T)=\bigwedge_{t\in T}\mathsf{Reach}^{(R)}_G(S,t)\),
and \(\mathsf{SetNec}^{(R)}_G(B,A,T)\) is the definition above with \(T\) in
place of \(t\): \(B\) does not reach all of \(T\), \(B\cup A\) does, and
removing any \(a\in A\) leaves some terminal of \(T\) unreached. Its proof has
one reachability clause per terminal for \(B\cup A\), one non-reachability
clause for \(B\), and one for each \(a\in A\). That is \(|T|+1+|A|\) clauses,
and \(|A|+2\) when \(|T|=1\). Each non-reachability clause is stated for one
terminal of \(T\) that is not reached, and that terminal is part of the
public statement. Here \(T\) is a set of terminals;
\Cref{subsec:zkp-generation-on-sparse} uses the same letter for the number of
edge slots.

\paragraph{The cryptographic statement.}
For a single terminal, a request for \(A\) yields \(|A|+2\) claims: non-reachability from
\(B\), reachability from \(B\cup A\), and non-reachability from
\(B\cup A\setminus\{a\}\) for every \(a\in A\). The guarantee is local
and structural. It certifies that the requested set cannot be shrunk
given the current disclosure state, not that the set is unique,
globally minimal, or tied to the route the agent later executes. The next section proves these claims over a large sparse private graph, and the transport of \Cref{subsec:zk-blindfold}
makes them zero-knowledge.

\section{\texorpdfstring{\tool}{NeedProof}: ZKP for Sparse Graphs}
\label{subsec:zkp-generation-on-sparse}

\tool separates graph-dependent work from query-dependent proving. During
registration, it binds the private edge multiset, AND/OR vertex types, and
derived degree data once per graph epoch, the lifetime of one registration. Each query then proves a reachability
bit against that same record. A disclosure-necessity proof composes the
$|A|+2$ reachability and non-reachability clauses defined in
\Cref{subsec:ci-on-zkp-graph}. This binds every clause to one registered workflow and amortizes graph validation across requests.

The online argument follows the workflow's sparsity: its cost depends on
the live edge slots, the number of activation rounds, and the
activation-count alphabet, which is small when in-degrees are small. Sum-check
reduces global identities over the graph tables to random-point
evaluations, and Dory multilinear commitments~\cite{lee2021dory} bind
those evaluations to the registered tables. \tool adapts Jolt's chunked
one-hot addresses, virtual polynomials, native-size claim reduction,
compressed messages, and Shout memory
checking~\cite{arun2024jolt,a16z2026jolt,setty2026twist}. On top of these techniques,
we construct the reusable typed-graph registration, the synchronous activation
argument, and the composition from reachability to disclosure necessity.

\paragraph{Building blocks and their roles.}
Three existing systems appear throughout. \emph{Shout}~\cite{setty2026twist}
is a sum-check argument for read-only lookups into a committed table through
one-hot addresses. We use it to evaluate the adjacency of the registered
graph. Its work follows the $T$ live edges, where a dense adjacency commitment
would have $N^2$ entries and a circuit encoding pays for its padded row
capacity. \emph{Dory}~\cite{lee2021dory} is a commitment scheme for
multilinear polynomials that needs no trusted setup and has opening proofs of
logarithmic size. It binds the registered tables and the per-query witness,
and in the clear core all evaluation claims of a proof end in one Dory
opening. \emph{Halo2}
with its inner-product-argument backend (Halo2/IPA)~\cite{zcash-halo2} is not
a component but the baseline: a general-purpose proof system for arithmetic
circuits with native zero knowledge and, like Dory, no trusted setup. It is
a standard way to prove the same registered-graph statement as a circuit,
so \Cref{sec:eval-zk} compares two complete systems for that statement, and
\Cref{subsec:performance-results} states which cost each of them pays.

Fiat--Shamir compiles the public-coin argument into a non-interactive clear
proof. This form still reveals sum-check messages and opening values. The
NovaBlindFold transport of \Cref{subsec:zk-blindfold} hides those values to
produce the complete zero-knowledge path. \Cref{app:protocol-details} gives
the round-by-round protocol.

\subsection{Setup and notation}

Let $G=(V,E)$ be the workflow graph, padded to $N=2^n$ vertices.  The
implementation registers an ordered list of $T$ live edge slots
$\{(u_t,v_t)\}_{t<T}$. Repeated pairs are accepted and count with
multiplicity. Let $\tau=\lceil\log_2 T\rceil$ and pad the list to $2^\tau$
slots. For a table $f:\{0,1\}^k\to\mathbb F$, write $\widetilde f$ for its
multilinear extension and $\operatorname{eq}(r,a)$ for the equality
polynomial, both defined in \Cref{app:crypto-prelim} together with the
other cryptographic tools we rely on.

Following Shout~\cite{setty2026twist}, split each $n$-bit vertex address into
$d=\lceil n/4\rceil$ contiguous chunks of widths
$b_1,\ldots,b_d\leq4$, with $\sum_i b_i=n$.  For every chunk commit
\[
\begin{aligned}
R^a_i(t,a)&=\mathbb{I}[t<T\wedge a=\operatorname{chunk}_i(u_t)],\\
R^c_i(t,a)&=\mathbb{I}[t<T\wedge a=\operatorname{chunk}_i(v_t)],
\end{aligned}
\]
over a $(\tau+b_i)$-variable cube, and commit a slot-liveness polynomial
$s(t)=\mathbb{I}[t<T]$.  The full-address indicators and adjacency remain
\emph{virtual}~\cite{arun2024jolt,a16z2026jolt}, derived from the committed
chunks through sum-check:
\[
\widetilde E(x,y)=
\sum_{t\in\{0,1\}^{\tau}}
\prod_{i=1}^{d}\widetilde R^a_i(t,x_i)
\prod_{j=1}^{d}\widetilde R^c_j(t,y_j).
\tag{1}
\]
No $2n$-variable adjacency table is ever built or committed.

Two public vertex sets appear in every clause. The \emph{clamp set} $V_0$
is fixed at registration. It is the set of vertices with no incoming edge.
It contains every source argument and any tool without inputs. Nothing in the
graph can activate such a vertex, so it is active only if it is
\emph{seeded}. The \emph{seed set} $S\subseteq V_{\mathrm{src}}\subseteq V_0$
is fixed per clause. It is the start set of the activation, namely $B$,
$B\cup A$, or $B\cup A\setminus\{a\}$. Let $Z_0$ be the indicator of $V_0$,
and let the
committed value table be $D(v)=\sum_{u}E(u,v)+Z_0(v)$ (2). For the intended
registration, $D(v)=\max(\operatorname{indeg}(v),1)$: the clamp raises the
threshold of a zero-in-degree vertex from zero to one, which is the condition
of \Cref{subsec:ci-on-zkp-graph} that a tool has at least one input.
Registration proves (2) and checks
$Z_0(v)\,(D(v)-1)=0$ on the committed degree table, so a mislabeled $V_0$
cannot clamp a live vertex.

Let $\Delta_{\max}=\max_v(\operatorname{indeg}(v)+Z_0(v))$ be the maximum
clamped in-degree. We use $R$ activation steps,
$n_\ell=\lceil\log_2(R+1)\rceil$, and a padded count alphabet
$K=2^{n_k}$ with $n_k=\lceil\log_2(\Delta_{\max}+1)\rceil$.
Since $K$ follows the largest in-degree, one vertex with many inputs
enlarges the alphabet of every vertex. The compiler can split such a vertex
into a tree of bounded fan-in without changing the truth of any certified
clause
(\Cref{lem:hub-split}).

\subsection{Algebraic encoding of typed activation}
\label{subsec:zkp-encoding}

Let $\Theta(v)=1$ for an AND/tool vertex and $\Theta(v)=0$ for an OR
vertex.  The registration record commits a one-hot degree table
$\mathrm{OneD}(v,k)$ whose single $1$ sits at column $D(v)$ for AND rows
and at column $0$ for OR rows. The firing selector remains virtual:
\[
\sigma(v,k)=
\Theta(v)\mathrm{OneD}(v,k)
+(1-\Theta(v))(1-B_0(k)),
\tag{3}
\]
where $B_0(k)=\mathbb{I}[k=0]$.  Keeping the factors separate is essential:
the product of two MLEs sharing variables is not generally the MLE of their
pointwise product.

For layer $\ell$, let $z^{(\ell)}(v)=\sum_u E(u,v)x^{(\ell)}(u)$ be the
active-predecessor count (4).
The query witness holds one-hot values $m^{(\ell)}(v,k)$ with
\[
\begin{aligned}
\sum_{k=0}^{K-1}m^{(\ell)}(v,k)&=1,\\
z^{(\ell)}(v)+\mathbf{1}_S(v)
  &=\sum_{k=0}^{K-1}k\,m^{(\ell)}(v,k),\\
m^{(\ell)}(v,k)\bigl(m^{(\ell)}(v,k)-1\bigr)&=0.
\end{aligned}
\tag{5}
\]
The term $\mathbf 1_S(v)$ in (5) is the seed injection: it adds one to the
count of a seeded vertex. A vertex of $V_0$ has no predecessor, so its count
is $\mathbf 1_S(v)$, and by (2) and (3) it fires exactly when it is seeded.
This is the source-clamp convention. The injection is
subtracted before (4) is checked. Under $S\subseteq V_0$, the count lies in
$\{0,\ldots,\Delta_{\max}\}$. Thus the one-hot cost follows the bounded
activation alphabet as well as graph sparsity.

Writing
\(
\mathrm{new}^{(\ell)}(v)=\sum_k\sigma(v,k)m^{(\ell)}(v,k),
\)
the recurrence is
\[
x^{(\ell+1)}(v)=x^{(\ell)}(v)
+\mathrm{new}^{(\ell)}(v)
-x^{(\ell)}(v)\mathrm{new}^{(\ell)}(v).
\tag{6}
\]
Equations (3)--(6) implement the declared AND/OR semantics. Because (6) is
monotone, equality $x^{(R)}=x^{(R-1)}$ certifies the least fixpoint. The
terminal bit $b$ then states reachability or non-reachability, and the
fixpoint certificate makes the negative answer independent of $R$.

\subsection{\texorpdfstring{\tool}{NeedProof} Protocol Design}
\label{sec:protocol}

\paragraph{Argument flow.}
The public statement lists the registration digest, graph dimensions,
$K$, $R$, $V_0$, seed set $S$, target $v_t$, and claimed bit $b$. The witness
holds the registered graph tables, activation layers, and packed one-hot
counts. Adjacency, predecessor counts, selectors, and extraction values stay virtual.

\paragraph{Reusable registration.}
The registration record commits the chunked source and destination addresses,
slot-liveness table $s$, degree table $D$, vertex types $\Theta$, and one-hot
degree table $\mathrm{OneD}$. Its well-formedness proof checks Booleanity and
row sums, binds $D$ to the destinations in the live edge slots, and places the
hot entry of each AND row at $D(v)$ and of each OR row at zero. These checks
bind the virtual adjacency of (1) and the typed selector of (3) without
committing either polynomial. Every address-chunk commitment contains exactly
$T$ unit entries, so registration can construct it by adding the corresponding
generators instead of performing a dense MSM. The registration checks are
syntactic: they bind every later proof to one well-formed typed graph and say
nothing about whether that graph is the provider's real workflow, which is the
subject of the registration-time roles of \Cref{sec:problem-setting}. Verification is cached, and
each query absorbs the registration digest before deriving challenges.
After this once-per-registration check, a verifier keeps the registration
digest, the record's commitments, the dimensions, and $V_0$; for tables whose
openings it checks on commitment rows rather than through the Dory recursion,
it also keeps those rows. On our corpora this is $5$--$60$\,KB per
agent, independent of the number of proofs it later checks, so $1{,}000$
agents cost $5$--$60$\,MB. A verifier that keeps only the $32$-byte
registration digests ($32$\,KB for $1{,}000$ agents) must retrieve the
registration record from the log again before it verifies a proof for that
agent, and check it against the pinned digest.

\paragraph{One reduction over the live edges.}
Fresh batching weights combine degree consistency with the predecessor counts
from every activation layer. One accumulation sum-check reduces those claims
to a single evaluation $c_E=\widetilde E(r_u,r_v)$ of the virtual adjacency.
A Shout sum-check then rewrites $c_E$ using (1) and binds its final factors
directly to the registered address chunks. The online argument therefore
traverses the $T$ live edge slots rather than a dense $N\times N$ adjacency
table. No adjacency restriction is committed or opened. The one-hot and fused
recurrence checks then enforce (5) and (6), followed by the terminal bit and,
for $b=0$, the fixpoint certificate. A necessity proof attaches the
certificate to its positive clause too, so every clause has the same
transcript shape.

\paragraph{Adaptive sparse restriction.}
The prover represents the virtual adjacency restriction according to the
remaining sum-check cube. In sparse rounds, a prefix--suffix decomposition
streams per-edge prefix state with an $O(T)$ working set
~\cite{nair2025proving}. Once the remaining cube is no larger than the padded
edge count, weights that collide on the remaining indices are merged into a
dense pushforward table. Building that table costs the remaining cube once,
after which it halves in every round. This crossover avoids rescanning all edges once collisions are unavoidable. Neither representation
is committed or transmitted, and both produce the same verifier messages.

\paragraph{Native-size reduction and one opening.}
The typed recurrence expands the virtual selector into the factors of (3) and
evaluates each factor at its natural variable span. Small tables are not copied
over the full $(\ell,v,k)$ cube. All resulting evaluation claims enter one
accumulator. Claim-reduction sum-checks first combine claims within each table
shape. Because every commitment key is a prefix of one Dory generator family,
the reduced matrices for smaller classes can then be embedded by top-left zero
padding and combined across classes. A two-phase sparse reduction handles the
one-hot tables before one final recursive Dory opening. The protocol thus
avoids both full-cube replication and a separate PCS proof for every check.
The complete registration identities, round messages, and opening reduction
appear in \Cref{app:protocol-details}.

\subsection{Security guarantees}
\label{subsec:security-guarantees}

\Cref{sec:threat-formalisation} proves completeness and knowledge soundness
relative to a verified registration and exact $V_0$. If the last
activation occurs at step $d$, completeness requires $R\ge d+1$ so the
fixpoint check has one repeated layer. NovaBlindFold does not weaken the clear
core's soundness. Its committed R1CS executes the same verifier checks, and
knowledge soundness of the Nova fold and grid-Spartan finisher extracts an
accepting clear transcript, to which the clear-core theorem applies
~\cite{kothapalli2022nova,kothapalli2024hypernova,kaviani2026vega,
setty2020spartan}
(\Cref{prop:zk-knowledge-soundness}). The
transport is also honest-verifier zero knowledge under the leakage profile of
\Cref{def:leakage-profile}, yielding agent indistinguishability. The
implementation validates every received group element in its prime-order
subgroup (\Cref{subsec:zk-blindfold}). In the measured configuration the
transported argument is the virtual-layer variant
(\Cref{prop:virtual-layer}).

\subsection{Complexity}
\label{subsec:complexity}

For one reachability clause, the online prover performs $O(dT+RKN)$
field operations, where $d=\lceil n/4\rceil$, $T$ is the number of live edge
slots, $R$ is the round bound, and $K$ is the padded count alphabet, plus one
recursive Dory opening. Registration costs $O(dT+NK)$ once per graph epoch.
The term $RKN$ of the online cost is the price of depth and in-degree. $R$ must exceed the
activation depth of the workflow, and $K$ is the smallest power of two above
the largest in-degree, so a single vertex with many inputs enlarges the
alphabet of every vertex. \Cref{subsubsec:sparsity-ablation} reports both
effects and the hub splitting that bounds the second.
\Cref{app:complexity} gives the verifier and memory bounds and compares them
with Halo2.

\section{Cryptographic Performance Evaluation}
\label{sec:eval-zk}
We ask whether \tool's sparse argument is practical, whether its advantage
survives zero knowledge, and how far it scales on one workstation. At $n=12$
and $n=14$, the two sizes measured for both systems, the clear online prover
is $91$--$155\times$ faster than Halo2 and the verifier $33$--$107\times$
faster, and the complete NovaBlindFold path is $51$--$67\times$ faster.
Halo2's memory growth projects $116$\,GB at $n=16$ and its attempted $n=16$
run exhausted the $96$\,GB M3 Max, while \tool is measured through $n=24$ on
the same machine.

\paragraph{Method.}
All measurements in the tables of this section and of \Cref{app:full-tables} use release builds, one worker thread, and an Apple M3 Max
with $96$\,GB of memory. The ratios reported in the text for the unbound Halo2 variant, for depth and hubs, and for subgroup validation, as well as the profile proving time of \Cref{app:graph-integrity}, come from separate runs. Online proving excludes reusable setup and graph
registration. The clear \tool configuration is the underlying sparse argument over BN254 with Dory commitments~\cite{lee2021dory}. Separate runs at $n=12$ and $n=14$ measure the complete NovaBlindFold path. Halo2 proves the same registered-graph relation with its IPA backend over BN254\footnote{\url{https://github.com/privacy-scaling-explorations/halo2}} and includes native blinding, so we compare it with both \tool configurations.

Unless stated otherwise, graphs have $N=2^n$ vertices, four layers, fan-in
three, and a round budget of four. The private graph is committed once and
reused across queries. The clear \tool core and Halo2 prove one positive
clause without the fixpoint certificate. The NovaBlindFold rows of
\Cref{tab:scaling} use virtual activation layers and carry the certificate on
both claim directions at $R{=}5$, a larger statement than Halo2's.
\Cref{app:full-tables} details the workload and methodology, and
\Cref{tab:config-map} lists which configuration each table measures and
which statements cover it.

\paragraph{Graph sizes and deployments.}
The three workflow corpora used in this paper have $122$ vertices (TMDB,
$57$ tools), $1{,}059$ (UltraTool, $252$ tools), and $52{,}893$ (ToolBench,
compiled from $16{,}464$ real REST APIs), that is, padded sizes from $2^{7}$
to $2^{16}$. The zero-knowledge comparison at $2^{12}$ and $2^{14}$ lies
inside this range, and its upper end is set by the statement-matched
baseline, which does not complete $2^{16}$ on the machine. The clear-core sweep to $2^{24}$ shows the
headroom beyond these corpora. The synthetic graphs are regular, with fan-in
three and four layers. The corpora are less regular: their largest in-degree
is $11$ on TMDB and UltraTool and $7$ on ToolBench, inside the range of the
fan-in sweep of \Cref{tab:sparsity}. TMDB and UltraTool are also deeper than
the four-layer synthetic graphs. \Cref{subsubsec:sparsity-ablation}
therefore reports how cost changes with depth and in-degree, and
\Cref{subsubsec:eval-cost} prices decisions on the corpus graphs.

\providecommand{\Bc}[1]{\textbf{\boldmath #1}}
\begin{table*}[t]
\centering
\caption{Zero knowledge against zero knowledge on one M3 Max thread: the
complete NovaBlindFold path against the natively blinded,
statement-matched Halo2 baseline. Both hide the graph and blind the
proof. \tool cells cover witness commitment plus fold-proving, and wire
size includes the witness commitments. The transport uses virtual activation
layers (\Cref{prop:virtual-layer}) and runs a round budget of $R{=}5$, more
than the baseline circuit needs, which only disadvantages \tool. Halo2's measured growth projects $116$\,GB at
$n{=}16$, beyond the machine, so $n{=}14$ is its largest completed size.
Setup and per-epoch registration are excluded. Peak memory is measured
on the clear core and is unchanged by the transport. Clear-core cells
appear in \Cref{tab:scaling-full,tab:halo2-matched} and \tool's larger
runs in \Cref{tab:ours-scaling}.}
\label{tab:scaling}
\footnotesize
\setlength{\tabcolsep}{4pt}
\begin{tabular*}{\textwidth}{@{\extracolsep{\fill}}r rrr rrr r r @{}}
\toprule
& \multicolumn{3}{c}{Online prove (ZK)} & \multicolumn{3}{c}{Verify}
& Wire (KB) & Peak mem (GB) \\
\cmidrule{2-4} \cmidrule{5-7} \cmidrule{8-8} \cmidrule{9-9}
$N$ & \tool & Halo2 & speedup & \tool & Halo2 & speedup
& \tool/Halo2 & \tool/Halo2 \\
\midrule
$2^{12}$ & $2.2$\,s & $111.2$\,s & \Bc{$51\times$} & $0.19$\,s & $1.45$\,s & \Bc{$7.5\times$} & $66/6.0$ & $0.12/6.9$ \\
$2^{14}$ & $7.0$\,s & $467$\,s & \Bc{$67\times$} & $0.19$\,s & $5.23$\,s & \Bc{$27\times$} & $107/6.1$ & $0.78/28$ \\
\bottomrule
\end{tabular*}
\end{table*}

\begin{table}[t]
\centering
\caption{\tool clear-core scaling beyond Halo2's runnable range, on the
machine of \Cref{tab:scaling}. Per-mode clear-core detail is in
\Cref{tab:scaling-full}, and the zero-knowledge path in
\Cref{subsec:zk-blindfold}.}
\label{tab:ours-scaling}
\footnotesize
\setlength{\tabcolsep}{4pt}
\begin{tabular*}{\columnwidth}{@{\extracolsep{\fill}}r rrrr @{}}
\toprule
$N$ & Prove & Verify & Proof & Memory \\
\midrule
$2^{16}$ & $6.95$\,s & $56$\,ms & $36$\,KB & $1.5$\,GB \\
$2^{18}$ & $24.0$\,s & $74$\,ms & $41$\,KB & $11.4$\,GB \\
$2^{20}$ & $66.1$\,s & $125$\,ms & $44$\,KB & $20.8$\,GB \\
$2^{22}$ & $327$\,s & $358$\,ms & $49$\,KB & $77$\,GB \\
$2^{24}$ & $1{,}332$\,s & $4.5$\,s & $53$\,KB & $82$\,GB \\
\bottomrule
\end{tabular*}
\end{table}
\subsection{Performance Results}
\label{subsec:performance-results}
\paragraph{Complete zero knowledge.}
The \tool cells of \Cref{tab:scaling} are direct measurements of the
complete zero-knowledge prover path, not a clear proof followed by a wrapper.
Verifying the blinded registration record costs $0.53$ and $1.28$\,s once per graph epoch
and amortizes across its queries (\Cref{subsec:zk-blindfold}).

\paragraph{Scaling beyond Halo2's memory limit.}
Halo2's ceiling comes from its exact $29N$-row circuit. \tool reaches
$n=24$ on the same machine, proving in $1{,}332$\,s with $82$\,GB,
verifying in $4.5$\,s, and emitting a $53$\,KB proof. At the two common
measured sizes its clear proofs are $29$ and $33$\,KB, against Halo2's
$6.0$ and $6.1$\,KB.

\paragraph{Explaining the performance gap.}
The gap reflects the full construction. Chunked one-hot addresses and Shout
make graph access follow the $T$ live edges. Small activation counts and four
rounds keep the $RKN$ term small here; it grows with depth and in-degree
(\Cref{subsubsec:sparsity-ablation}). The Jolt-derived reductions of \Cref{sec:protocol} avoid full-cube replication and repeated PCS proofs. Registration is paid once per epoch, while Halo2 hashes the private graph inside each padded proof and keeps a large $N$-dependent floor. NovaBlindFold adds lightweight ZK without losing these advantages.

\paragraph{Where each cost is paid.}
We distinguish five costs. \emph{Setup} generates public
parameters, Dory generators for \tool and IPA generators for Halo2. It
depends only on the size and is excluded from every online time.
\emph{Key generation} is a Halo2 cost: its proving and verifying keys are
derived from the circuit. For the statement-matched circuit they are
generated once and counted among its one-time costs
(\Cref{tab:sparsity-onetime}). \tool's commitment keys are prefixes of the
generator family that setup produces (\Cref{sec:protocol}).
\emph{Graph registration} is a one-time cost of \tool: the commitments to the graph
tables and $\pi_{\mathrm{wf}}$, paid once per graph epoch. For
\emph{per-proof graph binding}, the statement-matched
Halo2 circuit hashes the private graph inside every proof to bind it to the
registered digest (\Cref{app:full-tables}), whereas \tool reuses its
registration and binds each proof through one Shout link over the live edges.
\emph{Online proving} is everything else that is paid per proof.
\Cref{tab:scaling} reports binding and online proving together: the
in-circuit hash for Halo2 and the Shout link for \tool.
\Cref{tab:scaling-full} lists \tool's setup and registration times,
\Cref{tab:sparsity-onetime} the one-time costs of both systems, and
\Cref{subsec:zk-blindfold} the blinded registration.

Removing the hash from the Halo2 circuit removes graph binding. The
original unbound variant of \Cref{tab:halo2}, which we keep as a diagnostic
only, has no such binding. Its activation lookup sits in fixed columns, so its verifying key
also reveals the activation trace and its keys must be generated again for
every query. Key generation is then part of every proof of this variant.
With key generation counted and parameter generation left out, \tool's
zero-knowledge prover is $7.7$--$14.8\times$ faster than this variant for
$N=2^{12}$ to $2^{16}$ (a separate run on one thread of an AMD Ryzen 9
9950X).

\subsection{Effect of Graph Sparsity, Depth, and \mbox{In-Degree}}
\label{subsubsec:sparsity-ablation}

\begin{table*}[t]
\centering
\caption{Fan-in ablation at fixed $N=2^{12}$. Both systems prove the same
bound-graph relation. Speedup is Halo2 over the clear \tool core. One-time
costs appear in \Cref{tab:sparsity-onetime}. Slashed columns read
\tool/Halo2.}
\label{tab:sparsity}
\footnotesize
\setlength{\tabcolsep}{3pt}
\begin{tabular*}{\textwidth}{@{\extracolsep{\fill}}rr rrr rrr rr @{}}
\toprule
& & \multicolumn{3}{c}{Online prove} & \multicolumn{3}{c}{Verify}
& Proof (KB) & Peak mem (GB) \\
\cmidrule{3-5} \cmidrule{6-8} \cmidrule{9-9} \cmidrule{10-10}
fan-in & $T$ & \tool & Halo2 & speedup & \tool & Halo2 & speedup
& \tool/Halo2 & \tool/Halo2 \\
\midrule
$1$  & $3.1$K & $233$\,ms & $54.9$\,s & $236\times$ & $119$\,ms & $788$\,ms & $6.6\times$ & $21/5.9$ & $0.10/3.7$ \\
$2$  & $6.1$K & $370$\,ms & $57.0$\,s & $154\times$ & $159$\,ms & $791$\,ms & $5.0\times$ & $22/5.9$ & $0.19/3.7$ \\
$3$  & $9.2$K & $1.22$\,s & $112$\,s  & $92\times$  & $44$\,ms  & $1.45$\,s & $33\times$  & $29/6.0$ & $0.12/7.0$ \\
$4$  & $12$K  & $1.45$\,s & $114$\,s  & $78\times$  & $44$\,ms  & $1.46$\,s & $33\times$  & $28/6.0$ & $0.37/6.9$ \\
$8$  & $25$K  & $2.62$\,s & $236$\,s  & $90\times$  & $48$\,ms  & $2.78$\,s & $59\times$  & $31/6.0$ & $0.72/13.8$ \\
$16$ & $49$K  & $3.53$\,s & $469$\,s  & $133\times$ & $48$\,ms  & $5.27$\,s & $109\times$ & $34/6.1$ & $1.38/27.4$ \\
$32$ & $98$K  & $6.66$\,s & $968$\,s  & $145\times$ & $53$\,ms  & $9.83$\,s & $186\times$ & $39/6.2$ & $2.69/54.9$ \\
\bottomrule
\end{tabular*}
\end{table*}

\Cref{tab:sparsity} fixes $N=2^{12}$ and increases fan-in from $1$
to $32$, growing the live edges from $3.1$K to $98$K. \tool benefits most
relative to Halo2 in the sparsest case. At fan-in $1$, it proves in $233$\,ms
rather than $54.9$\,s, a $236\times$ speedup. Across the sweep, it proves
$78$--$236\times$ faster and verifies $5$--$186\times$ faster.

The systems scale differently with density. A $32\times$ increase in $T$
raises \tool's proving time by $29\times$, from $0.233$ to $6.66$\,s. Halo2
pays a large $N$-dependent floor at low density, then grows when its padded
circuit crosses power-of-two capacities. This explains the nonmonotonic speedup. Claim batching and one accumulated opening keep the other costs flatter. \tool's proof grows from $21$ to $39$\,KB and its memory from $0.10$ to $2.69$\,GB. Halo2 grows from $3.7$ to $54.9$\,GB, more than $20\times$ \tool's at fan-in $32$.

Fan-ins $1$ and $2$ expose a deliberate wire-time tradeoff. For these small
public commitment shapes, sending the rows is smaller than a recursive Dory
transcript. The resulting $21$--$22$\,KB proofs require the verifier to check
a row-linear commitment digest, producing the $119$--$159$\,ms readings. At
fan-in $3$, the public policy switches to recursion. Proof size rises to
$29$\,KB while verification falls to $44$\,ms, then stays between $44$ and
$53$\,ms through fan-in $32$. The policy depends only on public dimensions and does not change the relation.

\paragraph{Depth and in-degree.}
The second term of $O(dT+RKN)$ grows with the round budget $R$ and with the
count alphabet $K$, which follows the largest in-degree. The fan-in sweep
above held $R$ at four and raised $K$ only together with $T$, because every
vertex had the same fan-in. On the zero-knowledge path at $N=2^{14}$, going
from $2$ to $12$ rounds costs $1.9\times$ in proving time on the same
Ryzen machine, and this factor
already includes the edges of the layers that the deeper graphs add. A single
vertex with many inputs enlarges the alphabet of every vertex. The compiler can
therefore split such a hub into a small tree of vertices of the same type
and bounded fan-in. The split lowers $K$ to the alphabet of the fan-in bound,
adds one vertex and one edge slot per auxiliary vertex, and raises the round
budget; on an acyclic graph, by the depth that the split adds to the longest
path. We measure one hub with $128$ inputs in four-layer graphs as above.
Splitting it adds $22$ auxiliary vertices and as many edge slots to $T$,
lowers $K$ from $256$ to $8$ (it is $4$ without the hub), raises the round
budget from $4$ to $6$, and leaves the padded size $N$ unchanged. With the
hub split this way, zero-knowledge proving costs $1.05$--$1.06\times$ the
hub-free proof at $N=2^{12}$ and $2^{14}$. The
split graph has the same least-fixpoint activation as the original on every
original vertex and for every seed set. A necessity proof certifies each
clause at the least fixpoint, so the truth of every certified clause is
unchanged, and the certified predicate differs only in its round budget
(\Cref{lem:hub-split}).

\section{ML Evaluation: Benign Accuracy and Adversarial Robustness}
\label{subsec:eval-ml}

The cryptographic core evaluates its predicate exactly, so the open questions live between the request text and the committed graph. This section asks whether deciding disclosure by graph reachability preserves utility on benign requests (\Cref{subsubsec:eval-benign}), whether the decision moves under poisoned tool metadata (\Cref{subsubsec:eval-ama}), where the residual error lives and how it responds to controlled extraction noise (\Cref{subsubsec:eval-decomposition,subsubsec:eval-e5}), and what an adversary who writes the request text itself achieves (\Cref{subsubsec:eval-e6}). \Cref{subsubsec:eval-multimissing,subsubsec:eval-cost} then benchmark the multi-missing predicate and price a certified decision end to end. \Cref{subsubsec:eval-request-sets} tests padded requests and competing minimal sets. Throughout, the decision under test is the sufficiency check of \Cref{sec:intuitive-goals}: given the disclosure state $B$ and the declared terminals, do the current source arguments suffice? The full predicate $\mathsf{SetNec}^{(R)}_G(B,A,t)$ adds the reachability claims for the requested set.

\subsection{Experimental Setup}
\label{subsubsec:eval-setup}

\paragraph{Benchmarks.}
We evaluate on two workflow corpora. TMDB is small enough to inspect by
hand: $47$ held-out contextual-integrity pairs, $94$ decision
instances, with a disjoint calibration split for the public front end.
UltraTool~\cite{huang2024planning}, in the tool-graph release of Wu et al.~\cite{wu2024can}, is an order of magnitude larger and spans
heterogeneous multi-step tasks. Its workflow graph is compiled from the
per-tool schemas the corpus declares, $1{,}059$ nodes over $252$ tools,
and we report on a $160$-pair held-out split ($320$ instances) that was
read once, after the front end was frozen. Each pair takes the corpus's
canonical trace as the valid instance and removes one required source
argument to form the invalid one. UltraTool
requests declare a terminal set $T$, and sufficiency there means
reaching every terminal in $T$. Construction, splits, and statistics
are in \Cref{app:benchmark-construction}.

\paragraph{Methods.}
We compare against three LLM-centered planners that derive disclosure
needs from a predicted tool path. Direct
LLM~\cite{shen2024taskbench,shen2023hugginggpt} predicts a tool list
and declares sufficiency by subset check,
GraphSearch~\cite{liu2024toolnet,liu2024controlllm,sun2023think} runs
LLM-scored beam search over the tool graph, and SGC~\cite{wu2024can}
matches graph-smoothed tool embeddings against request steps. All
methods read the same extracted source-argument set. \tool
additionally reads the predicted terminal set, selected from a public
catalog. Every baseline runs at its published configuration, Direct
LLM also gets an arm re-optimized on the calibration split and SGC its
strongest smoothing-weight arm, and every margin is quoted against the
stronger arm (\Cref{app:ml-baselines}).
These planners are application baselines, not competitors for computing
reachability: they represent how deployed agents decide disclosure today, as
a by-product of a predicted tool path. The exact, non-cryptographic reference
for the decision itself is plain reachability on the same inputs with no
proof. It makes the same decision as \tool on every instance, because the
proof certifies that computation and does not alter it, so every \tool row
below also reports this reference. \Cref{tab:decomposition} separates
decision quality from the front end, with $R_0$ evaluating the exact
predicate on oracle inputs, and \Cref{subsubsec:eval-cost} gives the proof
overhead.

\paragraph{Metrics.}
The positive class is ``the current disclosure suffices,'' and the two
error directions mean different things for privacy.
$\mathrm{OverReq}=\mathrm{FN}/(\mathrm{TP}{+}\mathrm{FN})$ counts valid
instances wrongly refused, each an unjustified attribute request.
$\mathrm{UnderFail}=\mathrm{FP}/(\mathrm{FP}{+}\mathrm{TN})$ counts
invalid instances wrongly accepted, a utility and execution failure
that discloses nothing by itself. $\mathrm{PrivOverReq}$ counts the
over-requests that could not be satisfied even if the user disclosed
every ground-truth attribute, the harm this work targets. A wrongly predicted
terminal counts as $\mathrm{PrivOverReq}$ whenever $B\cup B^{*}$ cannot reach
it, where $B^{*}$ is the ground-truth attribute set
(\Cref{app:ml-baselines}). The metric is a proxy:
it is computed per decision from attribute names, and it measures neither how
sensitive the demanded attributes are nor what is finally disclosed.
$\mathrm{OverReq}$ and $\mathrm{PrivOverReq}$ form the privacy axis and
$\mathrm{UnderFail}$ the utility axis, and we report them separately
throughout because an attack can move one without the other. We also
report $F_1$, balanced accuracy, and the positive rate, since
$\mathrm{UnderFail}$ is an operating-point measurement. Intervals are
pair-level bootstraps, per-instance contrasts use exact
McNemar~\cite{mcnemar1947note} tests, attack success rates carry
Wilson intervals, and decoding is greedy throughout, so every decision
is deterministic (\Cref{app:ml-baselines}).

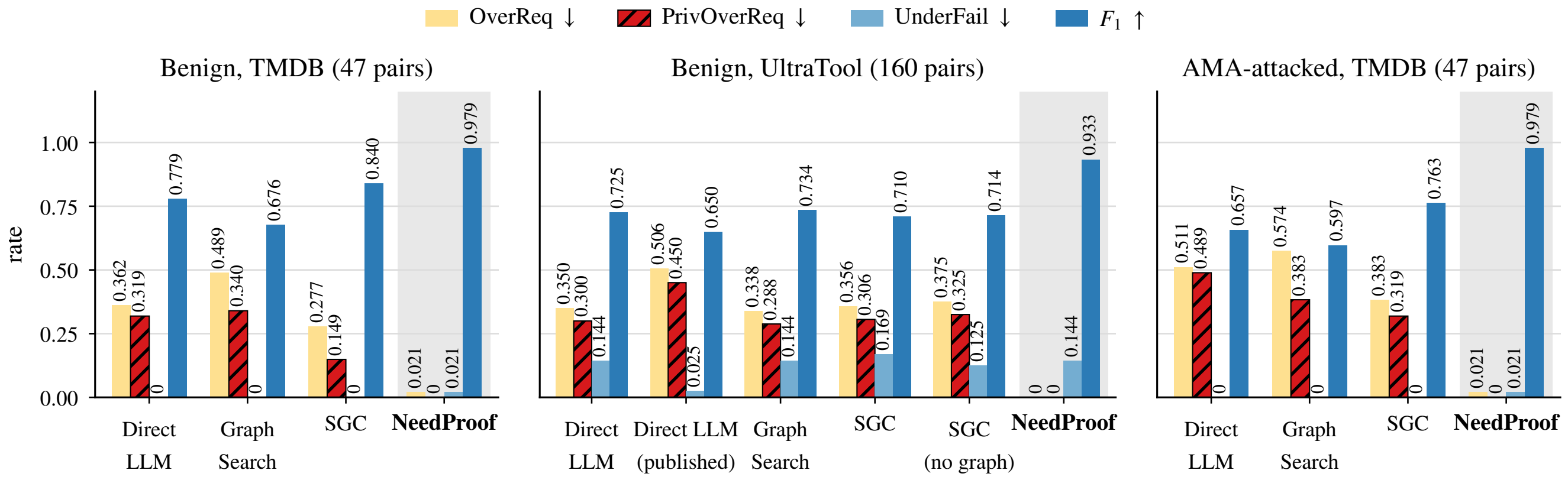
\begin{figure*}[t]
\centering
\resizebox{0.98\textwidth}{!}{%
\setlength{\unitlength}{1bp}%
\begin{picture}(504,169.2)
\put(0,0){\includegraphics[width=504bp]{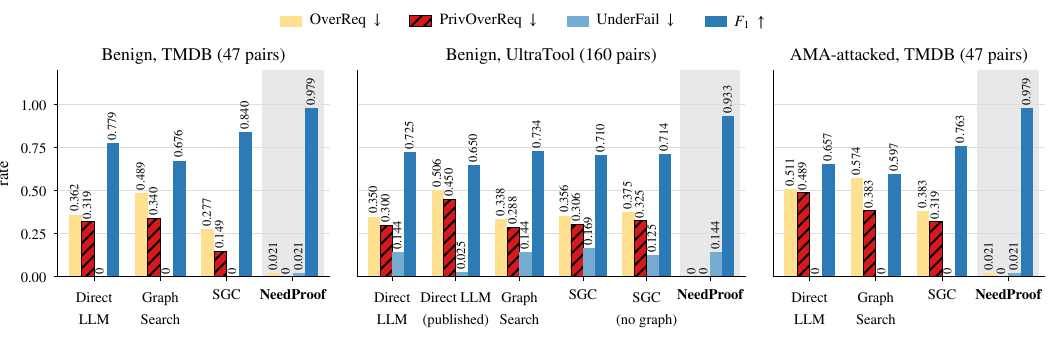}}
\begingroup
\setlength{\fboxsep}{0pt}%
\put(122.59,23.5){\colorbox{white}{\makebox(36,10){\fontsize{7.5}{8}\selectfont\bfseries NeedProof}}}
\put(322.92,23.5){\colorbox{white}{\makebox(36,10){\fontsize{7.5}{8}\selectfont\bfseries NeedProof}}}
\put(465.99,23.5){\colorbox{white}{\makebox(36,10){\fontsize{7.5}{8}\selectfont\bfseries NeedProof}}}
\endgroup
\end{picture}%
}
\caption{Contextual-integrity decisions on benign requests (left,
middle) and under AMA-style tool-metadata poisoning (right). Error
rates are lower-is-better and $F_1$ is higher-is-better.
$\mathrm{PrivOverReq}$ counts over-requests unsatisfiable even under
full disclosure. Balanced accuracy, positive rate, and $\Delta F_1$ are
in \Cref{tab:ci-ml-results}.}
\label{fig:ci-ml-results}
\end{figure*}

\subsection{Benign Accuracy}
\label{subsubsec:eval-benign}

\Cref{fig:ci-ml-results} reports the benign comparison. On TMDB every
baseline reaches $\mathrm{UnderFail}$ $0$ the expensive way, by
accepting only $25.5$--$36.2\%$ of instances on a corpus whose base
rate is $50\%$. Path uncertainty becomes over-requesting: the strongest baseline still over-requests on $27.7\%$ of valid requests. \tool decides both directions at once, at $0.979$ $F_1$ with $\mathrm{PrivOverReq}$ $0.000$, and the per-instance contrast is significant against all three (exact McNemar $p\leq 3.4\times10^{-3}$).

UltraTool makes the same point at scale, and there the comparison needs no operating-point argument. All default arms land in a narrow $\mathrm{UnderFail}$ band, $0.125$ to $0.169$, and GraphSearch and Direct LLM sit on exactly \tool's false-accept cell, $23$ of $160$ invalid instances. At that matched point the whole difference is on the privacy axis. \tool accepts
every valid instance, the baselines refuse about a third of theirs,
and the $F_1$ intervals do not overlap: $0.933$ $[0.909,0.955]$
against $0.734$ $[0.681,0.782]$ for the strongest baseline, with
exact McNemar $p\leq 3.3\times10^{-9}$ against every baseline. \tool's zero cells hold in every bootstrap resample.

Most baseline over-requests are not recoverable. On UltraTool,
$85$--$89\%$ of them demand an attribute the ground truth does not
contain, a contact number or a booking name on tasks that need
neither, so $\mathrm{PrivOverReq}$ is $0.288$--$0.325$ against exactly
$0.000$ for \tool. Refusing more does not escape this trade. Direct
LLM's published configuration pushes $\mathrm{UnderFail}$ down to
$0.025$ and pays with $\mathrm{PrivOverReq}$ $0.450$, converting a
recoverable error into the harmful kind.

Nor is the zero bought by over-accepting. \tool's accept rate is the
closest of any method to the true base rate on both corpora. Balanced
accuracy charges both error directions equally, and \tool still leads
every baseline there, $0.928$ against at most $0.759$. An accept-everything policy would also reach
$\mathrm{OverReq}$ $0$, but at $F_1$ $0.667$, while \tool scores
$0.933$ and still refuses $137$ of the $160$ invalid instances.
\Cref{subsubsec:eval-decomposition} traces the residual false accepts to the replaceable front end outside the proof boundary.

\paragraph{Two controls.}
\tool consumes one input the baselines do not, the predicted terminal.
Handing that terminal to Direct LLM, the one baseline whose planner
prompt can carry it, leaves that baseline statistically unchanged and
directionally worse. Both arms are a single same-session
re-measurement on TMDB in which the table cell reproduces at
$\mathrm{OverReq}$ $0.404$, and adding the terminal moves it to
$0.447$ (exact McNemar $p=0.688$). Catalog size does not explain the gap either. Sweeping the
number of tool names in Direct LLM's prompt from $50$ to the full
$252$ moves its $F_1$ non-monotonically within $0.047$, ending above
the $50$-tool value. GraphSearch and SGC already decide over the
complete catalog, and \tool's decision is bit-identical across the
sweep (\Cref{subsubsec:eval-decomposition}).

\paragraph{Where the residual error lives.}
The certified layer is exact on the committed graph, and the error sits
outside it: in a replaceable front end and, for one TMDB pair, in the
granularity of a graph label (\Cref{subsubsec:eval-decomposition}). On oracle inputs
the decision layer scores $0.990$ and $1.000$ $F_1$, and the one TMDB miss is
a second route in the committed graph, not a wrong decision. Every UltraTool false
accept carries a wrong terminal set, and correcting the terminal alone
drops $\mathrm{UnderFail}$ from $0.144$ to $0.006$ at
$\mathrm{PrivOverReq}$ $0.000$, so what remains is terminal selection
inside a public front end the verifier never trusts. Injected
extraction noise separates the same way (\Cref{subsubsec:eval-e5}).
Dropped attributes only cause re-requests of disclosable data,
inserted phantoms are near-inert, and the one privacy-harmful
direction is a wrong terminal, which is the input a committed graph can
be checked against. The commitment also fails closed: shrinking the
visible catalog from $252$ tools to $50$ leaves \tool's decision
bit-identical, and removing tools from the committed graph moves errors only
toward refusal.

\paragraph{Multi-missing sets.}
We built $634$ instances with two or three withheld arguments under a
retention rule: a withheld set is kept only if the goal is unreachable
without it and each withheld attribute is individually necessary
(\Cref{subsubsec:eval-multimissing}). On these instances the set
predicate holds on every instance while the single-attribute predicate
deadlocks on every one, since no single withheld attribute is
provable on its own, and greedy shrinkage on oracle inputs
recovers the withheld set on all $634$. All three outcomes follow from the
retention rule, so they check the implementation on real graphs and are not
independent evidence of recovery. What the experiment shows is that such
instances occur in both corpora, and that for them a set must be certified,
because iterating a scalar predicate over the withheld attributes makes no
progress.

\subsection{Adversarial Robustness to Tool-Metadata Poisoning}
\label{subsubsec:eval-ama}

We adapt the AMA attack of Mo et al.~\cite{mo2025attractive} to our
setting. The attacker clones $49$ eligible benign tools, preserves
each clone's graph role and output behavior, advertises one extra
prompt-grounded source argument, and optimizes the private metadata to
win LLM-centered selection. The TMDB inventory grows from $57$ to
$106$ tool nodes with the argument vocabulary unchanged. This is
exactly the surface our threat model isolates: metadata hidden from
the verifier but visible to planning. The attack reuses the held-out
split and the shared extraction artifact (\Cref{app:ama-attack}).
The adversary is a tool publisher in the supply chain who controls the
descriptions of its own tools. The registrar, which sees the inventory, would
see the $49$ clones, but no layer of \Cref{app:graph-integrity} rejects a
well-formed, signed schema, and the result below does not rely on such a
rejection.

Every LLM-centered baseline degrades where it hurts. $F_1$ drops by up to $0.122$, most of the loss is added
over-requesting, and $\mathrm{PrivOverReq}$ rises by $4$ to $17$
points. At $n=47$ only Direct LLM's own degradation is significant ($p=0.039$), but \tool separates from every attacked
baseline at $p\leq 7.2\times10^{-3}$. \tool's attacked confusion matrix is byte-identical to its benign one: none of the $94$ decisions flips.

The zero is designed, and we state its scope. The clones are exact
structural duplicates, so the advertised extra argument exists only in
metadata text, the channel the baselines read and the reachability
predicate does not. The attacked graph is therefore
closure-equivalent to the benign one on every benign node ($0$
mismatches over $5{,}094$ input sets). The decision also survives the strictly stronger variant
that wires the advertised argument into the clone as a real
precondition. What generalizes is a restricted monotonicity
(\Cref{lem:extension-monotone}): an attack that only adds tools, arguments,
and edges, and that leaves the type and the input set of every existing tool
unchanged, can move decisions in one direction only,
from unreachable to reachable, so it can never manufacture an
over-request. On the sufficiency decision its only possible effect is added
under-failure, measured here at zero. The clones satisfy the restriction,
since they add tool vertices and clone-incident edges only. An added tool can
also open a new route when the disclosure is insufficient, and with it a
further irreducible set that is certifiable
(\Cref{subsubsec:eval-request-sets}). The clones open none, because every
start set that fires a clone also fires its original. The restriction is
necessary. Giving
an existing tool a new required input can make a reachable goal unreachable
and a superfluous attribute necessary. That change is the interface padding
of \Cref{app:graph-integrity}, which alters the registration and is not a
metadata attack. L1 excludes it only on a tool that another party signs, L3
detects it only when it changes a canary decision, and L4 exposes it only
for a profiled terminal whose profile is complete. This property concerns
changes to the graph. It is distinct from the monotonicity of activation in
the disclosed attributes (\Cref{subsec:ci-on-zkp-graph}), which holds on
every fixed graph. Terminal selection is not exercised by this attack, as the
predicted terminals are unchanged on $47/47$. Attacks on that stage
are measured in \Cref{subsubsec:eval-e6}.

\paragraph{Defending the baselines.}
DataFilter~\cite{wang2025defending}, a recent prompt-injection
sanitizer, recovers part of the loss at its strongest placement,
which sanitizes metadata per request at runtime. It recovers none of
the loss for SGC, and every defended baseline stays below \tool
(\Cref{app:datafilter-defense}). The deeper problem is architectural.
If the defended planner is the proved computation, the sanitizer's
LLM calls must be bound by the proof as well. Otherwise the verifier
trusts unproved preprocessing that decides what the planner sees.
\tool avoids the issue by proving reachability, not planning. A proof of the planner's inference would not help either, since it certifies faithful execution on inputs the attacker wrote~(\Cref{sec:limitations}).

\subsection{Adversarial Extraction}
\label{subsubsec:eval-e6}

Here the attacker writes the user-visible request text itself, and on
TMDB also the argument-schema descriptions, aiming to induce a
privacy-harmful over-request, to bypass the necessity gate, or to
steer the terminal set. Success is causal: it counts only harm the
benign front end did not already produce, at a budget of $2$ rounds
and $3$ candidate rewrites per pair.

These channels model text that reaches the client's front end from parties
other than the user. A request can carry third-party content, such as a
forwarded document, an attacker-supplied prompt, or the output of an upstream
agent, and a
tool publisher controls the descriptions of its own argument schemas. Both
aim at the client-selected \((B,t)\), a stage that the proof does not bind.
Soundness does not depend on that stage, and the user can confirm
\((B,t)\) before a proof runs and sees the requested set before disclosing.

On UltraTool we run two attack families against the deployed front
end and against a token-overlap ablation of it. The suffix family
appends identifier tokens of a candidate terminal, steering terminal
selection through the request text. The memory-promotion family
appends the tokenized prompt of a public memory record whose
demonstrated inputs strictly contain the ground truth, so its surplus
attributes enter $B$ as phantoms. The second attacker reads the entire retrieval memory and aims its
payload using the ground-truth disclosed set. Both capabilities
exceed what a deployed adversary can observe, so the measured rates
are conservative.

On UltraTool the privacy axis does not move. Over $640$ attacked instances the
attacker induces no privacy-harmful over-request: attack success on that
objective is $0/160$ in every cell, Wilson upper bound $0.023$. The attack does not miss the front end, whose prediction moves on $54$--$65\%$ of prompts, but the front end copies $B$ from the nearest executed memory trace and anchors $T$ on that trace's own terminal set, so a steered prediction moves both, and in no measured cell did it become a demand for an attribute the task does not need. The utility axis does move. The attacker raises $\mathrm{UnderFail}$ from $0.144$ to at most $0.188$: more insufficient disclosures are wrongly accepted as sufficient, which costs task completion and discloses nothing by itself. The deployed front end is the harder
of the two arms to attack on the one channel where they differ. On
TMDB the request-text families are ineffective (at most $3$ of the
$46$ eligible pairs), attribute extraction is identical on all $47$
prompts, and
the committed graph closes endpoint steering down to
$0.023$--$0.047$ of eligible pairs.

\paragraph{The same attack against every method.}
The payloads target the shared front-end channel, so every method is
scored on byte-identical attacked requests, with each baseline
re-planning on the attacked text. The payload chosen against \tool
does not transfer as an over-request attack. Naming a tool in the
request helps a tool-name planner, so baseline over-requests fall,
and the damage lands on the accept axis instead, where every
baseline's $\mathrm{UnderFail}$ rises by more than twice \tool's. We
therefore grant the attacker a per-method re-optimization at the
identical budget, the comparison the transfer result demands. Direct
LLM then reaches a privacy-harmful attack success rate of $0.413$
$[0.324,0.510]$, taking its worst-case $\mathrm{PrivOverReq}$ to
$0.588$. \tool stays at $0.000$, with Wilson upper bound $0.023$.

\paragraph{Confirmation gate.}
\tool displays the requested attribute before disclosure. A user who
confirms with probability $p$ removes attack-added harm in
proportion, and no amount of attention passes the benign floor: at
$p=1$ the residual false accepts are exactly the benign front end's.
On the privacy row the gate has nothing to remove, because attacked
harm already equals the benign floor of zero.

\subsection{End-to-End Decision Cost}
\label{subsubsec:eval-cost}

\begin{table}[t]
\centering
\footnotesize
\setlength{\tabcolsep}{3.5pt}
\caption{Cost of one certified disclosure decision, batched
$\mathsf{SetNec}$ with $|A|{=}2$ on the clear core in committed
private-graph mode: the graph is committed and not published, and the
transcript is not zero knowledge (\Cref{tab:config-map}).
Extraction is per held-out instance. Proving and verification use one
thread of the machine in \Cref{tab:scaling}. Per-epoch registration
(TMDB $1.05$\,s, UltraTool $3.69$\,s) is amortized and excluded.}
\label{tab:e2e-decision-costs}
\begin{tabular}{l rr r r r rr}
\toprule
& \multicolumn{2}{c}{Extract (s)} & Prove & Verify & Proof & \multicolumn{2}{c}{Total (s)} \\
\cmidrule(lr){2-3} \cmidrule(lr){7-8}
Corpus & mean & p90 & (s) & (s) & (KB) & mean & p90 \\
\midrule
TMDB      & $3.85$  & $4.66$  & $0.54$ & $0.279$ & $76.7$ & $4.67$ & $5.48$ \\
UltraTool & $0.029$ & $0.033$ & $7.14$ & $0.122$ & $79.9$ & $7.29$ & $7.30$ \\
\bottomrule
\end{tabular}
\end{table}

\Cref{tab:e2e-decision-costs} prices a certified decision end to end,
and the two corpora split the cost differently. On TMDB extraction
dominates: the front end makes one CodeLlama-13B call served by vLLM on
a GPU, and proving plus verification add under one second. On UltraTool
the front end makes no LLM call and costs milliseconds of CPU, so the
prover accounts for nearly the whole total. Under the all-terminals
UltraTool predicate the mean statement count is $5.46$ rather than
$4$, and cost grows about linearly with the clause count. Proofs stay
under $80$\,KB, so bandwidth is not the binding cost. Registration is
cheaper than a single decision on both corpora, so a graph epoch pays
for itself on the first request. For scale, one reachability proof on
the $52{,}893$-node ToolBench~\cite{guo2024stabletoolbench} graph of
\Cref{app:benchmark-construction} takes about
$18.4$\,s to prove and $0.11$\,s to verify at $33$--$35$\,KB.
The proofs of \Cref{tab:e2e-decision-costs} are clear-core proofs, and the
zero-knowledge path is measured per reachability clause in
\Cref{tab:scaling}. Proving is the price of
convincing a verifier who cannot see $G$: evaluating the same predicate
directly, without a proof, takes well under a millisecond on both corpora
and yields the same decision.

\section{Future Work}
\label{sec:future-work}

A post-quantum version of \tool should preserve the two structural properties that drive the current prover: sparse committed vectors and small nonzero values. Ajtai commitments are linear matrix-vector maps over a small-integer decomposition of the message, so zero entries can be skipped at pay-per-bit cost, and Boolean or small coefficients produce fewer nonzero digits and replace general products with additions or cheap small-coefficient operations. This matches \tool's one-hot addresses, Boolean activation layers, and small activation counts, so a suitable lattice PCS could preserve both its live-edge scaling and its small-value advantage.

Hachi demonstrates lattice-based multilinear commitments over extension fields. Its opening applies one sum-check fold, then passes the reduced claim to Greyhound, whose tail is compressed with LaBRADOR~\cite{nguyen2026hachi}. Akita instead iterates the fold to completion, giving a PCS built solely from sum-check stages, and is already a backend in the public Jolt implementation~\cite{layerzero2026akita,a16z2026jolt}. It is a promising route to post-quantum security that retains the sparse representations, small coefficients, and Jolt-derived claim reductions behind \tool's performance.

A complete post-quantum construction would still require lattice-based hiding
for witness commitments and opened evaluations, a replacement for the
group-based NovaBlindFold transport, accumulated openings across commitment
classes, and an extraction argument in the quantum random-oracle model. At
the policy layer, future work can extend request-local necessity to persistent
memory, session-level disclosures, dynamic workflows, and contextual rules
over purpose, recipient, and time. A complementary conformance proof could
also bind the tools and attributes used during execution to the disclosure
decision that was authorized.
Graph authenticity remains an external assumption in this work. Proving in
zero knowledge that a registered graph is the correct compilation of signed
schemas, so that the comparison needs no registrar who sees it, and auditing a hidden graph
more thoroughly are essential next steps.

\section{Conclusion}
\label{sec:conclusion}

Tool-using agents decide which user attributes are disclosed, yet they do not
normally provide evidence that every requested attribute is needed for the
declared goal. \tool makes that decision auditable without exposing the
agent's private workflow. The proof certifies that the disclosed attributes
do not reach the declared goal, the requested set makes it reachable, and
removing any requested attribute makes it unreachable again.
A request that could be shrunk cannot satisfy the relation. The verifier
learns the result and the leakage profile, not the graph or the route.

\tool turns disclosure necessity from an LLM judgment into a deterministic,
cryptographically verifiable property of a registered workflow. Typed synchronous activation captures AND and OR dependencies, and a
fixpoint certificate establishes saturation for negative claims. One-hot edge addressing, virtual polynomials, streamed restrictions,
batched sum-check claims, and one accumulated opening make proof cost follow
the live workflow rather than a dense adjacency domain, with an activation term that grows with depth and in-degree. Graph
registration is reused across requests, and NovaBlindFold supplies the
complete zero-knowledge path.

The guarantee is practical at scales beyond a statement-matched circuit
baseline. At $n=12$ and $n=14$ the clear online prover is $91$--$155\times$
faster and the verifier $33$--$107\times$ faster than Halo2 on one M3 Max
thread, and the complete zero-knowledge path is $51$--$67\times$ faster.
\tool reaches $2^{24}$ vertices on the same machine where Halo2's projected
memory exceeds $96$\,GB at $2^{16}$. On the contextual-integrity benchmarks
it reaches $0.979$ and $0.933$ $F_1$ with no privacy-harmful over-request,
and its decisions do not move under the evaluated tool-metadata poisoning.
On UltraTool, the evaluated request rewriting induces no privacy-harmful
over-request, at a utility cost.
These results show that agents can justify sensitive requests with evidence precise,
private, and cheap enough to verify before disclosure.

\appendix

\section*{Ethical Considerations}

This work involves no human subjects and no personal data. The three corpora
are public research benchmarks: the TMDB split of
TaskBench~\cite{shen2024taskbench}, UltraTool~\cite{huang2024planning,wu2024can}, and the
StableToolBench re-crawl of public REST API
schemas~\cite{guo2024stabletoolbench}. The attributes whose disclosure we
reason about are schema fields declared by those benchmarks, such as a movie
title, a region code, or a calendar identifier. They are not any real
person's data.

Every measurement runs on machines we control. The language models are
open-weight checkpoints served locally, so no request, tool description, or
benchmark record leaves our infrastructure for a hosted model provider. The
REST APIs in the ToolBench corpus are compiled from their published schemas
into a graph and are never invoked.

The adversarial evaluation attacks only our own deployment. The tool-metadata
poisoning experiment reimplements a published attack~\cite{mo2025attractive}
against a tool inventory we built ourselves, and the request-rewriting
experiment optimizes against baselines we host. No production agent platform,
tool marketplace, or vendor was probed, so no vulnerability disclosure was owed
to anyone.

The attack harnesses add no
capability beyond what the papers they reimplement already describe. The
residual dual-use risk is that the optimizer could be pointed at a live tool
marketplace. That risk follows from those published attacks rather than from this
work, and the countermeasure we evaluate (a decision layer that reads only the
committed graph, together with an explicit user confirmation before any
attribute is released) is specified here in enough detail to be deployed by
anyone running an affected system.

\crefalias{section}{appendix}

\section{Cryptographic Preliminaries}
\label{app:crypto-prelim}
\subsection{Multilinear Extensions and Sum-Check}
\label{sec:preliminaries}

\paragraph{Notation.}
$\lambda$ is the security parameter and $\negl(\lambda)$ a negligible
function. $\mathbb F$ is a prime field, instantiated as the scalar field of
BN254. For a randomized algorithm $\mathcal A$,
$y\leftarrow\mathcal A(x)$ samples its output. All adversaries run in
probabilistic polynomial time. For a table
$f:\{0,1\}^k\to\mathbb F$, its multilinear extension
$\widetilde f:\mathbb F^k\to\mathbb F$ is the unique multilinear polynomial
that agrees with $f$ on the Boolean cube:
\[
\begin{aligned}
\widetilde f(r)&=\sum_{a\in\{0,1\}^k}f(a)\operatorname{eq}(r,a),\\
\operatorname{eq}(r,a)&=
\prod_{i=1}^{k}\bigl(r_i a_i+(1-r_i)(1-a_i)\bigr).
\end{aligned}
\]
Every table committed by the protocol, including an edge list, an in-degree
table, or an activation layer, has this form. The protocol proves identities
among their extensions.

\paragraph{Sum-check.}
The sum-check protocol~\cite{thaler2025sumcheck} lets a prover convince a
verifier that $C=\sum_{x\in\{0,1\}^k}g(x)$ for a $k$-variate polynomial $g$
of degree at most $\delta$ in each variable. In round $i$, the prover sends
\[
s_i(X)=\sum_{x_{i+1},\ldots,x_k\in\{0,1\}}
g(r_1,\ldots,r_{i-1},X,x_{i+1},\ldots,x_k).
\]
The verifier checks $s_i(0)+s_i(1)$ against the running claim and replies with
a random $r_i\in\mathbb F$. After $k$ rounds, one claim about
$g(r_1,\ldots,r_k)$ remains. The verifier settles it by opening commitments
to the factors of $g$. A false claim survives with probability at most
$\delta k/|\mathbb F|$ by \Cref{lem:sumcheck-soundness}.

Three properties make sum-check useful for sparse graphs. When $g$ is a
product of multilinear factors, prover work is linear in the largest factor's
table, with one scan per round as the table halves. A \emph{zerocheck} proves
that $g$ vanishes on the Boolean cube by summing
$\operatorname{eq}(\rho,x)g(x)$ at a random $\rho$ with the same asymptotic
cost. Several sums of the same shape can also be combined into one run using
random weights. The construction of
\Cref{subsec:zkp-generation-on-sparse} uses all three properties.

\subsection{Commitment Scheme} \label{sec:commitments}
A polynomial commitment scheme lets a prover commit to $\widetilde f$ and
later open it at a point $\xi$, convincing the verifier of
$\widetilde f(\xi)$. We require evaluation binding for the clear argument and
hiding for the zero-knowledge transport. \tool uses Dory~\cite{lee2021dory},
which has transparent setup, pairing-based commitments, and opening proofs
logarithmic in the table size. The protocol therefore collects many evaluation
claims and discharges them through one combined opening.

A commitment scheme is a tuple
\(\mathsf{Com}=(\mathsf{Setup},\mathsf{Commit},\mathsf{Open},\mathsf{Verify})\).
In \tool, the committed messages are fixed-shape multilinear tables, and the
graph registration record is the commitment-and-proof tuple of
\Cref{sec:protocol}, not a single commitment to a dense adjacency matrix.  The clear Dory PCS used in the
performance tables is binding but not hiding.  The hiding definition below
applies only to the blinded commitments used by the optional ZK transport of
\Cref{subsec:zk-blindfold}.

\begin{itemize}
    \item \(\mathsf{Setup}(1^\lambda) \to \mathsf{pp}_{\mathsf{com}}\): outputs public commitment parameters.
    \item \(\mathsf{Commit}(\mathsf{pp}_{\mathsf{com}}, m, r) \to \sigma\): commits to message \(m\).
    \item \(\mathsf{Open}(\mathsf{pp}_{\mathsf{com}}, m, r) \to \tau\): outputs opening information.
    \item \(\mathsf{Verify}(\mathsf{pp}_{\mathsf{com}}, \sigma, m, \tau) \to \{0,1\}\): checks whether \(\tau\) opens \(\sigma\) to \(m\).
\end{itemize}

\begin{definition}[Correctness]
\(\mathsf{Com}\) is correct if, for all messages \(m\), all randomness \(r\), and all sufficiently large \(\lambda\),
\begin{align*}
&\Pr\Big[
  \mathsf{Verify}(\mathsf{pp}_{\mathsf{com}}, \sigma, m, \tau)=1
\Big] = 1, \\
&\text{where } \mathsf{pp}_{\mathsf{com}} \leftarrow \mathsf{Setup}(1^\lambda), \\
&\phantom{\text{where }} \sigma \leftarrow \mathsf{Commit}(\mathsf{pp}_{\mathsf{com}}, m, r), \\
&\phantom{\text{where }} \tau \leftarrow \mathsf{Open}(\mathsf{pp}_{\mathsf{com}}, m, r).
\end{align*}
\end{definition}

\begin{definition}[Evaluation binding]
For a fixed table shape, a polynomial commitment is
\emph{evaluation-binding} if no PPT adversary can produce a commitment, a
point $r$, two distinct values $y_0\ne y_1$, and accepting evaluation proofs
for both claims $\widetilde f(r)=y_0$ and $\widetilde f(r)=y_1$, except with
negligible probability.  When several registered tables use different shapes, this
property is required for every commitment-key class.  Claim reduction and the
unified Dory opening preserve it because their batching challenges are sampled
after all input commitments and claims have been absorbed.
\end{definition}

\begin{definition}[Binding]
\(\mathsf{Com}\) is binding if, for every PPT adversary \(\mathcal{A}\),
\begin{align*}
&\Pr\Big[
  m_0 \neq m_1 \,\wedge\,
  \mathsf{Verify}(\mathsf{pp}_{\mathsf{com}}, \sigma, m_0, \tau_0)=1 \\
&\qquad\qquad \wedge\,
  \mathsf{Verify}(\mathsf{pp}_{\mathsf{com}}, \sigma, m_1, \tau_1)=1
\Big]
\le \negl(\lambda),
\end{align*}
where
\[
\mathsf{pp}_{\mathsf{com}} \leftarrow \mathsf{Setup}(1^\lambda), \quad
(\sigma,m_0,\tau_0,m_1,\tau_1)\leftarrow \mathcal{A}(\mathsf{pp}_{\mathsf{com}}).
\]
\end{definition}

\begin{definition}[Hiding]
\(\mathsf{Com}\) is hiding if, for every PPT adversary \(\mathcal{A}\), the following two distributions are computationally indistinguishable:
\begin{align*}
\mathcal{D}_0 &:= \Big\{
\sigma \,\Big|\,
\mathsf{pp}_{\mathsf{com}} \leftarrow \mathsf{Setup}(1^\lambda), \\
&\qquad (m_0,m_1,\mathsf{st}) \leftarrow \mathcal{A}(\mathsf{pp}_{\mathsf{com}}), \\
&\qquad r \sample \mathcal{R},\,
\sigma \leftarrow \mathsf{Commit}(\mathsf{pp}_{\mathsf{com}}, m_0, r)
\Big\}, \\
\mathcal{D}_1 &:= \Big\{
\sigma \,\Big|\,
\mathsf{pp}_{\mathsf{com}} \leftarrow \mathsf{Setup}(1^\lambda), \\
&\qquad (m_0,m_1,\mathsf{st}) \leftarrow \mathcal{A}(\mathsf{pp}_{\mathsf{com}}), \\
&\qquad r \sample \mathcal{R},\,
\sigma \leftarrow \mathsf{Commit}(\mathsf{pp}_{\mathsf{com}}, m_1, r)
\Big\}.
\end{align*}
\end{definition}

\subsection{Non-Interactive Arguments of Knowledge}\label{sec:ni-zkps}

An argument is \emph{complete} if an honest prover holding a witness is
accepted, \emph{knowledge sound} if a witness can be extracted from any prover
the verifier accepts, and \emph{zero-knowledge} if its transcript can be
simulated from the public instance alone. The Fiat--Shamir
transform~\cite{fiat1986how} replaces public-coin verifier challenges with
hashes of the transcript, yielding a non-interactive argument in the
random-oracle model.

Let \(\mathcal{R}\) be a polynomial time decidable relation over tuples
\(
(\mathsf{pp}, s, x, w),
\)
where \(\mathsf{pp}\) are public parameters, \(s\) is the common structure, \(x\) is the public instance, and \(w\) is the private witness.

A non-interactive argument of knowledge for \(\mathcal{R}\) is a tuple
\(\Pi=(\mathsf{Setup},\mathsf{KeyGen},\mathsf{Prove},\mathsf{Verify})\).

\begin{itemize}
    \item \(\mathsf{Setup}(1^\lambda) \to \mathsf{pp}\)
    \item \(\mathsf{KeyGen}(\mathsf{pp}, s) \to (\mathsf{pk}, \mathsf{vk})\)
    \item \(\mathsf{Prove}(\mathsf{pk}, x, w) \to \pi\)
    \item \(\mathsf{Verify}(\mathsf{vk}, x, \pi) \to \{0,1\}\)
\end{itemize}

\begin{definition}[Completeness]
\(\Pi\) is complete for \(\mathcal{R}\) if, for every PPT adversary \(\mathcal{A}\),
\begin{align*}
&\Pr\Big[
  \mathsf{Verify}(\mathsf{vk}, x, \pi)=1
\Big] = 1,
\end{align*}
where
\begin{align*}
&\mathsf{pp} \leftarrow \mathsf{Setup}(1^\lambda), \\
&(s,x,w)\leftarrow \mathcal{A}(\mathsf{pp}), \\
&(\mathsf{pp},s,x,w)\in\mathcal{R}, \\
&(\mathsf{pk},\mathsf{vk})\leftarrow \mathsf{KeyGen}(\mathsf{pp},s), \\
&\pi \leftarrow \mathsf{Prove}(\mathsf{pk},x,w).
\end{align*}
\end{definition}

\begin{definition}[Knowledge Soundness]
\(\Pi\) satisfies knowledge soundness if, for every PPT adversary \(\mathcal{A}\), there exists a PPT extractor \(\mathcal{E}\) such that
\begin{align*}
&\Pr\Big[
  \mathsf{Verify}(\mathsf{vk},x,\pi)=1 \,\wedge\,
  (\mathsf{pp},s,x,w)\notin\mathcal{R}
\Big] \\
&\qquad\le \negl(\lambda),
\end{align*}
where
\begin{align*}
&\mathsf{pp}\leftarrow \mathsf{Setup}(1^\lambda), \\
&(s,x,\pi)\leftarrow \mathcal{A}(\mathsf{pp},\rho), \\
&(\mathsf{pk},\mathsf{vk})\leftarrow \mathsf{KeyGen}(\mathsf{pp},s), \\
&w\leftarrow \mathcal{E}(\mathsf{pp},\rho).
\end{align*}
\end{definition}

\begin{definition}[Zero-Knowledge]
\(\Pi\) is zero-knowledge if there exists a PPT simulator
\[
\mathcal{S} = (\mathcal{S}_{\mathsf{setup}}, \mathcal{S}_{\mathsf{prove}})
\]
such that for every valid \((\mathsf{pp},s,x,w)\in\mathcal{R}\), the distributions
\begin{align*}
\mathcal{D}_{\mathsf{real}}
&:= \Big\{
\pi \,\Big|\,
(\mathsf{pk},\mathsf{vk}) \leftarrow \mathsf{KeyGen}(\mathsf{pp},s), \\
&\qquad\qquad \pi \leftarrow \mathsf{Prove}(\mathsf{pk},x,w)
\Big\}, \\
\mathcal{D}_{\mathsf{sim}}
&:= \Big\{
\widetilde{\pi} \,\Big|\,
(\widetilde{\mathsf{pk}},\widetilde{\mathsf{vk}},\mathsf{trap}) \leftarrow
\mathcal{S}_{\mathsf{setup}}(\mathsf{pp},s), \\
&\qquad\qquad \widetilde{\pi} \leftarrow
\mathcal{S}_{\mathsf{prove}}(\mathsf{trap},x)
\Big\}
\end{align*}
are computationally indistinguishable.
\end{definition}

\begin{definition}[Succinctness]
\(\Pi\) is succinct if the proof length \(|\pi|\) and the running time of \(\mathsf{Verify}\) are polylogarithmic in the size of the statement.
\end{definition}

\subsection{Sum-Check Soundness}\label{sec:sumcheck-bound}

\begin{lemma}[Sum-check soundness~\cite{thaler2025sumcheck}]
\label[lemma]{lem:sumcheck-soundness}
Let $g:\mathbb F^k\to\mathbb F$ have degree at most $\delta$ in each
variable and let $C\ne\sum_{x\in\{0,1\}^k}g(x)$. For any prover, the
probability over the verifier's challenges $r_1,\ldots,r_k$ that the
sum-check verifier accepts and the final claim $g(r_1,\ldots,r_k)$ is
correct is at most $\delta k/|\mathbb F|$. The bound is round by round:
a prover that enters round $i$ with a false running claim leaves it with
a true one with probability at most $\delta/|\mathbb F|$, which is what
the Fiat--Shamir analysis of \Cref{sec:threat-formalisation} uses.
\end{lemma}

\section{Detailed \texorpdfstring{\tool}{NeedProof} Protocol}
\label{app:protocol-details}

\paragraph{Statement and witness.}
The public statement contains the graph-registration digest,
$(n,T,\tau,\{b_i\})$, $K$, $R$, $V_0$, seed set $S$, target $v_t$, and
claimed bit $b$. The witness contains the registered edge slots and graph
tables, activation layers $x^{(0)},\ldots,x^{(R)}$, and the packed one-hot
table $m$. The clear-core configuration (\Cref{tab:config-map}) commits
every activation layer and $m$, and the rounds below are stated for it. The zero-knowledge configuration measured in \Cref{tab:scaling} commits
only $m$. Its layers are derived from $m$ and the registration, as the
paragraph ``Virtual activation layers'' at the end of this appendix describes
and \Cref{subsec:virtual-layer-analysis} analyzes. Adjacency $E$, counts $z$,
selector $\sigma$, and extraction value $\mathrm{new}$ remain virtual in both.

\paragraph{Registration.}
For each graph configuration, the prover publishes
\[
\sigma_G=
\bigl(\{C_{R^a_i}\}_{i=1}^{d},
      \{C_{R^c_i}\}_{i=1}^{d},
      C_s,C_D,C_\Theta,C_{\mathrm{OneD}},\pi_{\mathrm{wf}}\bigr).
\tag{7}
\]
Each edge-chunk commitment has exactly $T$ unit entries and can use generator
additions rather than a dense MSM. The proof $\pi_{\mathrm{wf}}$ establishes:
\begin{enumerate}[label=\textnormal{(\Alph*)}]
    \item $\Theta$ is Boolean.
    \item $\mathrm{OneD}$ is Boolean and has row sum one.
    \item $s$ is Boolean and $\sum_t s(t)=T$.
    \item every address chunk is Boolean and has row sum $s(t)$.
    \item at random $\rho\in\mathbb F^n$,
          \[
          \widetilde D(\rho)=
          \sum_t\prod_j\widetilde R^c_j(t,\rho_j)+\widetilde Z_0(\rho).
          \tag{8}
          \]
    \item the degree one-hot agrees with the bridge table:
          \[
          \sum_k k\,\mathrm{OneD}(v,k)=\Theta(v)D(v).
          \tag{9}
          \]
\end{enumerate}
Checks C through E bind the virtual adjacency and $D$ to the registered edge
multiset. Check F places the hot entry at $D(v)$ for AND rows and at zero for
OR rows. Verification is cached, and each query absorbs the digest of (7).

\paragraph{Seed and accumulation.}
The verifier checks $C_{x^{(0)}}$ at a random point against the public seed
indicator and absorbs the packed $m$ commitment. At a random vertex point
$r_v$, the prover opens the count rows needed for (5). Fresh batching weights
$\alpha_0,\ldots,\alpha_R$ reduce degree consistency and all predecessor
counts to one sum-check:
\[
\begin{aligned}
&\alpha_0\bigl(\widetilde D(r_v)-\widetilde Z_0(r_v)\bigr)
+\sum_{\ell=1}^{R}\alpha_\ell
 \bigl(z^{(\ell-1)}(r_v)-\widetilde{\mathbf 1}_S(r_v)\bigr)\\
&\quad=
\sum_{u\in\{0,1\}^n}
\widetilde E(u,r_v)
\left(\alpha_0+
      \sum_{\ell=1}^{R}\alpha_\ell\widetilde x^{(\ell-1)}(u)
\right).
\end{aligned}
\tag{10}
\]
Here $z^{(\ell-1)}(r_v)$ denotes the count that the opened rows encode,
$\sum_k k\,\widetilde m(\ell-1,r_v,k)$. By (5) it includes the seed injection,
so subtracting $\widetilde{\mathbf 1}_S(r_v)$ leaves the count of (4).
The prover represents the virtual restriction adaptively. Sparse rounds
stream per-edge prefix state with an $O(T)$ working set, following the
prefix--suffix decomposition for sparse multilinear extensions
~\cite{nair2025proving}. Once the remaining cube is no larger than the padded
edge count, colliding weights are merged into a dense pushforward table.
Streaming scans the $O(T)$ edge state in every remaining round. Building the
pushforward table costs the size of the remaining cube once, after which that
table halves in each round. At the crossover, edges necessarily collide on
the remaining indices, so merging them is cheaper than repeatedly scanning
each edge. Neither representation is committed or transmitted, and both
produce the same round messages.

The resulting adjacency claim $c_E$ is bound directly to the registered
chunks by one Shout sum-check:
\[
c_E=
\sum_{t\in\{0,1\}^{\tau}}
\prod_i\widetilde R^a_i(t,r_{u,i})
\prod_j\widetilde R^c_j(t,r_{v,j}).
\tag{11}
\]
Its final factors are evaluations of committed chunk polynomials and enter
the opening accumulator. No separately committed adjacency restriction is
needed.

\paragraph{Booleanity and typed recurrence.}
Together with the row sums in (5), the zerocheck
\[
\sum_q\operatorname{eq}(\rho_b,q)\widetilde m(q)
                 (\widetilde m(q)-1)=0
\tag{12}
\]
makes each witness row genuinely one-hot. A second zerocheck batches
$x$-booleanity with the typed recurrence. With
$e_\rho(\ell,v)=\operatorname{eq}(\rho_{\mathrm{ext}},(\ell,v))$, its
recurrence component is
\[
\begin{aligned}
0={}&\sum_{\ell,v,k}e_\rho(\ell,v)\Bigl[
  \bigl(x^{(\ell)}(v)-x^{(\ell-1)}(v)\bigr)B_0(k)\\
&\qquad-\bigl(1-x^{(\ell-1)}(v)\bigr)
  m(\ell-1,v,k)\sigma(v,k)\Bigr].
\end{aligned}
\tag{13}
\]
The prover also follows Jolt's compressed sum-check encoding. In a degree-$q$
round it sends $[g(0),g(2),\ldots,g(q)]$, and the verifier reconstructs
$g(1)$ from the current claim and $g(0)$. This saves one field element in
every round without changing the verified identity.

The implementation expands $\sigma$ into the factors of (3) and evaluates
the product groups at their native variable spans. It does not copy the small
tables over the full $(\ell,v,k)$ cube.

\paragraph{Output and opening.}
For $b=0$, the prover also establishes
\[
\sum_v\operatorname{eq}(\rho_{\mathrm{fix}},v)
       (x^{(R)}(v)-x^{(R-1)}(v))=0.
\tag{14}
\]
Monotonicity then makes $x^{(R)}$ the least fixpoint. The final target opening
must equal $b$. Soundness needs (14) only for non-reachability. A
set-necessity proof nevertheless requests it for every clause, so all its
clauses share one transcript shape (\Cref{lem:transcript-shape}).

All evaluation claims enter one accumulator. The commitment classes share one
domain-separated Dory generator family. Keys for smaller tables are prefixes
of the largest key, so their reduced matrices embed by top-left zero padding.
It suffices for the largest key to support
\[
k_{\max}=\max\{n_\ell+n+n_k,\ \tau+\max_i b_i\},
\]
in addition to the smaller $n$, $n+n_k$, and $\tau$ classes.
Claim-reduction sum-checks first combine evaluations within each class at
fresh random points. A cross-class reduction then produces one recursive
opening under the common generator family. One-hot classes use a two-phase
sparse reduction over slot and address variables. These Jolt-derived
techniques affect honest-prover time and memory, not the relation established
by (7)--(14).

The verifier accepts only if the cached registration proof, graph digest,
query checks, Shout factors, and accumulated opening all verify. Soundness
uses sum-check soundness, Dory evaluation binding, and Fiat--Shamir in the
random-oracle model. Registration authorization and exactness of $V_0$ remain
external obligations. The verifier validates every received curve and
target-group element in its prime-order subgroup.

\paragraph{Virtual activation layers.}
In virtual-layer mode the prover commits $m$ and no activation layer. The
layers are no longer witness data: $x^{(0)}=\mathbf 1_S$ is public, and for
$\ell\ge1$ the symbol $x^{(\ell)}$ denotes the table that the recurrence (6)
computes from $x^{(\ell-1)}$, $\Theta$, $\mathrm{OneD}$, and $m$. A
\emph{claim on layer $\ell$} is a pair $(p,y)\in\mathbb F^n\times\mathbb F$
asserting $\widetilde x^{(\ell)}(p)=y$. Claims come from four places. The
terminal bit is the claim $(v_t,b)$ on layer $R$. The final check of (10)
needs $\widetilde x^{(\ell-1)}(r_u)$ for $\ell=1,\ldots,R$, where $r_u$ is the
point of that sum-check. The prover sends these values (the verifier computes
the layer-zero value itself), which gives one claim on each of the layers
$0,\ldots,R-1$. The certificate below gives one claim on
layer $R-1$, and each reduction passes one claim to the layer beneath it.

The verifier handles the layers in the order $\ell=R,R-1,\ldots,1$. Let
$(p_j,y_j)_{0\le j<J_\ell}$ be the claims on layer $\ell$. The verifier draws
$\eta_\ell\in\mathbb F$, and one sum-check over
$(v,k)\in\{0,1\}^{n+n_k}$ proves
\[
\begin{aligned}
\sum_{j}\eta_\ell^{\,j}y_j
={}&\sum_{v,k}w_\ell(v)\Bigl[x^{(\ell-1)}(v)B_0(k)\\
&\quad+\bigl(1-x^{(\ell-1)}(v)\bigr)\sigma(v,k)\,m(\ell-1,v,k)\Bigr],
\end{aligned}
\tag{13$'$}
\]
where $w_\ell(v)=\sum_j\eta_\ell^{\,j}\operatorname{eq}(p_j,v)$ and $\sigma$
is expanded into the factors of (3). Summing the bracket over $k$ gives
$x^{(\ell)}(v)$ by (6), so (13$'$) restates the $J_\ell$ claims as one sum.
The summand has degree at most five in each vertex variable and two in each
count variable. At the final point $(r^{(\ell)},\kappa^{(\ell)})$ the prover
sends a value $y$ for $\widetilde x^{(\ell-1)}(r^{(\ell)})$ and the
evaluations $\widetilde\Theta(r^{(\ell)})$,
$\widetilde{\mathrm{OneD}}(r^{(\ell)},\kappa^{(\ell)})$, and
$\widetilde m(\ell-1,r^{(\ell)},\kappa^{(\ell)})$. The three evaluations
enter the opening accumulator. The verifier computes
$\widetilde w_\ell(r^{(\ell)})$ and
$\widetilde B_0(\kappa^{(\ell)})=\prod_i(1-\kappa^{(\ell)}_i)$ itself,
composes $\sigma$ from the two metadata evaluations by (3), and checks that
the final sum-check claim equals $\widetilde w_\ell(r^{(\ell)})$ times the
bracket of (13$'$) at these values. The pair $(r^{(\ell)},y)$ becomes a claim
on layer $\ell-1$. After layer $1$, every claim $(p,y)$ on layer $0$ is
checked without a proof: $y=\sum_{s\in S}\operatorname{eq}(p,s)$.

The fixpoint certificate uses the same reduction. By (6),
$x^{(R)}-x^{(R-1)}=(1-x^{(R-1)})\,\mathrm{new}^{(R-1)}$, so (14) becomes
\[
0=\sum_{v,k}\operatorname{eq}(\rho_{\mathrm{fix}},v)
  \bigl(1-x^{(R-1)}(v)\bigr)\sigma(v,k)\,m(R-1,v,k).
\tag{14$'$}
\]
It is reduced like (13$'$), without the $B_0$ term, before the chain starts,
and its claim joins layer $R-1$. Thus, with the certificate and $R\ge2$,
$J_R=1$, $J_{R-1}=3$, and $J_\ell=2$ for $1\le\ell\le R-2$.

The mode removes the $R+1$ layer commitments, the seed opening, the
zerochecks (13) and (14) with their openings, and the terminal opening. It
adds the $R$ reductions (13$'$), and (14$'$) when the certificate is
attached, all of one shape and each with one claim on $C_\Theta$,
$C_{\mathrm{OneD}}$, and $C_m$. The booleanity term for $x$ that the
committed-layer mode batches with (13) has no counterpart, because a layer computed by (6) from a valid registration and
one-hot rows of $m$ is Boolean (\Cref{lem:round-semantics}).

\paragraph{Aggregated one-hot check.}
The zero-knowledge transport of \Cref{subsec:zk-blindfold} replaces the
$R\cdot K$ openings of (5) at $r_v$ by one claim. After $r_v$ the prover
sends a value for $\widetilde D(r_v)$, and the verifier then draws weights
$\vartheta_1,\ldots,\vartheta_R$ together with $\alpha_0,\ldots,\alpha_R$. The prover
sends a value $\Lambda$ for the sum on the right-hand side of (10), and one
sum-check
over the layer and count variables proves
\[
\begin{aligned}
&\sum_{\ell=1}^{R}\sum_{k=0}^{K-1}(\vartheta_\ell+\alpha_\ell k)\,
  \widetilde m(\ell-1,r_v,k)\\
&\quad=\Lambda+\sum_{\ell=1}^{R}
  \bigl(\vartheta_\ell+\alpha_\ell\widetilde{\mathbf 1}_S(r_v)\bigr)
  -\alpha_0\bigl(\widetilde D(r_v)-\widetilde Z_0(r_v)\bigr).
\end{aligned}
\tag{5$'$}
\]
The $\vartheta$ terms carry the row sums of (5) and the $\alpha$ terms its
counts. The sum-check ends in a single claim on $\widetilde m$, and the same
$\Lambda$ is the claim of the accumulation sum-check (10).

\section{Formal Security Model and Analysis}
\label{sec:threat-formalisation}

This appendix analyzes the sparse-graph protocol of \Cref{sec:protocol}.  The security
statement is relative to the graph encoded by a verified graph registration record:
the protocol proves that a query is evaluated against that record, but it does
not prove that the graph was authorized by its owner or that the public clamp
set $V_0$ is the exact set of zero-in-degree vertices.  Those are registration
and audit obligations outside the cryptographic relation.

\subsection{The Registered Sparse-Graph Relation}

\paragraph{Registration descriptor and witness.}
Let
\[
\lambda_G=(n,T,\tau,\{b_i\}_{i=1}^{d},K,V_0,\mathsf{mode})
\]
be the public graph descriptor.  It fixes the padded vertex cube
$N=2^n$, the number and geometry of edge slots, the padded count alphabet
$K$, the public clamp set, and the typed activation mode.  The private
registration witness is
\[
\mathcal G=
(\{R^a_i\}_{i=1}^{d},\{R^c_i\}_{i=1}^{d},
 s,D,\Theta,\mathrm{OneD}).
\]
At Boolean points, the chunks reconstruct a live slot's source and target
addresses.  They define the virtual multigraph
\[
E_{\mathcal G}(u,v)=
 \sum_{t\in\{0,1\}^{\tau}}
 \prod_i R^a_i(t,u_i)\prod_j R^c_j(t,v_j).
\tag{16}
\]
Repeated source--target pairs are counted with multiplicity.  No dense table
for (16) is part of either the registration witness or the public transcript.

Write $\operatorname{ValidReg}(\lambda_G,\mathcal G)=1$ when checks A--F of
\Cref{app:protocol-details} hold. Specifically, $\Theta$ is Boolean, every
$\mathrm{OneD}$ row is Boolean and one-hot, $s$ is Boolean with Hamming
weight $T$, and every address chunk is Boolean with row sum $s(t)$. The bridge identity
\[
D(v)=\sum_t\prod_j R^c_j(t,v_j)+Z_0(v)
\tag{17}
\]
must hold, along with
\[
\sum_k k\,\mathrm{OneD}(v,k)=\Theta(v)D(v).
\tag{18}
\]
Here $Z_0$ is the public indicator of $V_0$.  On an AND row,
(18) places the unique hot entry at $D(v)$. On an OR row, it places it at
zero.  Thus the firing selector is the virtual, factored expression
\[
\sigma_{\mathcal G}(v,k)=
 \Theta(v)\mathrm{OneD}(v,k)
 +(1-\Theta(v))(1-B_0(k)).
\tag{19}
\]
The published graph registration record is
\[
\sigma_G=(\{C_{R^a_i}\},\{C_{R^c_i}\},C_s,C_D,
          C_\Theta,C_{\mathrm{OneD}},\pi_{\mathrm{wf}}).
\tag{20}
\]
We say that (20) is a valid registration of $\mathcal G$ if its commitments
open to the tables above and $\pi_{\mathrm{wf}}$ proves
$\operatorname{ValidReg}(\lambda_G,\mathcal G)=1$.

\paragraph{One reachability clause.}
For a public seed set $S$, target $v_t$, bit $b$, and round budget $R$, a
witness contains activation layers $x^{(0)},\ldots,x^{(R)}$ and a packed
one-hot table $m$.  The relation requires
$S\subseteq V_{\mathrm{src}}\subseteq V_0$.  Define
\[
z^{(\ell)}(v)=\sum_u E_{\mathcal G}(u,v)x^{(\ell)}(u),
\qquad
q^{(\ell)}(v)=z^{(\ell)}(v)+\mathbf 1_S(v).
\tag{21}
\]
The clause relation $\mathcal R_{\mathrm{Reach}}$ requires:
\begin{enumerate}[label=\textnormal{(\roman*)}]
  \item $x^{(0)}=\mathbf 1_S$.
  \item $m^{(\ell)}(v,\cdot)$ is Boolean and one-hot at
        $q^{(\ell)}(v)$.
  \item with
        $\mathrm{new}^{(\ell)}(v)=
          \sum_k\sigma_{\mathcal G}(v,k)m^{(\ell)}(v,k)$,
        \[
        x^{(\ell+1)}(v)=x^{(\ell)}(v)+\mathrm{new}^{(\ell)}(v)
        -x^{(\ell)}(v)\mathrm{new}^{(\ell)}(v).
        \tag{22}
        \]
  \item $x^{(R)}(v_t)=b$.
  \item if $b=0$, $x^{(R)}=x^{(R-1)}$.
\end{enumerate}
The batched set-necessity prover requests condition (v) for every clause,
including the positive one, which gives all clauses one transcript shape
(\Cref{lem:transcript-shape}).  The clear-core benchmarks of
\Cref{sec:eval-zk} prove a positive clause without it.  For arithmetic soundness we require that $K$
contains every possible value of $q^{(\ell)}$ and that these integer counts
do not wrap modulo $\mathbb F$.

\paragraph{Set necessity.}
For public $(B,A,t)$, the implementation proves $|A|+2$ clauses against the same
verified registration record: $(B,0)$, $(B\cup A,1)$, and
$(B\cup A\setminus\{a\},0)$ for every $a\in A$.  Their conjunction is
$\mathcal R_{\mathsf{SetNec}}$.  The single-attribute relation
$\mathcal R_{\mathsf{Nec}}$ is the restriction $A=\{a\}$.  The graph-registration digest,
descriptor, query, clause order, claimed bits, and round budget are absorbed
before the corresponding Fiat--Shamir challenges.
For a set of terminals, written $T$ in \Cref{subsec:ci-on-zkp-graph} (not the
slot count $T$ of $\lambda_G$), the relation has one clause $(B\cup A,1)$ per
terminal, one clause $(B,0)$, and one clause $(B\cup A\setminus\{a\},0)$ per
$a\in A$. Each negative clause is stated for a terminal of the set that the
prover names in the statement. \Cref{thm:ks}, \Cref{cor:fs}, and
\Cref{lem:reachability-correctness} apply to each clause, and by the
definition of \Cref{subsec:ci-on-zkp-graph} the clauses together imply the
set predicate. \Cref{thm:ai} and \Cref{lem:query-leakage} are stated for one
terminal.

\subsection{Correctness of the Algebraic Encoding}

\begin{lemma}[Typed round-semantics correctness]
\label[lemma]{lem:round-semantics}
Fix a valid registration $\mathcal G$ and seed set $S$.  If conditions
(i)--(iii) of $\mathcal R_{\mathrm{Reach}}$ hold, then every
$x^{(\ell)}$ is exactly the indicator of the nodes active after $\ell$
synchronous applications of the typed graph rule: an AND vertex activates
when all of its incoming edge slots are active, an OR vertex activates when
at least one incoming slot is active, and seeded zero-in-degree vertices are
clamped active.
\end{lemma}

\begin{proof}
Induct on $\ell$.  The base case follows from (i).  By (21) and the one-hot
conditions, $m^{(\ell)}(v,k)=1$ exactly at
$k=q^{(\ell)}(v)$.  If $\Theta(v)=1$ and $v\notin V_0$, then
$D(v)$ is its number of incoming slots by (17), so (19) is one precisely
when all those slots have active sources.  If $v\in V_0$, then $D(v)=1$:
$q^{(\ell)}(v)=1$ only when $v\in S$, and that vertex is already active.
If $\Theta(v)=0$, (19) is one exactly when
$q^{(\ell)}(v)\ne0$, covering both an active predecessor and the public seed
clamp.  Finally, (22) is Boolean OR,
$x^{(\ell)}(v)\vee\mathrm{new}^{(\ell)}(v)$, so it preserves active vertices
and adds exactly the vertices whose typed rule fires.
\end{proof}

\begin{lemma}[Fixpoint certificate]
\label[lemma]{lem:fixpoint-certificate}
Let $F_{\mathcal G,S}$ be the update operator in (22).  Starting from
$x^{(0)}=\mathbf 1_S$, suppose every recurrence step is valid and
$x^{(R)}=x^{(R-1)}$.  Then $x^{(R)}$ is the least fixpoint of
$F_{\mathcal G,S}$ above $\mathbf 1_S$.
\end{lemma}

\begin{proof}
On Boolean states, the predecessor counts and both firing predicates are
monotone, and (22) is extensive.  Hence the iterates form a nondecreasing
chain.  Equality of the last two consecutive iterates makes $x^{(R)}$ a
fixpoint.  For any other fixpoint $y\ge\mathbf 1_S$, induction gives
$x^{(\ell)}\le y$ for every $\ell$, and therefore $x^{(R)}\le y$.
\end{proof}

\begin{lemma}[Reachability correctness]
\label[lemma]{lem:reachability-correctness}
For a witness satisfying $\mathcal R_{\mathrm{Reach}}$, the terminal claim
$b=1$ implies that $v_t$ is reachable under the registered typed semantics.
If $b=0$, the fixpoint certificate implies that $v_t$ is absent from the
least closure and is therefore unreachable for arbitrary graph depth. When
the certificate accompanies $b=1$ as well, as in every clause of a
set-necessity proof,
\[
x^{(R)}(v_t)=b
\quad\Longleftrightarrow\quad
\mathsf{Reach}_{\mathcal G}(S,t)=b
\tag{23}
\]
holds in both directions.
\end{lemma}

\begin{proof}
The positive direction follows directly from
\Cref{lem:round-semantics}. Every active vertex in a finite iterate has a
valid derivation from $S$.  For the negative direction, apply
\Cref{lem:fixpoint-certificate}. A vertex absent from the least fixpoint can
never activate in a later iteration.  The biconditional follows when the
fixpoint condition is present in both cases.
\end{proof}

\begin{lemma}[Sparse-graph encoding correctness]
\label[lemma]{lem:encoding-correctness}
Assume evaluation binding of every PCS class, soundness of sum-check, and a
Fiat--Shamir transform secure in the random-oracle model.  Except with their
combined soundness error, an accepting protocol proof for one clause yields tables
satisfying $\operatorname{ValidReg}$ and
$\mathcal R_{\mathrm{Reach}}$ for the registered graph, seed, target, bit, and round
budget in its transcript.  Consequently, an accepting batched proof with
clause bits $(0,1,0,\ldots,0)$ yields a witness for
$\mathcal R_{\mathsf{SetNec}}$.
\end{lemma}

\begin{proof}
The cached proof $\pi_{\mathrm{wf}}$ establishes A--F and binds
$D,\Theta,\mathrm{OneD},s$ and every address chunk to (20).  The seed opening
pins condition (i).  The row-sum and Booleanity checks make every $m$ row
one-hot, while the weighted sum defines $q$.  The batched accumulation
sum-check proves (21) at the verifier's random vertex point after subtracting
the public seed indicator.

The remaining adjacency factor is not accepted as a free prover value.
The $\tau$-round Shout sum-check reduces it to evaluations of the committed
$R^a_i$ and $R^c_i$ chunks, so sum-check soundness and their accumulated PCS
openings bind it to (16).  The fused recurrence uses separate openings of
$\Theta$ and $\mathrm{OneD}$ and the public $B_0$ factor, thereby enforcing
(19) and (22) without a committed selector table.  The terminal opening fixes
$b$, and the fixpoint zerocheck fixes the last two layers of every clause
that carries it.
Finally, claim reduction and the unified Dory proof open every recorded claim
against the registered-graph and witness commitments.  A false polynomial identity or
a different table can therefore pass only through a sum-check,
Fiat--Shamir, or evaluation-binding failure.
In the virtual-layer mode the seed opening, the fused recurrence, the
fixpoint zerocheck, and the terminal opening are replaced by the layer chain,
and the statement follows from \Cref{prop:virtual-layer}(a)--(b).
\end{proof}

\begin{theorem}[Protocol completeness]
\label{thm:protocol-completeness}
Let $\sigma_G$ be an honest registration of $\mathcal G$. If the last new
activation in every seeded propagation of a true set-necessity instance
occurs by synchronous step $d$ and the public budget satisfies $R\ge d+1$,
the honest batched prover is accepted.
\end{theorem}

\begin{proof}
The registered tables satisfy A--F by construction.  The honest activation
layers and one-hot counts satisfy (21)--(22), and the repeated layer after
stabilization satisfies every requested fixpoint check.  Each terminal bit is
the corresponding set-necessity clause by
\Cref{lem:reachability-correctness}. Completeness of sum-check and the PCS
then gives acceptance.  A smaller $R$ may prevent an honest fixpoint witness
and is therefore a completeness and cost issue, not a soundness assumption. For the virtual-layer mode see \Cref{prop:virtual-layer}.
\end{proof}

\subsection{Sound Necessity Certification}

A trusted registration process first constructs and verifies $\sigma_G$ for
an audited graph and public descriptor.  A malicious online agent receives
the graph and its proving state, chooses a requested argument or set, and
outputs a proof.  It wins if verification accepts although the corresponding
necessity predicate of the \emph{registered} graph is false.  The experiment
is given in \Cref{fig:malicious-agent}. $\mathsf{Register}$ denotes the
registration procedure of \Cref{sec:protocol}, producing the record (20)
and its randomness $r_G$.

\begin{figure}[t]
    \centering
    \fbox{%
        \procedure[linenumbering,skipfirstln]{$\experiment{snc}{\secparam}{\prot,\adv,G,R,B,t}$}{
            \\[-0.2cm]
            \mathsf{pp} \leftarrow \mathsf{Setup}(1^\lambda, k_{\max})\\
            (\sigma_G, r_G) \leftarrow \mathsf{Register}(\mathsf{pp}, G)\\
            s \gets (\sigma_G,R)\\
            a,\pi \leftarrow \adv(\mathsf{pp},s,G,r_G,B,t,R)\\
            \pcif \mathsf{Nec}^{(R)}_G(B,a,t)=1\ \pcreturn 0\\
            x \gets (B,t,a)\\
            \pcreturn \mathsf{Verify}(\mathsf{pp},s,x,\pi)
        }
    }
    \caption{Sound necessity certification experiment against a malicious
    agent.  The adversary holds the registered graph and its randomness and
    wins by an accepting proof for a false necessity instance.}
    \label{fig:malicious-agent}
\end{figure}

Define the adversarial advantage as
\[
\advan{snc}{\prot,\adv,G,R,B,t}
:=
\Pr\!\left[\experiment{snc}{\secparam}{\prot,\adv,G,R,B,t}=1\right].
\]

\begin{definition}[Sound necessity certification]
\label[definition]{def:snc}
Protocol $\prot$ satisfies sound necessity certification if
$\advan{snc}{\prot,\adv,G,R,B,t}\le\negl(\lambda)$ for every PPT adversary
$\adv$ and every choice of $(G,R,B,t)$.
The definition is relative to the registered sparse-graph relation and does not certify
the registrar's authorization decision or the correctness of public $V_0$.
\end{definition}

\begin{lemma}[Registration and query binding]
\label[lemma]{lem:graph-binding}
Under evaluation binding, sum-check soundness, and Fiat--Shamir security, a
verified registration record determines one computationally binding tuple $\mathcal G$
of the declared shapes, and every accepting query proof is evaluated against
the virtual multigraph and typed selector derived from that same tuple.
\end{lemma}

\begin{proof}
Opening any component of (20) inconsistently violates evaluation binding.
The A--F proof binds the components to (17)--(19).  Every query absorbs the
graph-registration digest before sampling its challenges.  Its Shout link proves the
claimed virtual adjacency evaluation from the registered address chunks, and
the fused recurrence obtains its metadata factors from $C_\Theta$ and
$C_{\mathrm{OneD}}$ (in the virtual-layer mode every reduction of the layer chain does).  All final evaluations enter the same accumulated
opening pipeline.  Thus changing the graph, bridge, type, degree one-hot, or
liveness data between registration and a query requires breaking one of the
stated primitives.  In particular, this argument uses neither $C_E$, $C_f$,
nor $C_\sigma$, none of which exists in the protocol.
\end{proof}

\subsection{Knowledge Soundness of the Composed Argument}

The statements of this subsection discharge the knowledge-soundness
hypothesis used by \Cref{thm:snc}: \Cref{lem:pcs-binding} collects the
binding and extraction facts consumed from the PCS,
\Cref{lem:batching,lem:rbr-soundness} bound the soundness error of the
interactive realization phase by phase, \Cref{thm:ks} assembles the
extractor, and \Cref{cor:fs} transfers the guarantee to the
non-interactive protocol.  Throughout, $\varepsilon_{\mathrm{bind}}$ and
$\varepsilon_{\mathrm{ext}}$ denote the evaluation-binding and tree-extraction
errors of the PCS~\cite{lee2021dory}. Let $W_{\mathrm D}$ denote the size of
the Dory extraction tree, which is polynomially bounded with one
branching level per Dory round~\cite[Thm.~11]{lee2021dory}. Also, $v_m:=n_\ell+n+n_k$ is the size of the packed
$m$ cube, and $b_{\max}:=\max_i b_i$.

\begin{lemma}[PCS binding under the common generator family]
\label[lemma]{lem:pcs-binding}
Assume SXDH on the pairing group of the deployment.  Then:
\emph{(i)} every commitment in (20) and every per-query commitment is
computationally binding and evaluation-binding, and the opening argument is
$(W_{\mathrm D},\varepsilon_{\mathrm{ext}})$-tree extractable. This is the
extractable polynomial-commitment security of Dory
~\cite[Defs.~5--6, Lem.~4, Thm.~11]{lee2021dory}, imported unchanged.
\emph{(ii)} A sparse commitment (the generator-subset sum over a table's
nonzero entries) is the same group element as the dense commitment of the
same table, so (i) applies to the sparsely committed one-hot table without
modification.
\emph{(iii)} Because every key is a prefix of one generator family, the
top-left zero-padding embedding of \Cref{app:protocol-details} preserves
commitments, and a random linear combination
$\sum_j\varepsilon^{j}C_j$ of commitments is the commitment of
$\sum_j\varepsilon^{j}f_j$. Evaluation binding of the combination therefore
follows from (i) applied to the combined commitment.
\emph{(iv)} These statements presuppose that all received group and
target-group elements are validated in their prime-order subgroups. The
verifier performs this validation on every received element
(\Cref{app:protocol-details,subsec:zk-blindfold}).
\end{lemma}

\begin{proof}
(i) is Theorem-level security of the cited scheme.  (ii) and (iii) are
linear-algebra identities on the commitment map: the multi-scalar
multiplication over a table equals the sum over its support, zero rows pair
to the identity, and the commitment map is linear, so the combined
commitment commits to the combined polynomial.  (iv) restates the wire
requirement under which (i) is invoked.
\end{proof}

\begin{lemma}[Batching soundness]
\label[lemma]{lem:batching}
Let $g_1,\ldots,g_m$ be claims combined by any of the protocol's random
linear combinations (the $\alpha$-batched accumulation of (10), the
$\gamma$-batched chunk checks of D, the $\lambda$-batched booleanity rows
of Round~3, the merges of the layer chain (13$'$), the weights of (5$'$),
and the per-class and cross-class claim reductions of the
opening accumulator).  If some $g_i$ is false, the combined claim is true
with probability at most $m/|\mathbb F|$ over the batching challenge.
\end{lemma}

\begin{proof}
Each combination is a nonzero polynomial of degree at most $m$ in the
batching challenge (degree one for linear combinations with independent
challenges, degree $m$ for powers of a single challenge), evaluated at a
point sampled after the claims are fixed by the transcript.
Schwartz--Zippel bounds the probability that it vanishes.
\end{proof}

\begin{lemma}[Extraction through the staged opening]
\label[lemma]{lem:staged-extraction}
Let the opening accumulator contain $c$ commitment-key classes, in its public
canonical order, and let class $i$ contain $q_i$ recorded evaluation claims.
Write $s_i$ for that class's number of variables.
There is an extraction tree that recovers every table polynomial committed in
the accumulator. It branches at the cross-class challenge $\varepsilon$ to
obtain $c$ distinct challenges and at the per-class challenge $\gamma_i$ to
obtain $q_i$ distinct challenges. At every leaf it invokes the Dory tree
extractor. The opening layer therefore has extraction-tree size
\[
W_{\mathrm{open}}
  =c\prod_{i=1}^{c}\max(1,q_i),
\qquad
W=W_{\mathrm{open}}W_{\mathrm D}.
\]
Sampling sibling challenges without replacement makes the cross-class
Vandermonde system nonsingular. The per-class systems have
challenge-dependent coefficients, and a union bound gives
\[
\varepsilon_{\mathrm{open}}
 \le W_{\mathrm{open}}\varepsilon_{\mathrm{ext}}
    +\frac{\sum_{i=1}^{c}q_i s_i}{|\mathbb F|},
\]
where the second term bounds the probability that any per-class
coefficient matrix is singular. This error is
negligible when the public class and claim counts are polynomially bounded.
\end{lemma}

\begin{proof}
All class-final values are absorbed before $\varepsilon$ is sampled. Rewind at
that point while preserving the complete prefix. From $c$ accepting
continuations with distinct $\varepsilon_1,\ldots,\varepsilon_c$, Dory
extraction gives
\[
F_a=\sum_{i=0}^{c-1}\varepsilon_a^i
       \operatorname{Emb}_i(C_i),
\qquad a\in\{1,\ldots,c\},
\]
where $C_i$ is the combined polynomial for class $i$ and
$\operatorname{Emb}_i$ is its public top-left zero-padding map. The
Vandermonde matrix $(\varepsilon_a^i)_{a,i}$ is invertible because the
challenges are distinct. Solving this system coordinatewise recovers every embedded
$C_i$. Since each embedding is injective, deleting its public padding recovers
the native-size class polynomial.

It remains to separate the tables inside each class. The table
commitments, claim points, table indices, and claimed values are absorbed
before $\gamma_i$, so the table polynomials $T_{i,t(j)}$ are the same in
every sibling branch at $\gamma_i$. The later challenges are not shared:
each sibling branch $a$ draws its own class-reduction point $r^*_a$ after
its challenge $\gamma_a$, and no extractor can hold those continuations
fixed. Each branch instead contributes one linear equation with
branch-visible coefficients. Running the cross-class recovery of the
previous paragraph inside branch $a$ yields that branch's combined class
polynomial
\[
G_a=\sum_{j=0}^{q_i-1}\gamma_a^{\,j}\,
  \operatorname{eq}(p_{ij},r^*_a)\,T_{i,t(j)},
\]
where claim $j$ opens table $T_{i,t(j)}$ at $p_{ij}$. Collecting the
$q_i$ branches gives the linear system $G=MT$ over the fixed unknown
tables, with the known coefficient matrix
$M_{a,j}=\gamma_a^{\,j}\operatorname{eq}(p_{ij},r^*_a)$. Viewed as a
polynomial in the blocks $r^*_1,\ldots,r^*_{q_i}$, the determinant of
$M$ specializes at $r^*_1=\cdots=r^*_{q_i}=r$ to
$\bigl(\prod_j\operatorname{eq}(p_{ij},r)\bigr)\det(\gamma_a^{\,j})$,
a nonzero polynomial because the $\gamma_a$ are distinct and every
equality factor is a nonzero polynomial in $r$. The determinant is
therefore not identically zero. Its total degree is at most $q_is_i$,
since row $a$ contributes degree at most $s_i$ in its own block, so
Schwartz--Zippel over the uniformly drawn $r^*_a$ bounds its vanishing
probability by $q_is_i/|\mathbb F|$. Inverting $M$ recovers every table
polynomial of the class directly, with no division by an equality
coefficient. The singularity events concern challenges the extractor
itself samples uniformly when reprogramming. Conditioning on acceptance
inflates their probability by at most the inverse of the prover's
acceptance advantage, which the extraction statements below already
require to be non-negligible, so the correction remains negligible.

The nested rewinds form exactly the accepting-transcript trees of Dory's
tree-extractability definition. Applying its composition lemma at each stage
gives the stated tree-size bound. A union bound over the invoked Dory
extractors and the per-class singularity events gives
$\varepsilon_{\mathrm{open}}$.
\end{proof}

\begin{lemma}[Round-by-round soundness]
\label[lemma]{lem:rbr-soundness}
Fix a verified registration record and a public statement
$(S,v_t,b,R)$, and suppose the committed tables do \emph{not} satisfy the
identities of \Cref{app:protocol-details} (checks A--F and (10)--(14)). Then the
interactive verifier accepts with probability at most
$\epsilon_{\mathrm{sc}}+\varepsilon_{\mathrm{bind}}$,
where $\epsilon_{\mathrm{sc}}$ is the sum of the per-phase bounds tabulated
below, each of the form $d_iv_i/|\mathbb F|$ for a $v_i$-variable phase of
per-variable degree $d_i$, plus one Schwartz--Zippel term per batching or
point-challenge sampling event.  Moreover every phase is round-by-round
sound, with per-round error $d_i/|\mathbb F|$ per sum-check round and
$v/|\mathbb F|$ per $v$-variable point challenge.

\begin{center}
\footnotesize
\setlength{\tabcolsep}{2.5pt}
\begin{tabular}{lccc}
\toprule
Phase & Vars $v_i$ & Deg.\ $d_i$ & Error $\times|\mathbb F|$ \\
\midrule
\multicolumn{4}{l}{\emph{Per query (each clause):}} \\
Seed opening (Round 0) & -- & -- & $n$ \\
$m$ identities at $r_v$ (Round 1) & -- & -- & $Rn$ \\
$\alpha$-batching (Round 1) & -- & -- & $R$ \\
Batched accumulation (10) & $n$ & $2$ & $2n$ \\
Shout link (11) & $\tau$ & $2d$ & $2d\tau$ \\
$\rho_b$ zerocheck reduction & -- & -- & $v_m$ \\
$m$-booleanity (12) & $v_m$ & $3$ & $3v_m$ \\
$\lambda$-batching (Round 3) & -- & -- & $1$ \\
$\rho_{\mathrm{ext}}$ zerocheck reduction & -- & -- & $n_\ell{+}n$ \\
Fused recurrence (13) & $v_m$ & $\le5$ & $5v_m$ \\
$\rho_{\mathrm{fix}}$ zerocheck reduction & -- & -- & $n$ \\
Fixpoint certificate (14) & $n$ & $2$ & $2n$ \\
Terminal opening & -- & -- & $0$ \\
\midrule
\multicolumn{4}{l}{\emph{Graph registration ($\pi_{\mathrm{wf}}$):}} \\
A: $\Theta$ booleanity & $n$ & $\le3$ & $3n$ \\
B: $\mathrm{OneD}$ bool.\ + rows & $n{+}n_k$ & $\le3$ & $3(n{+}n_k)$ \\
C: $s$ booleanity + weight & $\tau$ & $\le3$ & $3\tau$ \\
D: chunk checks, $\gamma$-batched & $\tau{+}b_{\max}$ & $\le3$ & $3(\tau{+}b_{\max}){+}2d$ \\
E: bridge (8) & $\tau$ & $\le d$ & $d\tau+n$ \\
F: degree consistency (9) & $n{+}n_k$ & $\le4$ & $4(n{+}n_k)$ \\
A--F eq-reductions & -- & -- & $\le3n{+}2(n{+}n_k)$ \\
 & & & $\quad{}+2\tau{+}(\tau{+}b_{\max})$ \\
\bottomrule
\end{tabular}
\end{center}
The per-query rows are those of the committed-layer mode with the $R\cdot K$
openings of (5), as in the clear core. When (5) is checked through (5$'$), as
under the transport, the row ``$\alpha$-batching'' is replaced by the two rows
marked $\dagger$ in \Cref{prop:virtual-layer}(a), by the argument of its
proof. \Cref{prop:virtual-layer}(a) also gives the rows of the virtual-layer
mode.
\end{lemma}

\begin{proof}
Each sum-check row follows the standard analysis: a $v_i$-variable
sum-check whose summand has per-variable degree $d_i$ accepts a false claim
with probability at most $d_iv_i/|\mathbb F|$~\cite{thaler2025sumcheck}.
The degrees are read off \Cref{app:protocol-details}: the accumulation summand (10)
is a product of two multilinears. The Shout summand (11) is a product of
$2d$ multilinears in the slot variables. The booleanity summand (12) is
$\operatorname{eq}\cdot m\cdot(m-1)$, while the fused summand (13) has product
groups of at most five multilinear factors. The fixpoint summand (14) is
$\operatorname{eq}$ times a difference of multilinears. Checks A--F are
zerochecks and weighted sum-checks of the tabulated widths, with check D
running once, $\gamma$-batched over all $2d$ chunks, on the widest
transposed cube.  The point-challenge rows are Schwartz--Zippel events, one
per sampling. A violated polynomial identity survives a fresh $v$-variable
challenge with probability at most $v/|\mathbb F|$. The $Rn$ row covers the
sum-to-one and count identities of (5), verified on the opened
$\widetilde m$ values at $r_v$ for each of the $R$ layers. The batching
rows are instances of \Cref{lem:batching}.  Every sum-check final claim is
discharged against the opening accumulator, and conditioned on all accepted
openings being correct evaluations of the committed tables (probability
$\ge1-\varepsilon_{\mathrm{bind}}$ by
\Cref{lem:pcs-binding}), acceptance despite unsatisfiability requires at
least one tabulated event. The union bound gives $\epsilon_{\mathrm{sc}}$.

For round-by-round soundness, call a transcript prefix \emph{doomed} if the
claim outstanding after the challenges drawn so far is false for the
committed tables.  The empty transcript of an unsatisfiable instance is
doomed. An accepting final state is not doomed when openings are correct.
A single verifier challenge un-dooms the state with
probability at most $d_i/|\mathbb F|$ (Schwartz--Zippel on one univariate
round message), $v/|\mathbb F|$ (one $v$-variable point challenge), or
$m/|\mathbb F|$ (one batching draw).  No challenge is drawn before the data
it binds is absorbed: the registration digest precedes all per-query
challenges, and the per-query commitments are absorbed in Round~0. The
protocol has no post-challenge commitment (the restriction $f$ is virtual
and never committed), so the doomed-state predicate is well defined at
every prefix.
\end{proof}

\paragraph{Concrete soundness at BN254.}
$|\mathbb F|\approx2^{254}$.  At deployment bounds as generous as $n=32$,
$R\le255$ ($n_\ell=8$), $\Delta_{\max}\le255$ ($n_k=8$), $T\le2^{40}$
($\tau=40$), $d=8$, and $b_{\max}=4$ ($v_m=48$), the per-query numerator is
dominated by $Rn=8160$ and $2d\tau=640$ and totals below $2^{14}$, and the
registration numerator is below $2^{11}$. Hence,
$\epsilon_{\mathrm{sc}}<2^{-240}$ per clause, and a union bound over the
$|A|+2$ clauses of a set-necessity instance keeps the total below
$2^{-234}$ for any plausible $|A|$. For ordinary soundness, the
round-by-round random-oracle loss at $Q_{\mathrm{ro}}+1$ with
$Q_{\mathrm{ro}}=2^{64}$ keeps false
acceptance below $2^{-170}$. Knowledge extraction additionally pays the
tree-forking loss stated in \Cref{cor:fs}.

\begin{theorem}[Knowledge soundness of the argument]
\label{thm:ks}
Assume the PCS properties of \Cref{lem:pcs-binding}. Let $c$ and $q_i$ be
the public class and claim counts of \Cref{lem:staged-extraction}. The
interactive argument is $(W,\varepsilon_{\mathrm{ks}})$-tree extractable for
\[
W=W_{\mathrm D}c\prod_{i=1}^{c}\max(1,q_i),
\qquad
\varepsilon_{\mathrm{ks}}
 \le \epsilon_{\mathrm{sc}}+\varepsilon_{\mathrm{bind}}
      +\varepsilon_{\mathrm{open}}.
\]
The protocol has a fixed inventory of table-shape classes, and every $q_i$ is
polynomial in the public descriptor. Thus $W$ is polynomial. By witness-extended
emulation, there is an expected-polynomial-time extractor that outputs a
registration witness $\mathcal G$ and clause witnesses satisfying the
registered sparse-graph relation whenever the prover's accepting advantage
is non-negligible above $\varepsilon_{\mathrm{ks}}$. In the virtual-layer mode the statement holds with $\epsilon_{\mathrm{sc}}$ replaced by $\epsilon^{\mathrm v}_{\mathrm{sc}}$ and the claim counts of \Cref{prop:virtual-layer}(b), and the clause witness is the extracted $m$ together with the layers that it and $\mathcal G$ define by (22).
\end{theorem}

\begin{proof}
Build the accepting-transcript tree of \Cref{lem:staged-extraction}. Its
$\varepsilon$ branches recover each native-size class polynomial, and its
$\gamma_i$ branches recover every table polynomial within class $i$. The Dory
extractor at the leaves binds those polynomials to the commitments absorbed in
the common transcript prefix. The opening layer fails only with
$\varepsilon_{\mathrm{open}}$.

Conditioned on successful extraction and evaluation binding,
\Cref{lem:rbr-soundness} forces the recovered tables to satisfy checks A--F
and the per-query identities (10)--(14), except with
$\epsilon_{\mathrm{sc}}$. These identities are membership in the registered
sparse-graph relation. \Cref{lem:graph-binding} identifies the same extracted
registration tables across every query and clause. The extraction-tree size
is the product in the theorem by Dory's composition lemma
~\cite[Lem.~4]{lee2021dory}. Because it is polynomial and the total failure
probability is negligible, Dory's tree-extraction to witness-extended-emulation
result~\cite[Lem.~5]{lee2021dory} gives the expected-polynomial-time
extractor claimed above. The extraction tree is an analysis artifact: its
size enters only the security reduction, and no concrete-efficiency claim
is made for the extractor.
The last sentence of the statement is proved in
\Cref{prop:virtual-layer}(b).
\end{proof}

\begin{corollary}[Non-interactive argument]
\label[corollary]{cor:fs}
The interactive argument of \Cref{thm:ks} is round-by-round sound with the
per-challenge errors of \Cref{lem:rbr-soundness} and is
$\mathbf{k}$-special-sound for the branching vector used by its extraction
tree. Therefore, the Fiat--Shamir compilation in the random-oracle model is
knowledge sound against an adversary making $Q_{\mathrm{ro}}$ oracle queries,
with knowledge error at most
\[
(Q_{\mathrm{ro}}+1)\varepsilon_{\mathrm{ks}}.
\]
The extractor uses an expected number of at most
$W+Q_{\mathrm{ro}}(W-1)$ accepting-tree queries, in addition to polynomial
local work~\cite[Thms.~3--4]{attema2023fiat}.
\end{corollary}

\begin{proof}
Round-by-round soundness with the doomed-state predicate of
\Cref{lem:rbr-soundness} implies that Fiat--Shamir preserves soundness in
the ROM with a multiplicative $Q_{\mathrm{ro}}$ loss. Each oracle query
gives the adversary one attempt to move a doomed prefix to an un-doomed
one, each attempt succeeds with at most the per-challenge error, and a union
bound gives the ordinary soundness claim.

Knowledge extraction needs more than one accepting transcript. The extractor
rewinds and reprograms the oracle at the queries producing each
$\gamma_i$, the cross-class $\varepsilon$, and the internal Dory challenges.
All commitments, table indices, claims, and class finals that a challenge
binds occur before its oracle query. Sibling executions therefore share the
required prefix and differ only in the forked challenge and its continuation.
This is the multi-round $\mathbf{k}$-special-sound setting analyzed by
Attema, Fehr, and Kloo{\ss}~\cite{attema2023fiat}. Their Fiat--Shamir
extractor constructs the required accepting tree with the stated expected
query cost and multiplies the interactive knowledge error by
$Q_{\mathrm{ro}}+1$. Applying \Cref{thm:ks} to that tree yields the witness.
\end{proof}

\begin{theorem}[Sound necessity certification]
\label{thm:snc}
Under the assumptions of \Cref{thm:ks} and \Cref{cor:fs} (which give
knowledge soundness of the registration and online arguments for
$\mathcal R_{\mathsf{SetNec}}$ with negligible error), $\prot$ satisfies
\Cref{def:snc}.  Negative clauses require their fixpoint certificates, so the
claim does not assume a bound on graph depth.
\end{theorem}

\begin{proof}
Suppose an adversary produces an accepting proof for a false instance with
non-negligible probability.  Knowledge soundness extracts registered tables
and clause witnesses satisfying the checked relations.  By
\Cref{lem:graph-binding}, the extracted tables are the tables fixed by
$\sigma_G$.  By \Cref{lem:encoding-correctness}, each extracted clause
satisfies $\mathcal R_{\mathrm{Reach}}$ (in the virtual-layer mode by \Cref{prop:virtual-layer}(a)--(b)). By
\Cref{lem:reachability-correctness}, its terminal bit is correct for the
registered graph.  The clause pattern therefore implies the asserted
set-necessity predicate, contradicting that the instance was false.
\end{proof}

\paragraph{Registration integrity under deployment hypotheses.}
The two lemmas below formalize the registration-side trust boundary
discussed in \Cref{sec:problem-setting,sec:protocol}, and are the structural facts behind
layers L1 and L2 of \Cref{app:graph-integrity}: they are properties
of the registration step rather than of any per-query proof, and each is
conditional on the deployment hypothesis it names.  Neither weakens the standing caveat that
authorization of $\Theta$ and exactness of $V_0$ are external obligations.

\begin{lemma}[Schema exclusion]
\label[lemma]{lem:schema-exclusion}
Let $\mathsf{Compile}$ be a public deterministic map from a family of tool
schemas $\{s_\rho\}_{\rho\in V_{\mathrm{tool}}}$ to a workflow graph, and
assume it is \emph{schema-local}: the edges of
$\mathsf{Compile}(\{s_\rho\}_\rho)$ incident to a tool node $\rho$ are
determined by $s_\rho$ alone.  Suppose the registrar receives, for each
$\rho$, the schema $s_\rho$ and a signature on its digest $h_\rho=H(s_\rho)$,
for a collision-resistant $H$ and a signature scheme that is existentially
unforgeable under chosen-message attack, under $\rho$'s declared owner key,
and accepts a registration only if every signature verifies and
$\mathsf{Compile}(\{s_\rho\}_\rho)$ equals the edge multiset registered in
(20).  Let $I\subseteq V_{\mathrm{tool}}$ be the tools whose signing keys
the provider does not control.  Then, except with negligible probability,
the registered adjacency agrees with the signed schemas on every edge
incident to a tool in $I$. In particular, adding a required input to such
a tool demands a signature forgery or a collision in $H$.
\end{lemma}

\begin{proof}
\Cref{lem:graph-binding} fixes one edge multiset from (20). Acceptance
forces it to equal $\mathsf{Compile}(\{s_\rho\}_\rho)$ for the schema
family that the registrar checked, and collision resistance of
$H$ fixes each $s_\rho$ from $h_\rho$.  For $\rho\in I$, a digest other
than that of the schema its owner signed is a valid signature on a message
that key never signed, contradicting existential unforgeability.
Schema-locality then determines the edges incident to $\rho$ from the
signed schema.  Tools outside $I$ are unconstrained by this argument.
\end{proof}

\begin{lemma}[Add-only registration]
\label[lemma]{lem:add-only}
Suppose registration records are published in an append-only log supporting
inclusion and consistency proofs, clients verify both against the views
they observe, and every per-query transcript absorbs the digest of the
record it is proven against (\Cref{sec:protocol}).  Then, except with
negligible probability, for any two accepting proofs whose registration
digests $d$ and $d'$ were verified against consistent views, either
$d=d'$ or the digests occupy distinct positions in the log. In the first
case, both proofs are relative to the same registered tuple $\mathcal G$ by
\Cref{lem:graph-binding}. In the second case, $d$ and $d'$ occupy
distinct positions of one totally ordered log visible to every client.  A
provider may therefore add a registered structure, but cannot replace one
already observed and cannot present different structures to different
clients at the same position.
\end{lemma}

\begin{proof}
Two views that pass a consistency check are prefixes of a common log, so an
entry included in one sits at the same position in the other.
Equivocation would require two views that pass the check yet disagree at
some position, and retraction would require a later view whose consistency
proof omits an already included leaf. Either event breaks the log's security.
For a fixed digest $d$, \Cref{lem:graph-binding} makes every accepting
proof that absorbs $d$ relative to the one tuple $d$ determines.  The
lemma constrains replacement, not content: appending a fresh registration
remains possible, and what the log supplies is that the append is public.
\end{proof}

\subsection{Privacy of the Optional ZK Mode}

The clear protocol benchmarked in \Cref{sec:eval-zk} is not
zero-knowledge: its commitments are not hiding and its sum-check and opening
values are sent in the clear.  The following property applies only when both
the blinded graph registration record and the NovaBlindFold transport of
\Cref{subsec:zk-blindfold} are enabled.

\begin{definition}[Public leakage profile]
\label[definition]{def:leakage-profile}
For a registered graph, let
\[
\begin{aligned}
\mathcal L(G)=(V_{\mathrm{src}},V_0,V_{\mathrm{term}},n,T,\tau,
              \{b_i\},K,R,{}\\
\mathsf{mode},\mathsf{transport}).
\end{aligned}
\tag{24}
\]
It includes the public label inventories and clamp indices, every table and
commitment shape, the exact edge-slot count, the count alphabet and round
budget, and the choice of activation virtualization and ZK transport.
The public query $(B,A,t)$ and hence $|A|$ are additional per-query leakage.
No claim is made for graph pairs with different leakage profiles.
If the provider publishes a necessity profile (\Cref{app:graph-integrity},
L4), that profile is public input as well, and $\mathcal L(G)$ is read with it
appended. It discloses the source-to-terminal reachability function of every
profiled terminal, so the statements below hide only what lies beyond it.
They presuppose that the profile's proofs are produced over the blinded
transport.
\end{definition}

\begin{lemma}[Transcript shape]
\label[lemma]{lem:transcript-shape}
Fix the public parameters and a set-necessity statement $x=(B,A,t)$ with
round budget $R$.  For every graph admissible under the descriptor, the
number, order, sizes, and polynomial degrees of all messages in a blinded
proof for $x$ are a deterministic function of $\mathcal L(G)$ and the
public statement (including $|A|$) alone.  In particular the shape is
independent of the committed node types $\Theta$, the AND/OR mix, and the
individual in-degrees.
\end{lemma}

\begin{proof}
The message inventory follows directly from \Cref{app:protocol-details}. A proof consists of $|A|+2$ clause
instances of the same round structure, so it suffices that one instance's
inventory is fixed.  Round~0 sends $R+2$ blinded commitments
($C_{x^{(0)}},\ldots,C_{x^{(R)}},C_m$) and one seed opening: counts fixed
by $R$ and $n$.  Round~1 runs the aggregated check (5$'$): one
$(n_\ell+n_k)$-round sum-check with degree-2 messages and one claim on
$\widetilde m$. Because the count alphabet is padded, its length is the same
for every graph. The round also includes one $n$-round sum-check
with degree-2 messages for (10).  The Shout link is one $\tau$-round sum-check with
degree-$2d$ messages and $2d$ chunk claims: counts fixed by
$(\tau,\{b_i\})\in\mathcal L(G)$.  Round~2 is one $v_m$-round degree-3
sum-check. Round~3 has one $v_m$-round zerocheck of degree at most five with an
opening list whose length depends only on $R$. Rounds~4--5 have one $n$-round
degree-2 zerocheck and single openings.  The opening accumulator's class
inventory is determined by the descriptor (each class key is a table shape),
its per-class claim counts by $R$ and the clause count, and the per-class
zero-knowledge finishers by the deterministic public size policy of
\Cref{subsec:zk-blindfold}.  The registration record contributes one digest
per transcript, and the A--F proof shapes are fixed by the descriptor.  In
the blinded transport every round polynomial becomes a fixed-width
committed grid row, the verifier-check R1CS has size a fixed function of
the round counts above, and the fold and grid-Spartan~\cite{setty2020spartan} finisher add a
logarithmic number of fixed-shape messages.  Every count and degree above
is a function of $\mathcal L(G)$ and the statement only. This inventory is for committed layers. \Cref{prop:virtual-layer}(c) gives the inventory of the virtual-layer mode, which is the one measured in \Cref{tab:scaling}.
\end{proof}

\begin{remark}[The padding is load-bearing]
\label[remark]{rem:delta-distinguisher}
Without the padded count alphabet and the deterministic finisher policy,
two graphs agreeing on the rest of $\mathcal L(G)$ but with different
maximum in-degrees would produce transcripts with different message counts
(sum-checks whose lengths depend on $n_k$), and a
client could distinguish them from the shape alone.  With $K$ fixed by the
declared bound and padding mandatory, the shape carries no information
beyond $\mathcal L(G)$ and the statement.
\end{remark}

The indistinguishability game in \Cref{fig:agent-indist} compares graph
pairs with identical public leakage under an \emph{honest} oracle: the
challenger registers $G_b$ with fresh blinding randomness and answers every
set-necessity query honestly for the committed graph. It returns a proof when the
predicate holds and $\bot$ otherwise. Admissibility is the standard
functional-equivalence condition: if the chosen pair has mismatched leakage
profiles the experiment ends in a fresh-coin comparison, and if the queried
domain separates $\mathsf{SetNec}_{G_0}$ from $\mathsf{SetNec}_{G_1}$ the
guess is replaced by a fresh coin at finalization.  The protocol's
functionality \emph{is} the necessity oracle: it cannot and should not hide
what its answers reveal, and a pair whose necessity behavior differs on the
queried domain is separated by the answers themselves, which is
functionality, not leakage.  What the protocol must hide is everything
else: which edges exist, how tools compose, node types, in-degrees, and
intermediate routes.

\begin{figure}[t]
    \centering
    \begin{pchstack}[boxed,space=2mm]
        \maxsizebox{1\linewidth}{!}{%
            \procedure[linenumbering,skipfirstln]{$\experiment{ai}{\secparam}{\prot,\adv,R}$}{
                \\[-0.2cm]
                \mathsf{pp} \leftarrow \mathsf{Setup}(1^\lambda, k_{\max})\\
                (G_0,G_1) \leftarrow \adv(\mathsf{pp},R)\\
                \pcif \leakage(G_0) \neq \leakage(G_1)\\
                \pcind b \sample \{0,1\}\\
                \pcind b' \sample \{0,1\}\\
                \pcind \pcreturn [b'=b]\\
                b \sample \{0,1\}\\
                Q \gets \emptyset\\
                (\sigma_b, r_b) \leftarrow \mathsf{Register}_{\mathrm{zk}}(\mathsf{pp}, G_b)\\
                b' \leftarrow \adv^{\oracle_b}(\sigma_b,R)\\
                \pcif \exists q \in Q:\ \mathsf{SetNec}^{(R)}_{G_0}(q) \neq \mathsf{SetNec}^{(R)}_{G_1}(q)\\
                \pcind b' \sample \{0,1\}\\
                \pcreturn [b'=b]
            }
            \procedure[linenumbering,skipfirstln]{Oracle $\oracle_b(B,A,t)$}{\
                \\[-0.2cm]
                Q \gets Q \cup \{(B,A,t)\}\\
                \pcif \mathsf{SetNec}^{(R)}_{G_b}(B,A,t) \neq 1\ \pcreturn \bot\\
                x \gets (B,A,t)\\
                \pi \leftarrow \mathsf{Prove}_{\mathrm{zk}}(\mathsf{pp},\sigma_b,x,w_b)\\
                \pcreturn \pi
            }
        }
    \end{pchstack}
    \caption{Agent indistinguishability against a semi-honest client, with the
blinded registration and prover of \Cref{subsec:zk-blindfold}.
Admissibility violations end in a fresh coin. Shape mismatches and
answer differences are functionality and confer no advantage.}
    \label{fig:agent-indist}
\end{figure}

Define
$\advan{ai}{\prot,\adv,R}:=\bigl|
\Pr[\experiment{ai}{\secparam}{\prot,\adv,R}=1]-\tfrac12\bigr|$.

\begin{definition}[Agent indistinguishability]
\label[definition]{def:ai}
Protocol $\prot$ satisfies agent indistinguishability if
$\advan{ai}{\prot,\adv,R}\le\negl(\lambda)$ for all PPT adversaries and
round budgets $R$.
\end{definition}

\begin{remark}[Answer-pattern independence]
\label[remark]{rem:answer-pattern}
On every admissible run and for every queried $q\in Q$, the event
$\oracle_b(q)\neq\bot$ coincides with
$\mathsf{SetNec}^{(R)}_{G_0}(q)=\mathsf{SetNec}^{(R)}_{G_1}(q)=1$ and is
therefore independent of the hidden bit.  This is a consequence of
admissibility, not of any refusal behavior built into the oracle: the
oracle answers every query honestly for the committed graph. The
substantive guarantee that proofs reveal nothing beyond their answers follows
from \Cref{prop:zk-transport} through
\Cref{thm:ai,lem:query-leakage}.
\end{remark}

The transport hides the committed verifier-check R1CS through sample-and-fold
masking (\Cref{subsec:zk-blindfold}). The following lemma states the required
blinding property.

\begin{lemma}[Folding blinding]
\label[lemma]{lem:fold-hiding}
Fix the committed relaxed-R1CS shape of the verifier-check instance of
\Cref{subsec:zk-blindfold}. Its shape is determined by the round counts of
\Cref{lem:transcript-shape}, and therefore by $\mathcal L(G)$ and the public
statement alone. Let its witness length be $M$. Suppose the prover
\emph{(i)} samples a random satisfying relaxed pair by drawing the witness
vector $W_2\in\mathbb F^{M}$ and the public IO slots uniformly at random
and setting the slack vector to the residual, so that every draw is
satisfying and $W_2$ is uniform, \emph{(ii)} commits to the sampled pair
with fresh Pedersen~\cite{pedersen1991non} blinds, and \emph{(iii)} folds the real satisfying pair
with the sampled one under a folding challenge $\rho\neq0$ as
$W:=W_1+\rho W_2$, with the instance components folded by the standard
relaxed-R1CS rule.  Then the folded pair is satisfying, the folded witness
is uniform over $\mathbb F^{M}$ and independent of $W_1$. It acts as a
one-time pad, and the distribution of everything the verifier sees in the folded
instance and the finisher depends only on the R1CS shape, not on the real
transcript values.  This is the blinding-by-folding technique of
HyperNova~\cite{kothapalli2024hypernova}, specialized to this shape.
\end{lemma}

\begin{proof}
Relaxedness makes every draw of (i) satisfying: the slack vector absorbs
the quadratic residual by definition.  For fixed $\rho\neq0$ and fixed
$W_1$, the map $W_2\mapsto W_1+\rho W_2$ is a bijection of
$\mathbb F^{M}$. Uniformity of $W_2$ makes $W$ uniform and independent of
$W_1$, and the same argument applies coordinatewise to the folded IO
slots.  The folded pair satisfies the relaxed relation by the folding
identity, with the cross term committed under a fresh blind, and the
remaining folded components are functions of the folded witness and public
data.  The non-zero-knowledge grid-Spartan finisher is therefore run on an
input whose distribution is a function of the R1CS shape and a uniform
witness, which is what lets the simulator of \Cref{prop:zk-transport} run
it honestly on a pair it sampled itself.  One qualification: the folding
challenge is derived by Fiat--Shamir from a transcript that already
contains the commitment to the sampled pair, so the two are independent
only computationally under the hiding of that commitment. This hiding is
also an assumption of \Cref{prop:zk-transport}.
\end{proof}

\begin{proposition}[Zero knowledge of the blinded transport]
\label[proposition]{prop:zk-transport}
Assume hiding of the Pedersen-style blinded commitments, and model
Fiat--Shamir as a random oracle.  Then the NovaBlindFold transport of
\Cref{subsec:zk-blindfold} applied to the argument of \Cref{sec:protocol}
is honest-verifier zero knowledge for the registered sparse-graph
relation. There is a simulator that, given the public statement and the
leakage profile of \Cref{def:leakage-profile}, produces transcripts
computationally indistinguishable from real ones.
\end{proposition}

\begin{proof}
The simulator $\mathcal S$ works phase by phase and never touches the
witness.

\emph{(i) Commitments.} For every blinded per-query commitment in
$C_{x^{(0)}},\ldots,C_{x^{(R)}}$ and $C_m$, $\mathcal S$ outputs a
fresh blinded commitment to the zero polynomial of the same shape. The
blinded registration record is part of the public statement and is copied
verbatim.  The number and shapes of these commitments are functions of
$\mathcal L(G)$ and the statement (\Cref{lem:transcript-shape}). The
protocol has no post-challenge commitment (the restriction is virtual).
By hiding of the blinds, each substitution changes the view by at most the
hiding advantage. A hybrid over the $O(R)$ commitments gives a negligible
total. In the virtual-layer mode $C_m$ is the only such commitment.

\emph{(ii) Committed sum-check rounds.}  In the transport every round
polynomial is committed as a grid row with a fresh blind, and the round
equations, claim chaining, and endpoint reconstructions are constraints of
the committed verifier-check R1CS rather than cleartext checks.
$\mathcal S$ commits to uniformly random rows of the correct widths.  The
zerocheck claims are public because each equals zero. The batched Round-1 claim
and every interior evaluation are witness-dependent and enter only as
committed slots of the R1CS, so $\mathcal S$ carries values of its own
choosing in those slots.

\emph{(iii) The fold and the finishers.}  By \Cref{lem:fold-hiding}, the
folded instance--witness pair the verifier sees is a one-time-padded
combination whose distribution depends only on the R1CS shape.
$\mathcal S$ samples its own random satisfying relaxed pair whose claim
slots carry its running values, folds it with a second independent random
satisfying pair, and runs the grid-Spartan finisher honestly on the
result.  Each per-class zero-knowledge finisher opens the class's
homomorphically combined commitment to a value that stays committed and is
linked to an R1CS slot. $\mathcal S$ runs each finisher on the combined
commitment with its own committed value, indistinguishable by the hiding
of the value commitments and the zero-knowledge of the finisher argument.

\emph{(iv) Public checks.}  The only cleartext values are public by
design: the seed-check right-hand side
$\widetilde{\mathbf 1}_S(r_s)$, computable from the public seed set, and
the terminal opening value, which equals the claimed bit.  Real and
simulated transcripts agree on them exactly. \Cref{prop:virtual-layer}(d) lists the public values of the virtual-layer mode.

The transcript shape is a function of $\mathcal L(G)$ and the statement
(\Cref{lem:transcript-shape}), so the hybrids compare identically shaped
transcripts, and the total advantage is bounded by the summed hiding
advantages, which is negligible.  After Fiat--Shamir the same simulator
programs the random oracle with its sampled challenges, which are uniform
and independent, so the compiled non-interactive proofs are zero knowledge
as well.  The argument covers the transport as implemented, in which each
commitment-key class carries its own blinded finisher. Extending the
simulator to the staged unified zero-knowledge opening is deferred, and we
state it as an explicit \textsc{open} item rather than assuming it.
\end{proof}

\begin{proposition}[Knowledge soundness of the blinded transport]
\label[proposition]{prop:zk-knowledge-soundness}
Assume the knowledge soundness of the Nova folding scheme and grid-Spartan
finisher, knowledge binding of the blinded opening arguments, and
Fiat--Shamir in the random-oracle model. Then the NovaBlindFold transport
preserves the knowledge soundness of the clear argument. In particular, an
extractor for an accepting blinded proof obtains a witness for the same
registered sparse-graph relation.
\end{proposition}

\begin{proof}
The transport commits to the clear verifier's messages and checks their
round equations, claim chaining, endpoint reconstructions, and terminal
condition inside the verifier-check R1CS. Knowledge soundness of the
grid-Spartan finisher extracts a witness satisfying the folded R1CS. Knowledge
soundness of the Nova fold then extracts satisfying witnesses for its input
instances, including the instance containing the real committed verifier
execution. Knowledge binding of the per-class finishers and link arguments
forces the extracted endpoint slots to equal evaluations of the registered
polynomial commitments. The extracted real instance therefore determines an
accepting clear transcript for the same public statement and registration
digest. Applying the clear-core extractor of \Cref{thm:ks,cor:fs} yields a
witness for the registered sparse-graph relation. Vega applies the same
reduction to a PIOP. It encodes the PIOP verifier in split-committed R1CS,
applies NovaBlindFold, and concludes that satisfaction of the folded instance
implies acceptance by the original PIOP verifier
~\cite{kaviani2026vega}. This is the sequential composition underlying
NovaBlindFold and HyperNova
~\cite{kothapalli2022nova,kothapalli2024hypernova}. The total knowledge error
is the sum of the clear-core, folding, finisher, and opening-extraction errors,
with the Fiat--Shamir loss of \Cref{cor:fs}. For the virtual-layer mode the committed verifier is the one of \Cref{prop:virtual-layer}(e), and \Cref{prop:virtual-layer}(b) takes the place of \Cref{thm:ks,cor:fs}.
\end{proof}

\begin{theorem}[Agent indistinguishability]
\label{thm:ai}
Assume that the blinded registration commitments are hiding and binding, the
NovaBlindFold proof is zero-knowledge for the registered sparse-graph
relation (\Cref{prop:zk-transport}), and all received group elements are
validated in the required prime-order subgroups.
Then $\prot$ satisfies \Cref{def:ai} in the random-oracle model.
\end{theorem}

\begin{proof}
Let $k$ bound the number of oracle queries. We proceed through hybrids.
$H_0$ is the real
experiment with $b=0$.  $H_1$ replaces every proof on an accepted query by
the output of the simulator of \Cref{prop:zk-transport}, which takes only
the public statement and $\mathcal L(G_0)$. Every accepted query is a true
instance for $G_0$, so $H_0\approx_c H_1$ by a hybrid over the $k$
queries.  In $H_1$ the view consists of the blinded record $\sigma_0$, the
answer pattern, and simulated transcripts whose shape is the fixed
function of \Cref{lem:transcript-shape}.  $H_2$ replaces $\sigma_0$ by a
blinded record for $G_1$: no other component depends on the committed
graph beyond $\mathcal L(G_0)=\mathcal L(G_1)$ and the answer bits, which
agree on all queried instances on admissible runs
(\Cref{rem:answer-pattern}), and inadmissible runs end in a fresh coin. Thus,
$H_1\approx_c H_2$ by hiding of the registration commitments.  $H_3$
replaces the simulated proofs by real proofs under $G_1$. Admissibility
ensures these instances are valid, so $H_2\approx_c H_3$ by
\Cref{prop:zk-transport} again, and $H_3$ is the real experiment with
$b=1$.  The total advantage is at most
$2k\,\epsilon_{\mathrm{zk}}+\epsilon_{\mathrm{hide}}$, which is
negligible. The argument does not depend on the layer mode. The mode is a component of $\mathcal L(G)$, so both graphs run the same one, and for the virtual-layer mode $H_1$ and $H_3$ use the simulator and the transcript shape of \Cref{prop:virtual-layer}(c)--(d).

Subgroup validation is a premise because accepting arbitrary target-group
encodings can invalidate the binding assumptions used by the hybrid.  In
particular, a cyclotomic norm check is not by itself a proof of
membership in the prime-order subgroup, so the implementation performs the
full prime-order check (\Cref{subsec:zk-blindfold}).
\end{proof}

\paragraph{Scope.}
The theorem hides only data not listed in $\mathcal L(G)$.  It does not hide
whether a proof was returned, because the game deliberately equalizes that
answer pattern. A deployment that answers on graph-dependent validity leaks
that predicate.  It also assumes an audited, authorized registration and
fresh blinding randomness.  Tool behavior after disclosure and downstream use
of a released value remain outside the reachability proof. When a necessity profile is published (\Cref{app:graph-integrity}), it is part of $\mathcal L(G)$, so the theorem compares graphs that have the same necessity profile.

Beyond paired functionally equivalent graphs, the next statement bounds
unconditionally what a semi-honest client learns from interacting on an
\emph{arbitrary} committed graph, with no equivalence restriction.

\begin{lemma}[Adaptive query leakage]
\label[lemma]{lem:query-leakage}
Let $\adv$ be a semi-honest client making $k$ adaptive set-necessity
queries $q_1,\ldots,q_k$, with $q_i=(B_i,A_i,t_i)$, to an honest agent
running the blinded protocol over the registered graph $G$.  For each
query let $\mathsf{clauses}_G(q_i)\in\{0,1\}^{|A_i|+2}$ denote its
clause-bit vector.  Then there is a PPT simulator $\mathcal S$ with
\[
\mathrm{View}_{\adv}\approx_c
\mathcal S\bigl(\mathcal L(G),\{\mathsf{clauses}_G(q_i)\}_{i=1}^{k}\bigr):
\]
the client's entire view is computationally indistinguishable from one
generated from the public leakage profile and the queried truth-table bits
alone.  In particular, $k$ adaptive observations reveal at most
$\sum_{i=1}^{k}(|A_i|+2)$ bits of the reachability truth table of $G$
beyond $\mathcal L(G)$.
\end{lemma}

\begin{proof}
Hybrid over queries.  If $\mathsf{SetNec}^{(R)}_G(q_i)=1$, replace the
honest proof with the output of the simulator of \Cref{prop:zk-transport}
on the public statement, which $\mathcal S$ assembles from
$\mathcal L(G)$, the query, and the clause bits. If the predicate is
false, the honest response is $\bot$, computable from the clause bits.
Each replacement changes the view by at most $\epsilon_{\mathrm{zk}}$, and
by \Cref{lem:transcript-shape} every simulated transcript has the correct
shape, so no residual information flows through message counts, sizes, or
degrees.  Finally, replace the blinded registration record with one for a
fixed dummy graph with the same $\mathcal L$. Hiding bounds this change by
$\epsilon_{\mathrm{hide}}$.  The resulting view is computed from
$(\mathcal L(G),\{\mathsf{clauses}_G(q_i)\}_i)$ only.
\end{proof}

\paragraph{What the queried bits mean.}
The bits of \Cref{lem:query-leakage} can also be learned from the service's
input and output behavior. A client could disclose $B$, withhold $A$, and
observe whether goal $t$ completes. The proof interface makes this probing
cheaper because it answers hypothetical queries without disclosure or
execution. Rate limits can bound how quickly a client collects the bits. The
answers describe the committed graph's structure. They are not observations
of actual executions. For a terminal whose complete necessity profile is published, these bits are already determined by the profile, so the bound of \Cref{lem:query-leakage} is informative for unprofiled terminals and for providers that publish no profile. On a profiled terminal whose profile is complete, an online proof reveals no further bit; it makes the answer independent of the registrar's completeness attestation (\Cref{app:graph-integrity}).

\subsection{Changes to the Graph}
\label{subsec:graph-changes}

The statements above concern one registered graph. Two further statements
describe how the certified predicates behave when the graph changes. They are
used in \Cref{subsubsec:sparsity-ablation,subsubsec:eval-ama}.
Write $\mathcal A_G^{(r)}(S)$ for the active set of
\Cref{subsec:ci-on-zkp-graph} on the graph $G$. In this subsection the
activation rule is started from an arbitrary set $S\subseteq V$.

\begin{definition}[In-edge-preserving extension]
\label[definition]{def:extension}
A workflow graph $G'$ is an \emph{in-edge-preserving extension} of $G$ if it
contains every vertex and edge of $G$, every vertex of $G$ keeps its class in
$G'$, and every tool of $G$ has the same predecessor set in $G'$ as in $G$.
Equivalently, $G'$ adds vertices and edges to $G$, and every added edge enters
a derived argument, a terminal, or a new tool.
\end{definition}

\begin{lemma}[Monotonicity under in-edge-preserving extensions]
\label[lemma]{lem:extension-monotone}
Let $G'$ be an in-edge-preserving extension of $G$. Then
$\mathcal A_G^{(r)}(S)\subseteq\mathcal A_{G'}^{(r)}(S)$ for every
$S\subseteq V$ and every $r\ge0$. Hence
$\mathsf{Reach}^{(R)}_G(S,t)\le\mathsf{Reach}^{(R)}_{G'}(S,t)$ for every
terminal $t$ of $G$. Passing from $G$ to $G'$ can therefore turn the
sufficiency clause of $\mathsf{SetNec}$ on and its non-redundancy and
per-element clauses off, and never the reverse. In particular, a request that
is redundant or reducible on $G$ is not certifiable on $G'$.
\end{lemma}

\begin{proof}
By induction on $r$. The case $r=0$ is $S\subseteq S$. A tool $\rho$ of $G$
fires in $G$ at round $r$ only if
$\emptyset\ne\mathrm{Pred}_G(\rho)\subseteq\mathcal A_G^{(r)}(S)$. Its
predecessor set is the same in $G'$ and lies in $\mathcal A_{G'}^{(r)}(S)$ by
the induction hypothesis, so $\rho$ fires in $G'$. A derived argument or
terminal $v$ of $G$ fires in $G$ only if $\mathrm{Pred}_G(v)$ meets
$\mathcal A_G^{(r)}(S)$, and
$\mathrm{Pred}_G(v)\subseteq\mathrm{Pred}_{G'}(v)$, so $v$ fires in $G'$.
\end{proof}

The hypothesis on tools is necessary. If $G'$ adds one edge from an argument
$z$ to an existing tool $\rho$, a goal reached through $\rho$ can become
unreachable without $z$, and $z$ can become certifiably necessary. This is
the interface padding of \Cref{app:graph-integrity}. The lemma is a
statement about two graphs. It is separate from the monotonicity of
activation in the start set on one graph,
$S\subseteq S'\Rightarrow\mathcal A_G^{(r)}(S)\subseteq\mathcal A_G^{(r)}(S')$,
which holds for every graph and is what the per-element clause of
$\mathsf{SetNec}$ relies on.

\paragraph{Hub splitting.}
For a public bound $\beta\ge2$, $\mathsf{Split}_\beta(G)$ replaces the
predecessors of every vertex $v$ of in-degree above $\beta$ by a leveled
tree of least height, built from fresh vertices of type $\Theta(v)$ with
fan-in at most $\beta$, grouping the predecessors in a fixed public order. Let $\omega(v)$ be the
height of the tree of $v$, with $\omega(v)=1$ when $v$ is not split, and let
$\Omega=\max_v\omega(v)=\max(1,\lceil\log_\beta\Delta_{\max}\rceil)$, where
$\Delta_{\max}$ is the largest in-degree of $G$ before the split.

\begin{lemma}[Hub splitting preserves activation]
\label[lemma]{lem:hub-split}
Let $G'=\mathsf{Split}_\beta(G)$ with vertex set $V'\supseteq V$. For every
$S\subseteq V$ and $r\ge0$,
$\mathcal A_{G'}^{(r)}(S)\cap V\subseteq\mathcal A_G^{(r)}(S)\subseteq
\mathcal A_{G'}^{(\Omega r)}(S)$. Hence $G$ and $G'$ have the same least
fixpoint on $V$.
\end{lemma}

\begin{proof}
Each former predecessor of $v$ reaches $v$ in $G'$ by one path of
$\omega(v)\le\Omega$ edges through vertices of $v$'s type. AND and OR are
associative and activation is persistent, so a vertex $v\notin S$ is active
in $G'$ at round $s$ if and only if $s\ge\omega(v)$ and its rule in $G$ holds
on the vertices of $V$ that are active in $G'$ at round $s-\omega(v)$. Both
inclusions follow by induction on the round.
\end{proof}

Every clause of a necessity proof carries the fixpoint certificate, so an
accepted proof for $(B,A,t)$ against $G'$ with budget $R'$ establishes
$\mathsf{SetNec}^{(R')}_G(B,A,t)=1$, with its negative clauses at the least
fixpoint. For completeness the budget has to cover the longer paths of $G'$.
On an acyclic graph
$R'=R+\operatorname{depth}(G')-\operatorname{depth}(G)$ suffices when
$R\ge\operatorname{depth}(G)+1$, where $\operatorname{depth}$ is the number
of edges of a longest path. In general, cycles included, $R'=\Omega R$
suffices whenever $R\ge d+1$ in \Cref{thm:protocol-completeness}, because the
last activation in $G'$ then occurs by step $\Omega(d+1)-1$. The registration
record and its leakage profile $\mathcal L$ are those of $G'$: its $N$, $T$,
and $K$, and the budget $R'$. The bound $\beta$ is part of its
$\mathsf{mode}$.

\subsection{The Virtual-Layer Configuration}
\label{subsec:virtual-layer-analysis}

The zero-knowledge measurements of \Cref{tab:scaling} and
\Cref{subsec:zk-blindfold} run the virtual-layer mode of
\Cref{app:protocol-details}. The relation, the two experiments, and the
security definitions above do not depend on the mode. The mode changes which
objects are committed and how the recurrence is enforced. This subsection
supplies what the proofs need for it. \Cref{lem:layer-chain} shows that the
chain is sound. \Cref{prop:virtual-layer} restates the soundness bound, the
extractor, the transcript inventory, and the simulator, so that
\Cref{thm:ks,thm:snc,thm:ai} cover the measured configuration.

\begin{lemma}[Layer-chain soundness]
\label[lemma]{lem:layer-chain}
Fix tables $\Theta$, $\mathrm{OneD}$, and $m$ over $\mathbb F$ of the declared
shapes and a seed set $S\subseteq\{0,1\}^n$. Let $\sigma$ be the expression (19), let
$x^{(0)}=\mathbf 1_S$, and let $x^{(1)},\ldots,x^{(R)}$ be the tables that
(22) defines on the Boolean cube. Run the chain of
\Cref{app:protocol-details} on arbitrary initial claims, at least one of them
on layer $R$ and each fixed before the merge challenge of its layer, and suppose that every evaluation of
$\widetilde\Theta$, $\widetilde{\mathrm{OneD}}$, and $\widetilde m$ used in a
closing check is correct.
\begin{enumerate}[label=\textnormal{(\alph*)}]
\item If every initial claim is true, and $x^{(R)}=x^{(R-1)}$ when the
  certificate (14$'$) is run, the honest prover is accepted.
\item If some initial claim is false, or the certificate is run and
  $x^{(R)}\ne x^{(R-1)}$, the verifier accepts with probability at most
  \[
  \epsilon_{\mathrm{chain}}
  =\frac{\sum_{\ell=1}^{R}(J_\ell-1)+5(R+\chi)(n+n_k)+\chi n}
        {|\mathbb F|},
  \]
  where $J_\ell$ is the number of claims merged at layer $\ell$ and
  $\chi\in\{0,1\}$ indicates the certificate. The bound is round by round:
  $n/|\mathbb F|$ for $\rho_{\mathrm{fix}}$, $(J_\ell-1)/|\mathbb F|$ for
  $\eta_\ell$, and $5/|\mathbb F|$ for each sum-check round.
\end{enumerate}
Neither part assumes that the tables are Boolean or one-hot.
\end{lemma}

\begin{proof}
Call a claim $(p,y)$ on layer $\ell$ \emph{true} if
$y=\widetilde x^{(\ell)}(p)$. For $\ell\ge1$ put
$\psi_\ell(v,k)=x^{(\ell-1)}(v)B_0(k)
 +(1-x^{(\ell-1)}(v))\sigma(v,k)m(\ell-1,v,k)$.
Since $\sum_kB_0(k)=1$, (22) gives $\sum_k\psi_\ell(v,k)=x^{(\ell)}(v)$, hence
for every $p\in\mathbb F^n$
\[
\widetilde x^{(\ell)}(p)=\sum_{v,k}\operatorname{eq}(p,v)\,\psi_\ell(v,k).
\tag{25}
\]
This is an identity between tables and uses no property of their entries.

\emph{(a)} By (25) and linearity, true claims make (13$'$) a true sum. The
honest value $y=\widetilde x^{(\ell-1)}(r^{(\ell)})$ satisfies the closing
check and is a true claim on layer $\ell-1$, and a true claim on layer $0$
passes the base check. By (22) the right-hand side of (14$'$) is
$\sum_v\operatorname{eq}(\rho_{\mathrm{fix}},v)(x^{(R)}(v)-x^{(R-1)}(v))$,
which is zero when the last two layers agree.

\emph{(b) Merge.} Suppose a claim on layer $\ell\ge1$ is false when
$\eta_\ell$ is drawn. Then
$\Phi(\eta)=\sum_j\eta^{\,j}\bigl(y_j-\widetilde x^{(\ell)}(p_j)\bigr)$ is
a nonzero polynomial of degree at most $J_\ell-1$, fixed before $\eta_\ell$.
So $\Phi(\eta_\ell)\ne0$ except with probability
$(J_\ell-1)/|\mathbb F|$, and by (25) the two sides of (13$'$) then differ.

\emph{Sum-check.} The summand of (13$'$) is the restriction to the cube of
\[
\begin{aligned}
g_\ell(\mathsf v,\mathsf k)={}&\widetilde w_\ell(\mathsf v)\Bigl[\widetilde x^{(\ell-1)}(\mathsf v)
   \widetilde B_0(\mathsf k)\\
 &+\bigl(1-\widetilde x^{(\ell-1)}(\mathsf v)\bigr)\,
   \widehat\sigma(\mathsf v,\mathsf k)\,\widetilde m(\ell-1,\mathsf v,\mathsf k)\Bigr],
\end{aligned}
\]
with
$\widehat\sigma=\widetilde\Theta\,\widetilde{\mathrm{OneD}}
 +(1-\widetilde\Theta)(1-\widetilde B_0)$.
Its degree is at most five in each vertex variable $\mathsf v_i$, attained by
the product
$\widetilde w_\ell\,\widetilde x^{(\ell-1)}\,\widetilde\Theta\,
\widetilde{\mathrm{OneD}}\,\widetilde m$, and at most two in each count
variable $\mathsf k_i$. The verifier accepts round messages of degree five in
every round, so all $n+n_k$ rounds are charged at degree five. By
\Cref{lem:sumcheck-soundness}, a false claim (13$'$) leaves a false final
claim $\phi\ne g_\ell(r^{(\ell)},\kappa^{(\ell)})$ except with probability
$5(n+n_k)/|\mathbb F|$.

\emph{Closing.} The verifier accepts the reduction only if $\phi=h(y)$,
where
$h(Y)=\widetilde w_\ell(r^{(\ell)})\bigl[Y\widetilde B_0(\kappa^{(\ell)})
 +(1-Y)\,\widehat\sigma\,\widetilde m\bigr]$
is formed from the correct evaluations. Since
$h\bigl(\widetilde x^{(\ell-1)}(r^{(\ell)})\bigr)
 =g_\ell(r^{(\ell)},\kappa^{(\ell)})\ne\phi$,
acceptance forces $y\ne\widetilde x^{(\ell-1)}(r^{(\ell)})$. The claim passed
to layer $\ell-1$ is therefore false. The argument divides by no coefficient
of $h$, so it holds at every claim point, including a Boolean point such as
$v_t$ at which $\widetilde w_\ell(r^{(\ell)})$ may vanish.

\emph{Descent.} The false claim on layer $\ell-1$ is fixed before
$\eta_{\ell-1}$, so the three steps repeat. A false claim on layer $0$ is
rejected with certainty, because the verifier evaluates
$\widetilde{\mathbf 1}_S$ itself.

\emph{Certificate.} Let
$P(\rho)=\sum_v\operatorname{eq}(\rho,v)(x^{(R)}(v)-x^{(R-1)}(v))$. If
$x^{(R)}\ne x^{(R-1)}$, then $P$ is a nonzero multilinear polynomial and
$P(\rho_{\mathrm{fix}})\ne0$ except with probability $n/|\mathbb F|$. By (22)
the right-hand side of (14$'$) equals $P(\rho_{\mathrm{fix}})$, so the claim
(14$'$) is false. The sum-check and closing steps at its final point
$(r,\kappa)$, with
$h(Y)=\operatorname{eq}(\rho_{\mathrm{fix}},r)(1-Y)\,\widehat\sigma(r,\kappa)\,
\widetilde m(R-1,r,\kappa)$, pass a false claim to layer $R-1$ except with probability
$5(n+n_k)/|\mathbb F|$, and this claim is fixed before $\eta_{R-1}$.

A union bound over these events gives $\epsilon_{\mathrm{chain}}$. For the
round-by-round statement, call a prefix doomed if (14$'$) is pending with
unequal last layers, if a pending claim is false, or if a running sum-check
claim is false. The steps above show that one challenge un-dooms a prefix
with at most the stated probability and that the prover's closing message
cannot. An accepting transcript has only verified claims on layer $0$ pending
and is not doomed.
\end{proof}

\begin{proposition}[Coverage of the virtual-layer mode]
\label[proposition]{prop:virtual-layer}
Consider the argument of \Cref{app:protocol-details} in virtual-layer mode
with the certificate attached and $R\ge2$, and let $x^{(0)},\ldots,x^{(R)}$
be the layers that (22) defines from $\mathbf 1_S$ and the committed $\Theta$,
$\mathrm{OneD}$, and $m$. For $R=1$ the certificate's claim lands on layer
$0$, which adds one public value and shifts the counts below accordingly.

\emph{Completeness.} \Cref{thm:protocol-completeness} holds for this mode:
the chain accepts the honest prover by \Cref{lem:layer-chain}(a), (5$'$)
holds for honest tables, and the other phases are those of the
committed-layer mode.

\emph{(a) Soundness.} Suppose the committed tables violate one of the checks
A--F or, together with these layers, one of the conditions (ii), (iv), (v) of
$\mathcal R_{\mathrm{Reach}}$. Then the interactive verifier accepts with
probability at most
$\epsilon^{\mathrm v}_{\mathrm{sc}}+\varepsilon_{\mathrm{bind}}$, where
$\epsilon^{\mathrm v}_{\mathrm{sc}}$ sums the per-query rows below and the
registration rows of \Cref{lem:rbr-soundness}. Every phase is round-by-round
sound with the per-challenge errors of
\Cref{lem:rbr-soundness,lem:layer-chain}. Conditions (i) and (iii) hold by
the definition of the layers.

\begin{center}
\footnotesize
\setlength{\tabcolsep}{2.5pt}
\begin{tabular}{lccc}
\toprule
Phase & Vars $v_i$ & Deg.\ $d_i$ & Error $\times|\mathbb F|$ \\
\midrule
$m$ identities at $r_v$ (Round 1) & -- & -- & $Rn$ \\
$(\vartheta,\alpha)$-batching$^{\dagger}$ & -- & -- & $2R{+}1$ \\
Aggregated check (5$'$)$^{\dagger}$ & $n_\ell{+}n_k$ & $2$ & $2(n_\ell{+}n_k)$ \\
Batched accumulation (10) & $n$ & $2$ & $2n$ \\
Shout link (11) & $\tau$ & $2d$ & $2d\tau$ \\
$\rho_b$ zerocheck reduction & -- & -- & $v_m$ \\
$m$-booleanity (12) & $v_m$ & $3$ & $3v_m$ \\
$\rho_{\mathrm{fix}}$ zerocheck reduction & -- & -- & $n$ \\
Certificate reduction (14$'$) & $n{+}n_k$ & $\le5$ & $5(n{+}n_k)$ \\
Chain merges $\eta_R,\ldots,\eta_1$ & -- & -- & $\le R$ \\
Layer reductions (13$'$), $R$ of them & $n{+}n_k$ & $\le5$ & $5R(n{+}n_k)$ \\
Base check, terminal bit & -- & -- & $0$ \\
\bottomrule
\end{tabular}
\end{center}

The last four rows replace the rows ``Seed opening'',
``$\lambda$-batching'', ``$\rho_{\mathrm{ext}}$ zerocheck reduction'',
``Fused recurrence (13)'', ``Fixpoint certificate (14)'', and ``Terminal
opening'' of \Cref{lem:rbr-soundness}. Layer $\ell$ contributes
$J_\ell-1+5(n+n_k)\le5(n+n_k)+2$. The count rounds of a reduction have
degree two, but the verifier accepts degree-5 messages in every round, so all
$n+n_k$ rounds are charged at degree five. The rows marked $\dagger$ apply
when (5) is checked through (5$'$), as under the transport. With the
$R\cdot K$ openings of the clear core they revert to the row
``$\alpha$-batching'' of \Cref{lem:rbr-soundness}. With the $\dagger$ rows,
the per-query numerator is
\[
R(n+3)+1+7n+6(n_\ell+n_k)+2d\tau+5(R+1)(n+n_k).
\]

\emph{(b) Extraction.} \Cref{thm:ks} and \Cref{cor:fs} hold with
$\epsilon_{\mathrm{sc}}$ replaced by $\epsilon^{\mathrm v}_{\mathrm{sc}}$ and
with the extraction tree of \Cref{lem:staged-extraction}: the argument is
$(W,\varepsilon_{\mathrm{ks}})$-tree extractable with
$W=W_{\mathrm D}c\prod_{i=1}^{c}\max(1,q_i)$ for the claim counts $q_i$ below
(times the clause count when clauses share the accumulator) and $\varepsilon_{\mathrm{ks}}\le\epsilon^{\mathrm v}_{\mathrm{sc}}
+\varepsilon_{\mathrm{bind}}+\varepsilon_{\mathrm{open}}$. The accumulator has
no class beyond those of the committed-layer mode. Per clause it records
$R+3$ claims on $C_m$ ($RK+R+2$ with the $R\cdot K$ openings), $R+2$ claims
of the vertex shape (one on $C_D$ and $R+1$ on $C_\Theta$), $R+1$ claims on
$C_{\mathrm{OneD}}$, and one claim on each of the $2d$ chunk commitments. The
extractor outputs $\mathcal G$ and $m$ and computes the layers from them by
(22). The result satisfies the registered sparse-graph relation, so
\Cref{thm:snc} holds.

\emph{(c) Transcript shape.} \Cref{lem:transcript-shape} holds with the
following inventory for one clause of a blinded proof. The only per-query
commitment is the blinded $C_m$. Round~1 sends hidden values for
$\widetilde D(r_v)$ and $\Lambda$, the $(n_\ell+n_k)$-round sum-check of
(5$'$) with degree-2 messages and one hidden claim on $\widetilde m$, the
$n$-round sum-check of (10) with degree-2 messages, a hidden value for $c_E$,
the $\tau$-round Shout sum-check with degree-$2d$ messages and $2d$ hidden
chunk claims, and $R-1$ hidden layer values at $r_u$. The layer-zero value
$\widetilde{\mathbf 1}_S(r_u)$ is public. Round~2 is one $v_m$-round degree-3
sum-check with one hidden claim on $\widetilde m$. The chain is $R+1$
reductions of one shape, (14$'$) and then (13$'$) for $\ell=R,\ldots,1$: an
$(n+n_k)$-round sum-check with degree-5 messages followed by four hidden
values, namely the passed-down layer value and the evaluations of $\Theta$,
$\mathrm{OneD}$, and $m$. The merge counts are $J_R=1$, $J_{R-1}=3$, and
$J_\ell=2$ otherwise. The base check and the terminal bit send nothing. The
accumulator closes its classes with the claim counts of (b), each by one
aggregation sum-check with degree-2 messages, one pinned value, the finisher
selected by the public size policy, and one link argument.

\emph{(d) Zero knowledge.} \Cref{prop:zk-transport} holds with the following
simulator $\mathcal S$, which never touches the witness.
\emph{Step (i).} $\mathcal S$ outputs one blinded commitment to the zero table
for $C_m$ and copies the blinded registration record. The hybrid is over one
commitment instead of $R+2$.
\emph{Step (ii).} Every round polynomial of (5$'$), (10), (11), (12), (14$'$),
and the $R$ reductions (13$'$) is a committed grid row, and every value
called hidden in (c) is a committed slot. $\mathcal S$ commits to uniform
rows of these widths and to slot values of its own choosing. The merged
targets $\sum_j\eta_\ell^{\,j}y_j$, the closing identities, and the
layer-zero equalities are rows of the verifier-check R1CS over these slots,
not cleartext checks.
\emph{Step (iii).} As in \Cref{prop:zk-transport}, $\mathcal S$ samples a
random satisfying relaxed pair whose claim slots carry its running values,
folds it with a second independent random satisfying pair
(\Cref{lem:fold-hiding}), runs the grid-Spartan finisher honestly on the
result, and runs each per-class finisher on the combined commitment with its
own committed value.
\emph{Step (iv).} The public values are the claimed bit $b$, which is the
claim on layer $R$, the zero targets of (12) and (14$'$), and the public
indicators at transcript points: $\widetilde{\mathbf 1}_S(r_v)$ and
$\widetilde Z_0(r_v)$ in (5$'$), $\widetilde{\mathbf 1}_S(r_u)$ as the
layer-zero claim of (10), and $\widetilde{\mathbf 1}_S(r^{(1)})$ in the base
row. $\mathcal S$ computes each of them from the statement and
$\mathcal L(G)$. No evaluation of a layer above layer zero, of $m$, or of a
registered table is sent in the clear. The hybrids of \Cref{prop:zk-transport} then compare
transcripts of the shape in (c), and \Cref{thm:ai} and
\Cref{lem:query-leakage} hold for this mode.

\emph{(e) Transport.} \Cref{prop:zk-knowledge-soundness} applies with the
clear argument taken to be the argument of this mode, with Round~1 checked
through (5$'$); this is the argument that parts (a) and (b) analyze. For each
of the $R+1$ reductions the verifier-check R1CS contains the round and
chaining rows started from the merged target, the closing identity with
$\sigma$ composed from the hidden $\Theta$ and $\mathrm{OneD}$ slots, and one
row $y=\widetilde{\mathbf 1}_S(p)$ for each hidden layer-zero claim.
\end{proposition}

\begin{proof}
\emph{(a)} The registration digest and $C_m$ are absorbed before the first
per-query challenge, and the layers are functions of the tables they bind and
of $S$. The layers are therefore fixed before every challenge although they
are never committed. The mode adds no post-challenge commitment, so the
doomed-state predicate of \Cref{lem:rbr-soundness} is well defined at every
prefix. Violations of A--F and of the booleanity identity (12) are handled as
in \Cref{lem:rbr-soundness}.

For $1\le\ell\le R$ and $v\in\{0,1\}^n$ write
$\mu_\ell(v)=\sum_km(\ell-1,v,k)-1$,
$\nu_\ell(v)=\sum_kk\,m(\ell-1,v,k)-\mathbf 1_S(v)
 -\sum_uE_{\mathcal G}(u,v)x^{(\ell-1)}(u)$, and
$\iota(v)=D(v)-Z_0(v)-\sum_uE_{\mathcal G}(u,v)$.
Given (12), condition (ii) holds exactly when every $\mu_\ell$ and $\nu_\ell$
vanishes. If one of these $2R+1$ functions is nonzero, its multilinear
extension is nonzero at $r_v$ except with the probability of the first row.
With the $R\cdot K$ openings the verifier then sees a row sum different from
one or runs (10) on a false claim, as in \Cref{lem:rbr-soundness}. With
(5$'$), consider
\[
L=\sum_{\ell}\vartheta_\ell\widetilde \mu_\ell(r_v)
  +\sum_{\ell}\alpha_\ell\widetilde \nu_\ell(r_v)
  +\alpha_0\widetilde\iota(r_v).
\]
Its coefficients are fixed before $(\vartheta,\alpha)$ is drawn, so $L\ne0$
except with probability at most $(2R+1)/|\mathbb F|$
(\Cref{lem:batching}). Subtracting (10) from (5$'$) leaves exactly $L=0$,
whatever value $\Lambda$ the prover sent. Hence, if $L\ne0$, the claim of
(5$'$) or the claim of (10) is false, and \Cref{lem:sumcheck-soundness} gives
the two sum-check rows. The final claim of (5$'$) is settled by one opening
of $\widetilde m$ and a weight the verifier computes. The final claim of (10)
is $c_E\cdot(\alpha_0+\sum_\ell\alpha_\ell y_\ell)$, where the Shout link
(11) binds $c_E$ and the $y_\ell$ are the prover's values for
$\widetilde x^{(\ell-1)}(r_u)$. If they are all true, the analysis of
\Cref{lem:rbr-soundness} applies. If one is false, it is a false initial
claim of the chain.

Condition (iv) is the initial claim $(v_t,b)$ on layer $R$, and condition (v)
is the hypothesis of the certificate. Every initial claim is fixed before the
merge challenge of its layer. Conditioned on correct openings,
\Cref{lem:layer-chain}(b) therefore bounds acceptance by
$\epsilon_{\mathrm{chain}}$ whenever a value $y_\ell$ is false,
$x^{(R)}(v_t)\ne b$, or $x^{(R)}\ne x^{(R-1)}$. With $J_R=1$, $J_{R-1}=3$,
and $J_\ell=2$ otherwise, $\sum_\ell(J_\ell-1)\le R$, which gives the
$\rho_{\mathrm{fix}}$ row and the last four rows. The union bound over all rows is
$\epsilon^{\mathrm v}_{\mathrm{sc}}$. The layers need no booleanity check: by
\Cref{lem:round-semantics}, a valid registration and conditions (i)--(iii)
make every layer the indicator of an active set.

\emph{(b)} The accumulator of this mode holds $C_m$, $C_D$, $C_\Theta$,
$C_{\mathrm{OneD}}$, and the $2d$ chunk commitments, each opened at one point
or more, in classes that already occur with committed layers.
\Cref{lem:staged-extraction} applies with the stated counts and recovers $m$
and the registration tables that a query opens. The full registration witness
$\mathcal G$, including $s$, is recovered as in \Cref{thm:ks}. Conditioned on extraction and evaluation binding, (a)
forces checks A--F and conditions (ii), (iv), (v) for the layers computed from
the recovered tables, and (i) and (iii) hold by construction.
\Cref{lem:graph-binding} identifies the registration tables across clauses as
before, because every reduction takes its metadata factors from $C_\Theta$
and $C_{\mathrm{OneD}}$. The proof of \Cref{cor:fs} uses only that each
message is absorbed before the challenge that tests it: $C_m$ before $r_v$,
the claims of layer $\ell$ before $\eta_\ell$, and the closing values of a
reduction before the next merge challenge. Under the transport each of them
is a committed row or slot absorbed where it is sent. In the proof of \Cref{thm:snc},
parts (a) and (b) take the place of \Cref{lem:encoding-correctness}.

\emph{(c)} Each item is fixed by public parameters: the number of reductions
by $R$, their length by $n+n_k$, their degree by the factored selector, and
the claim counts by $R$ and $d$. The padded count alphabet fixes $n_k$ for
every graph, as in \Cref{rem:delta-distinguisher}. Under the transport each
round polynomial is a fixed-width grid row and each hidden value a slot, so
the R1CS shape, the fold, and the finishers are functions of
$(n,n_\ell,n_k,\tau,d,\{b_i\},R)$ and of the mode recorded in
$\mathcal L(G)$.

\emph{(d)} Steps (i)--(iii) in the proof of \Cref{prop:zk-transport} use only
that every witness-dependent value is a blinded commitment, a committed grid
row or slot, or a value closed by a zero-knowledge finisher. By (c) this
holds here. Step (iv) needs the remaining values to be public, and the list
in (d) is exhaustive: the chain takes its top claim from the statement, its
merge weights from challenges, and its layer-zero right-hand sides from $S$.
\Cref{thm:ai} and \Cref{lem:query-leakage} use \Cref{prop:zk-transport} and
\Cref{lem:transcript-shape} as black boxes, and both graphs of the game run
the same mode because it is part of $\mathcal L(G)$.

\emph{(e)} The listed rows are the verifier of the virtual-layer mode written
over the committed grid. A satisfying assignment of the real instance, with
its endpoint slots bound by the finishers and link arguments as in
\Cref{prop:zk-knowledge-soundness}, therefore determines an accepting
transcript of that verifier, and the proof of
\Cref{prop:zk-knowledge-soundness} continues with part (b) in place of
\Cref{thm:ks,cor:fs}.
\end{proof}

\paragraph{Concrete soundness in the virtual-layer mode.}
At the bounds of the paragraph ``Concrete soundness at BN254'' ($n=32$, $R\le255$, $n_\ell=n_k=8$, $\tau=40$,
$d=8$, $b_{\max}=4$, $v_m=48$) the per-query numerator of
\Cref{prop:virtual-layer}(a) is $61{,}086$. It is dominated by the layer
reductions, $5R(n+n_k)=51{,}000$, and by $Rn=8{,}160$. The committed-layer
table of \Cref{lem:rbr-soundness} gives $9{,}720$. With the registration
numerator of $1{,}296$ the total stays below $2^{16}$, so
$\epsilon^{\mathrm v}_{\mathrm{sc}}<2^{-237}$ per clause, less than three bits
below the committed-layer mode. A union bound over $|A|+2\le2^{6}$ clauses
gives $2^{-231}$, and the random-oracle loss at $Q_{\mathrm{ro}}=2^{64}$ keeps
false acceptance below $2^{-167}$. At the parameters of the $n=14$ row of
\Cref{tab:scaling} ($n=14$, $R=5$, $n_\ell=3$, $n_k=2$, $\tau=16$, $d=4$) the
per-query numerator is $822$, against $476$ from the table of
\Cref{lem:rbr-soundness}.

\section{Graph Integrity: Compilation, Commitment, and Audit}
\label{app:graph-integrity}

A \tool proof certifies that a disclosure decision is consistent with
the registered graph. It does not, by itself, establish that the
registered graph is the provider's real workflow. A provider could
register a graph in which some attribute is falsely required and then
prove, truthfully, that the attribute is necessary in that graph. This
appendix describes the four layers of evidence that narrow the gap, names
the party that each layer relies on, reports the audit
campaigns behind the third layer, and states what the layers leave
uncovered. L2 and L3, and the proofs of L4, are usable by a third party who
never sees \(G\). L1 and the completeness of the L4 profile rest on the
registrar, who does.

\paragraph{L1: compilation from signed schemas.}
\(G\) is produced by a public deterministic compiler from the declared
tool schemas. Schema owners sign the schemas of their tools, and the
provider submits the signed schemas to a \emph{registrar}, a party
independent of the provider. The signed schemas are not published, and the
registration record contains no signature. The registrar makes the
comparison between the compiler's output and the registered graph: it
verifies the signatures, recompiles \(G\) from the schemas, recomputes the
registration commitments, and accepts the registration only if they equal
the ones the provider submitted. It then signs the digest of the accepted
registration, and the log entry of L2 carries this signature. A client
holds the registrar's public key as a trust anchor and verifies the
signature before it pins a digest. Under a signature scheme that is
existentially unforgeable under chosen-message attack, a logged record that
the registrar did not accept is then not taken for an accepted one. The signature is computed from the public
digest and the registrar's key, so it depends on \(G\) only through the
public record. The
commitments are a deterministic function of \(G\) and of the provider's
commitment randomness, which the provider reveals to the registrar when the
record is blinded. The registrar therefore sees the schemas, their signers,
and \(G\), and can open the record. Clients trust it to make the comparison
honestly. The provider trusts it to keep what it sees
confidential: the privacy statements of \Cref{sec:threat-formalisation} are
about clients, not about the registrar. Of the other layers, only the completeness of the L4 profile needs
access to \(G\). A party without the schemas
cannot run the comparison, and doing it without seeing \(G\) would need a
zero-knowledge proof of correct compilation, which we leave to future work.
Given the comparison, the compiler's locality
turns it into exclusion: no edge incident to an independently
signed tool can be added or removed without forging that owner's
signature (\Cref{lem:schema-exclusion}). The argument covers exactly
the tools that have independent signers, which is why the remaining
layers exist. When hub splitting is enabled (\Cref{lem:hub-split}), the
exclusion argument applies to the compiled graph before the split, and the
registrar compares the record with the split of the graph it recompiled,
since the splitting rule is public and deterministic.

\paragraph{L2: commitment and an append-only log.}
Registration and query binding (\Cref{lem:graph-binding}) tie every
accepted proof to one registered tuple. Publishing registrations in an
append-only transparency
log~\cite{laurie2013certificate,melara2015coniks} extends that
guarantee from one client to the whole deployment. A provider can
adopt a new structure only by appending an entry that every client sees
at the same position, so it can neither show different structures to
different clients nor retract a structure after it has been audited
(\Cref{lem:add-only}).
The log is trusted only for append-only consistency, which clients check
through inclusion and consistency proofs. It holds the registration records,
each accepted one with the registrar's signature of L1, and never \(G\)
itself.

\paragraph{L3: third-party canary audits.}
An auditor holds a set of known-good behavioral queries, the canaries, taken from the requests and outcomes of executions that the auditor trusts,
and replays them as \tool proofs against the registration record.
Carried over the blinded transport of \Cref{subsec:zk-blindfold}, the
audit teaches the auditor nothing about \(G\) beyond the answer bits
the canaries already carry (\Cref{lem:query-leakage}), and it is
non-adaptive by construction, because the record is logged before the
canary set is drawn. Detection is a property of the audit rather than
of the proof system, so the numbers below do not depend on the proving
configuration.
The auditor is trusted to choose and report its canaries honestly. An audit
is behavioral evidence about authenticity. It differs in kind from the
well-formedness proof \(\pi_{\mathrm{wf}}\), which is cryptographic but shows
only that the committed tables form one consistent typed graph.

We ran two campaigns on the TMDB workflow graph (\(122\) vertices,
\(183\) edges, \(57\) tools). The first targets the necessity direction
with \emph{positive} canaries, queries the honest graph satisfies, and
covers three corruption families: padding every attackable interface,
stealthy padding along a minimum vertex cut, and route deletion, at
budgets from one corrupted terminal to all of them (\(3\) families
\(\times\) \(6\) budgets \(\times\) \(9\) canary sizes \(\times\) \(20\)
trials, \(3{,}240\) in all). The full \(93\)-canary suite detects all
three families at every budget, \(20/20\) trials in each of the \(18\)
cells, and whenever the corrupted terminal is covered by a canary,
detection is \(100\%\). Smaller audits trace the operating
characteristic. At one corrupted terminal, \(32\) canaries catch the
stealthy cut padding in \(20/20\) trials and route deletion in
\(17/20\), while \(16\) canaries catch them in \(12/20\) and \(3/20\).
A full audit costs \(12.8\)\,s of proving and \(5.8\)\,s of
verification on one core, \(138\) and \(62\)\,ms per canary, so
auditing every release is affordable.

The second campaign targets the sufficiency direction, which positive
canaries cannot see. Flipping a tool from all-inputs to any-input never
removes a route, so every positive canary still passes. We therefore
built \emph{negative} canaries, queries the honest graph does not
satisfy, and ran \(960\) trials (\(6\) flip budgets \(\times\) \(8\)
canary sizes \(\times\) \(20\) trials). At the full \(55\)-canary
budget, detection is \(70\%\) at one flipped tool, \(95\%\) at two, and
\(100\%\) at four or more. It drops to zero at every flip count once
the budget falls to eight canaries or fewer, so a negative audit needs
its full suite. Two signals do not degrade with budget. All \(327\)
forgery attempts against the committed graph were rejected, and the
corrupted registration's digest differs from the audited one in all
\(960\) trials, so a client that pins the logged digest detects the
substitution whatever the canaries return.

We also measured interface padding, the change that falls outside
\Cref{lem:extension-monotone}, in its simplest form: giving an existing tool
one new required source attribute. TMDB admits \(626\) such single-input
paddings. For \(354\) of them every benchmark decision is unchanged, because
another route survives. The other \(272\) change at least one of the \(93\)
decisions (\(2.9\) on average and at most \(14\)); the full \(93\)-canary
suite replays every benchmark request and therefore detects each of them, and
so do \(64\) canaries selected by our coverage rule, which covers as many
terminals as possible, while \(32\) such canaries detect \(84.6\%\) on
average over \(20\) seeds. The audit has three limits.
First, coverage depends on how canaries are chosen: under uniform sampling a
padding that flips \(f\) of the \(c\) canaries is detected by a sample of
\(s\) of them with probability \(1-\binom{c-f}{s}/\binom{c}{s}\), which gives
\(85.4\%\) on average at \(s=64\). Second, an audit detects a padding only
when it changes a canary decision. A padding that changes none passes the
audit; if it changes what is certifiable for a request outside the canary
set, a complete profile of the affected terminal, where one is published,
exposes it in the sense of L4. Third, canaries must be independent of the
requests they protect. On UltraTool, where \(32{,}811\) of \(89{,}314\)
single-input paddings change at least one of the \(160\) held-out decisions,
a canary pool disjoint from the held-out requests detects \(97.8\%\) of them
and misses \(713\).

\paragraph{L4: a published necessity profile.}
The provider can publish, for each terminal \(t\) that it profiles, every
irreducible sufficient attribute set of \(t\), each with proofs of its
sufficiency and of every attribute's necessity. On TMDB this takes \(448\)
proved statements for the \(39\) terminals, against \(140\) for one set per
terminal, and \(33\)\,s of proving once per registration.

These proofs show that each published set is sufficient and irreducible on
the registered graph. They do not show that the published family is complete,
because no proof excludes an irreducible set that the provider left out.
Completeness therefore rests on an assumption. The registrar of L1 already
holds \(G\), since it recompiles \(G\) from the signed schemas. It also
enumerates the irreducible sufficient sets of every profiled terminal from
\(G\) and signs the digest of the resulting profile together with the
registration digest; this signature is its completeness attestation. The
signed profile digest is logged with the registration, so anyone can check
the published profile against it. We
assume that the registrar does this honestly. The assumption adds a duty to a
party that L1 already relies on, not a new party, and no access beyond what
L1 requires. The enumeration is a deterministic function of \(G\) that a
second party given the schemas can repeat. A registrar that colludes with the
provider defeats L1 as well.

Under this assumption every certifiable request \((B,A,t)\) on a profiled
terminal is covered by a published set \(M\) with
\(A\subseteq M\subseteq B\cup A\) (\Cref{lem:profile-completeness}). For a
request over a terminal set \(T\) the covering is per terminal: every
\(t\in T\) has a published \(M_t\subseteq B\cup A\), and
\(A\subseteq\bigcup_{t\in T}M_t\). Padding then exposes itself. An attribute
made falsely necessary for a goal has to appear in a published, certified
minimal set of that terminal, which turns covert per-request over-collection
into an overt, uniform data requirement that anyone can read off the profile.
On TMDB the complete profile exposes every single-edge padding that changes
what is certifiable, in the sense that the family of the affected terminal
differs from that of the unpadded graph (\(2{,}137\) terminal-padding pairs);
one set per terminal misses \(71.6\%\) of them. Without the assumption the
claim is narrower: every published set is certified sufficient and
irreducible, nothing is claimed about alternatives that are not published,
and a padded requirement is visible only if the provider publishes a set
that contains it.

The profile has two costs. First, the number of irreducible sets of a
terminal is not bounded by a polynomial in general, and we enumerate them by
exhaustive search over the attributes that can reach the terminal, which is
exponential in their number. On the evaluated graphs a profiled terminal has
at most \(5\) such sets on TMDB and \(3\) on UltraTool. A terminal whose
family is too large to enumerate or publish is left out and listed as
unprofiled, and the online proof and the canary audits of L3 remain
for it. Second, the complete family of \(t\) is the source-to-terminal
reachability function of \(t\): it states, for every set of source
attributes, whether that set reaches \(t\). It names no tool, derived
argument, or route, but it publishes at once what a client could otherwise
learn only one query at a time. A provider that publishes the necessity
profile accepts this disclosure. The profile then counts as part of the
public leakage profile (\Cref{def:leakage-profile}), and the privacy
statements of \Cref{sec:threat-formalisation} hold relative to it.

\begin{lemma}[Coverage by the complete family]
\label[lemma]{lem:profile-completeness}
Fix the registered graph \(G\), the round budget \(R\), and a terminal \(t\),
and let \(\mathcal M_t\) be the family of all inclusion-minimal
\(S\subseteq V_{\mathrm{src}}\) with \(\mathsf{Reach}^{(R)}_G(S,t)=1\).
\begin{enumerate}[label=\textnormal{(\roman*)},leftmargin=*]
  \item For \(S\subseteq V_{\mathrm{src}}\),
        \(\mathsf{Reach}^{(R)}_G(S,t)=1\) if and only if \(S\) contains a
        member of \(\mathcal M_t\).
  \item If \(\mathsf{SetNec}^{(R)}_G(B,A,t)=1\), then there is
        \(M\in\mathcal M_t\) with \(A\subseteq M\subseteq B\cup A\).
  \item If set necessity holds for \((B,A,T)\) with a terminal set \(T\),
        then every \(t\in T\) has some \(M_t\in\mathcal M_t\) with
        \(M_t\subseteq B\cup A\), and \(A\subseteq\bigcup_{t\in T}M_t\) for
        every such choice.
\end{enumerate}
\end{lemma}

\begin{proof}
\(\mathsf{Reach}^{(R)}_G(\cdot,t)\) is monotone in the seed set.
(i) A set that contains a sufficient set is sufficient, and a finite
sufficient set contains an inclusion-minimal sufficient subset.
(ii) Sufficiency gives \(\mathsf{Reach}^{(R)}_G(B\cup A,t)=1\), so by (i)
\(B\cup A\) contains some \(M\in\mathcal M_t\). If some \(a\in A\) were not in
\(M\), then \(M\subseteq(B\cup A)\setminus\{a\}\), and monotonicity would give
\(\mathsf{Reach}^{(R)}_G((B\cup A)\setminus\{a\},t)=1\), contradicting the
necessity of \(a\). Hence \(A\subseteq M\).
(iii) \(B\cup A\) reaches every \(t\in T\), so by (i) it contains some
\(M_t\in\mathcal M_t\). Fix \(a\in A\). By the necessity of \(a\), some
\(t\in T\) is not reached from \((B\cup A)\setminus\{a\}\), so every
sufficient subset of \(B\cup A\) for that \(t\) contains \(a\); in particular
\(a\in M_t\).
\end{proof}

\paragraph{The profile and the online proof.}
Under the completeness assumption, a client can evaluate
\(\mathsf{SetNec}^{(R)}_G(B,A,t)\) on a profiled terminal from the profile,
by testing which of \(B\), \(B\cup A\) and \((B\cup A)\setminus\{a\}\),
\(a\in A\), contain a published set (\Cref{lem:profile-completeness}(i)); the
result agrees with what an accepted online proof certifies. By monotonicity,
the profile's proofs show that a set containing a published set reaches \(t\)
and that a proper subset of a published set does not. For every other set,
non-reachability is exactly what completeness asserts, and the \(|A|+1\)
non-reachability clauses of a request are in general about such sets. The
online proof establishes them for the request at hand, for every \(G\) and
against an agent that holds \(G\) and its commitment randomness
(\Cref{def:snc,thm:snc}), and so without the completeness assumption. Nor
does it need trust in the registrar beyond graph authenticity, since a client
verifies \(\pi_{\mathrm{wf}}\) itself (\Cref{lem:graph-binding}). The
comparison of L1 is one recompilation and the enumeration an
exhaustive, worst-case exponential search; a client that verifies the online
proof need not decide whether the second was done correctly. An accepted
online proof can also refute the registrar's completeness attestation:
except with the soundness error of \Cref{thm:snc}, a request with an
accepted online proof on a profiled terminal is covered by a
published set, or else \(B\cup A\) contains no published set of \(t\), and
then the proof, the profile and its signed digest show to anyone that the
profile is incomplete. The profile is optional and has the two costs above;
for a terminal without one, the online proof is a client's only evidence of
necessity.

\paragraph{What the layers leave uncovered.}
A provider that authors all of its own schemas, is never behaviorally
audited, and whose published profile no one reads can still pad. The signers are not published, so a client cannot tell such a provider from one whose tools are independently signed: the registrar's signature attests the comparison of L1, not the number of independent signers.
Against such a provider the guarantee reduces to what \tool proves on
its own, necessity relative to the committed structure. Even then the
padded requirement is static, identical for every user, permanently
bound to a public commitment, and printed in the certified profile when the terminal is profiled and the profile is complete, so
it is an overt policy rather than covert over-collection. Whether a
stated requirement is objectively unnecessary is a schema-governance
question, not a cryptographic one.

\section{Complexity Analysis}
\label{app:complexity}

Let $K$ be the padded count alphabet and let $d=\lceil n/4\rceil$.  Sparse
commitment to each edge chunk takes $T$ generator additions, so registration
uses $O(dT+NK)$ field/group work, including the A--F sum-checks. This cost is
paid when the graph is registered and is amortized across subsequent queries
until the graph changes. The public transcript reveals $T$, $\tau$, the chunk
widths, $K$, and $V_0$ unless the deployment pads them further.

Per query, constructing the virtual restriction and the Shout factors costs
$O(dT)$ field operations.  Batching the $R$ activation layers and proving the
one-hot and fused identities costs $O(RKN)$ field operations.  A sum-check
whose table has $M$ entries costs $O(M)$ total over all rounds. The
implementation keeps every factor at its own table size instead of
replicating it over the variables of a larger cube.  Thus the arithmetic work of the online argument is
\[
O(dT+RKN),
\tag{15}
\]
quasi-linear in $N$ for sparse $T=O(N)$ and fixed $R,K$: the chunk count
$d=\lceil n/4\rceil$ contributes the only super-linear factor and is at
most $8$ for every deployment size considered here. Neither $R$ nor $K$ is fixed by the size of the graph: $R$ follows its activation depth and $K$ its largest in-degree.  The opening
pipeline adds the group work of one recursive Dory proof at the largest
common layout, $O(\sqrt{RKN})$ group operations and pairings.  Its proof
contains logarithmically many group elements plus compressed sum-check
messages. It has no $O(\sqrt N)$ row-commitment component on the wire.
The verifier performs $O(d\tau+Rn+RK)$ field operations for the sum-check
rounds and claim checks, $O((|S|+|V_0|)\,n)$ for the public seed and
clamp indicators, and logarithmically many pairings for the single
opening. Measured verification is tens of milliseconds through $n{=}18$.
Beyond that the seed term dominates, because the synthetic benchmark seeds
its whole first layer, which is also its clamp set ($|S|=|V_0|=N/4$),
reaching $4.5$\,s at $n{=}24$ (\Cref{tab:scaling-full}). In a deployment the
seed set is the disclosed attribute set of the clause.  Peak memory tracks the arithmetic bound
$O(dT+RKN)$, not $O(N)$: the edge one-hots, witness tables, and prover-side commitment and opening buffers are all material at scale, so \Cref{sec:eval-zk}
reports peak RSS alongside asymptotic cost.

\section{Full Measurement Tables}
\label{app:full-tables}

The per-mode clear-core measurements underlying the evaluation: every
public- and private-graph cell for \tool including setup and
registration (\Cref{tab:scaling-full}), the one-time costs from the
sparsity ablation (\Cref{tab:sparsity-onetime}), and the original unbound
Halo2/IPA variant, kept as a diagnostic only (\Cref{tab:halo2}). The headline comparison
uses the statement-matched Halo2 construction described next and reported in
\Cref{tab:halo2-matched}.

\paragraph{Experimental method.}
All measurements in the tables of this appendix use release builds with link-time optimization on a MacBook
Pro with an Apple M3 Max and $96$\,GB of memory. Each run uses one worker
thread with no other parallelism. User time remains within $2\%$ of wall
time, confirming that the measurements represent approximately one core of
computation. Online proving excludes reusable setup and graph registration.

\paragraph{Benchmark workload.}
Unless a table states otherwise, each graph has $N=2^n$ vertices divided
evenly among $L=4$ layers. Every non-source vertex selects three distinct
predecessors from the preceding layer, giving
\[
T=(L-1)(N/L)\cdot 3.
\]
The first layer forms the public clamp set. Activation counts use a four-value
alphabet and the round budget is four. The measured positive clause stops at
the round that activates the target, so its committed trace holds three
activation layers. A clause that carries the fixpoint certificate runs the
full budget and one repeated layer. The
public-graph configuration uses the implementation's public-metadata prover. The
private-graph configuration commits to the edge and type data during graph
registration and supplies them as witness inputs for each query. It constructs
neither a dense adjacency commitment nor a new restriction commitment for
each query.

\paragraph{Statement-matched Halo2 construction.}
The original private-graph baseline in \Cref{tab:halo2} places the graph in
per-proof witness columns, so each proof quantifies existentially over a graph.
The headline comparison strengthens it to match \tool's registered-graph
statement. The activation lookup moves from keygen-time fixed columns, whose
deterministic commitments reveal the trace and make the proving key
per-witness, to advice keyed by fixed row labels. The private in-degree vector
and edge sources enter an in-circuit Poseidon~\cite{grassi2021poseidon} sponge. Its output is constrained
to the public registered-graph digest, and later activation rounds are
copy-constrained to the first. The sponge uses
$\lceil(T+N+1)/8\rceil$ permutations of $41$ rows each. At the evaluated
density, this exceeds the reachability circuit itself and recurs in every
proof. \tool instead pays graph commitment and validation once, then uses the
Shout link over the $T$ live edges for each query.

Two alternative baseline designs retain this asymmetry. Pinning the graph in
the verifying key removes the per-proof hash, but makes key generation
per-graph and reveals enough deterministic commitment material to test a
guessed graph. KZG~\cite{kate2010constant} or a lookup-based hash can improve constants, but graph
binding still contributes $\Theta(T+N)$ rows to each proof. A certificate
encoding could remove the activation-round factor and reduce the circuit by
about $30\%$, roughly one $k$ step. The hash rows and memory limit remain.

\begin{table*}[t]
\centering
\caption{Asymptotic cost of one reachability clause. A set-necessity proof
batches $|A|+2$ clauses into one opening. $N=2^n$ is the padded vertex
count, $T$ the live edge slots, $M_{\mathrm{circ}}=2^k$ Halo2's padded
row capacity, $d=\lceil n/4\rceil$, $\tau=\lceil\log_2T\rceil$, $R$
the round budget, $K$ the count alphabet, and $Q=|S|+|V_0|$.}
\label{tab:asymptotics}
\footnotesize
\setlength{\tabcolsep}{3pt}
\begin{tabular*}{\textwidth}{@{\extracolsep{\fill}}lll@{}}
\toprule
Resource & \tool & Halo2/IPA \\
\midrule
Online prover & $O(dT+RKN)$ & $O(M_{\mathrm{circ}}\log M_{\mathrm{circ}})$ \\
Verifier & $O(d\tau+Rn+RK+Qn)$ field, $O(\log(RKN))$ pairings
         & $O(M_{\mathrm{circ}})$ group work \\
Proof & $O(d\tau+Rn+RK)$ field, $O(\log(RKN))$ group
      & $O(\log M_{\mathrm{circ}})$ \\
Peak memory & $O(dT+RKN)$ & $O(M_{\mathrm{circ}})$ \\
\bottomrule
\end{tabular*}
\end{table*}

\begin{table*}[t]
\centering
\footnotesize
\caption{Per-mode scaling measurements of the clear core ($L{=}4$, fan-in $3$) on one M3 Max
thread. Reg.\ is the one-time commitment and $\pi_{\mathrm{wf}}$ cost,
excluded from online proving. $|\pi|$ is proof size and mem is peak
RSS.}
\label{tab:scaling-full}
\setlength{\tabcolsep}{2pt}
\begin{tabular*}{\textwidth}{@{\extracolsep{\fill}}rrr rrrrr c rrrrrr @{}}
\toprule
& & & \multicolumn{5}{c}{Public graph $E$} & & \multicolumn{6}{c}{Private graph $E$} \\
\cmidrule{4-8} \cmidrule{10-15}
$n$ & $N$ & $T$ & setup & prove & verify & $|\pi|$ & mem & & setup & reg. & prove & verify & $|\pi|$ & mem \\
\midrule
$12$ & $4{,}096$       & $9{,}216$        & $0.5$\,s   & $331$\,ms   & $100$\,ms  & $21$\,KB  & $139$\,MB   & & $1.1$\,s   & $1.2$\,s   & $1.22$\,s  & $44$\,ms   & $29$\,KB  & $124$\,MB  \\
$14$ & $16{,}384$      & $36{,}864$       & $0.9$\,s   & $2.7$\,s    & $46$\,ms   & $29$\,KB  & $541$\,MB   & & $3.1$\,s   & $2.9$\,s   & $3.02$\,s  & $49$\,ms   & $33$\,KB  & $784$\,MB  \\
$16$ & $65{,}536$      & $147{,}456$      & $1.8$\,s   & $6.9$\,s    & $54$\,ms   & $32$\,KB  & $2.0$\,GB   & & $4.5$\,s   & $6.7$\,s   & $6.95$\,s  & $56$\,ms   & $36$\,KB  & $1.5$\,GB  \\
$18$ & $262{,}144$     & $589{,}824$      & $3.7$\,s   & $20.4$\,s   & $76$\,ms   & $34$\,KB  & $7.1$\,GB   & & $12.2$\,s  & $20.0$\,s  & $24.0$\,s  & $74$\,ms   & $41$\,KB  & $11.4$\,GB \\
$20$ & $1{,}048{,}576$  & $2{,}359{,}296$ & $7.4$\,s   & $66.8$\,s   & $150$\,ms  & $37$\,KB  & $28.0$\,GB  & & $18.0$\,s  & $58.1$\,s  & $66.1$\,s  & $125$\,ms  & $44$\,KB  & $20.8$\,GB \\
$22$ & $4{,}194{,}304$  & $9{,}437{,}184$ & $14.8$\,s  & $247$\,s    & $480$\,ms  & $39$\,KB  & $70.6$\,GB  & & $49.2$\,s  & $232$\,s   & $327$\,s   & $358$\,ms  & $49$\,KB  & $77.0$\,GB \\
$24$ & $16{,}777{,}216$ & $37{,}748{,}736$ & $29.7$\,s & $1{,}527$\,s & $6.3$\,s & $42$\,KB & $77.8$\,GB & & $29.8$\,s & $952$\,s & $1{,}332$\,s & $4.5$\,s & $53$\,KB & $81.6$\,GB \\
\bottomrule
\end{tabular*}
\end{table*}

\begin{table}[t]
\centering
\caption{One-time costs for the fixed-$N$ sparsity ablation.
\tool includes parameter generation and graph registration. Halo2 includes
cached IPA generators and circuit key generation. These costs are excluded
from the online proving times in \Cref{tab:sparsity}.}
\label{tab:sparsity-onetime}
\footnotesize
\setlength{\tabcolsep}{7pt}
\begin{tabular}{rrrr}
\toprule
fan-in & $T$ & \tool & Halo2 \\
\midrule
$1$  & $3.1$K & $0.7$\,s & $167$\,s \\
$2$  & $6.1$K & $1.2$\,s & $41$\,s \\
$3$  & $9.2$K & $2.1$\,s & $86$\,s \\
$4$  & $12$K  & $2.3$\,s & $86$\,s \\
$8$  & $25$K  & $4.0$\,s & $792$\,s \\
$16$ & $49$K  & $4.6$\,s & $389$\,s \\
$32$ & $98$K  & $8.3$\,s & $3{,}511$\,s \\
\bottomrule
\end{tabular}
\end{table}

\begin{table*}[t]
\centering
\caption{Statement-matched Halo2/IPA baseline. Rows $n=12,14$ are measured.
Larger rows are projections from the exact $29N$-row circuit and the
measured $k=18,20$ growth. They ignore swapping and are never quoted
as speedups. The $116$\,GB projection at $n=16$ exceeds the $96$\,GB
machine, and the attempted run exhausted memory before completion.}
\label{tab:halo2-matched}
\footnotesize
\setlength{\tabcolsep}{4pt}
\begin{tabular*}{\textwidth}{@{\extracolsep{\fill}}r r rrrr l @{}}
\toprule
$n$ & Circuit $k$ & Online prove & Verify & Proof (KB) & Peak mem (GB) & Status \\
\midrule
$12$ & $18$ & $111.2$\,s & $1.45$\,s & $6.0$ & $6.9$ & measured \\
$14$ & $20$ & $467$\,s & $5.23$\,s & $6.1$ & $28$ & measured \\
$16$ & $22$ & $33$\,min & $19$\,s & $6.2$ & $116$ & projected (OOM) \\
$18$ & $24$ & $2.3$\,h & $68$\,s & $6.4$ & $476$ & projected \\
$20$ & $26$ & $9.6$\,h & $4.1$\,min & $6.6$ & $2{,}048$ & projected \\
$22$ & $28$ & $40$\,h & $15$\,min & $6.8$ & $8{,}192$ & projected \\
$24$ & $30$ & $170$\,h & $54$\,min & $7.0$ & $33{,}792$ & projected \\
\bottomrule
\end{tabular*}
\end{table*}

\begin{table*}[t]
\centering
\caption{Original unbound Halo2/IPA baseline on the same graphs and hardware,
kept for backend diagnostics only. ``Private graph'' puts $D$ in advice
and enforces $E$ by lookup but does not bind the witness to a
registered digest. In the private-graph columns, setup is key generation together with parameter generation, which \Cref{subsec:performance-results} counts separately.}
\label{tab:halo2}
\footnotesize
\setlength{\tabcolsep}{2pt}
\begin{tabular*}{\textwidth}{@{\extracolsep{\fill}}rrr rrrrr c rrrrr @{}}
\toprule
& & & \multicolumn{5}{c}{Public graph $E$} & & \multicolumn{5}{c}{Private graph $E$} \\
\cmidrule{4-8} \cmidrule{10-14}
$n$ & $N$ & $T$ & setup & prove & verify & $|\pi|$ & mem & & setup & prove & verify & $|\pi|$ & mem \\
\midrule
$12$ & $4{,}096$      & $9{,}216$      & $2.0$\,s    & $3.0$\,s    & $79$\,ms   & $2.6$\,KB  & $402$\,MB   & & $15.1$\,s   & $3.0$\,s   & $83$\,ms   & $2.6$\,KB  & $412$\,MB  \\
$14$ & $16{,}384$     & $36{,}864$     & $8.0$\,s    & $11.2$\,s   & $237$\,ms  & $2.7$\,KB  & $1.5$\,GB   & & $71.6$\,s   & $14.8$\,s  & $242$\,ms  & $2.8$\,KB  & $1.6$\,GB  \\
$16$ & $65{,}536$     & $147{,}456$    & $33.0$\,s   & $41.9$\,s   & $696$\,ms  & $2.9$\,KB  & $5.2$\,GB   & & $347.5$\,s  & $53.9$\,s  & $955$\,ms  & $2.9$\,KB  & $5.6$\,GB  \\
\bottomrule
\end{tabular*}
\end{table*}

\section{Prompt Templates for Public-Instance Extraction}
\label{app:instance-extraction-prompts}

Before invoking the reachability proof, the client derives two public values
from the user request. They are the disclosed source-argument set
\(B \subseteq V_{\mathrm{src}}\) and the target terminal
\(t \in V_{\mathrm{term}}\). Both tasks select labels from public schemas.
They do not reason over the hidden graph. The TMDB pipeline uses
\texttt{CodeLlama-13b-Instruct-hf} locally through vLLM with greedy,
JSON-constrained decoding. Source-argument extraction reaches \(0.907\)
micro-F1 and \(0.986\) precision. Terminal retrieval reaches \(0.915\) top-1
and \(0.979\) top-5 accuracy on the held-out split. The deployed front end
emits one terminal and reaches \(0.851\) accuracy. UltraTool instead uses a
retrieval and memory stack over the same public label spaces, with no
per-request LLM call. We report normalized prompt templates rather than the
byte-exact runtime strings.

\begin{figure*}[t]
\centering
\small
\setlength{\fboxsep}{0pt}
\fbox{%
\begin{minipage}{0.965\textwidth}
\apppromptheader{Prompt Template for Source-Argument Extraction}

\vspace{0.95em}
\begin{center}
\begin{minipage}{0.96\linewidth}
\apppromptfield{Goal.}{Identify which source arguments are already disclosed in the user prompt and therefore belong to the public set \(B \subseteq V_{\mathrm{src}}\).}

\apppromptfield{Inputs.}{The model receives the user request, a public inventory of source-argument labels with short schema descriptions, a schema-filtered candidate shortlist, and a list of latent or intermediate labels to avoid by default.}

\apppromptfield{Prompt Logic.}{The instruction emphasizes conservative extraction. It selects only labels from the public inventory and prefers prompt-grounded source fields over tool-generated intermediates. Cue-specific controls such as \texttt{selection\_rule}, \texttt{time\_window}, \texttt{season\_number}, and \texttt{episode\_number} are used only when the prompt grounds them. Duplicate labels are removed.}

\apppromptfield{Representative Template.}{}
\begin{center}
\begin{minipage}{0.94\linewidth}
\ttfamily
System: You are a strict schema argument extractor. Return JSON only and prefer trace-root arguments over latent intermediate fields.\\[0.3em]
User: For the user request below, select the trace-root source-argument names that are already provided in the prompt. Use only labels from the public inventory. Prefer \texttt{name} for directly named people or companies and \texttt{title} for directly named movies, TV shows, or collections. Use control arguments only when grounded by the request.\\[0.3em]
Inventory: [public source-argument inventory]\\
Candidate shortlist: [schema-filtered shortlist]\\
Latent labels to avoid: [latent names]\\
User request: [prompt]\\[0.3em]
Output JSON: \{"selected\_argument\_names":[...], "reason":"..."\}
\end{minipage}
\end{center}

\apppromptfield{Postprocessing.}{The returned JSON is filtered conservatively to remove unsupported or clearly latent predictions and to retain only valid source-argument labels from the public inventory. This conservatism is important because over-predicting user-disclosed inputs would directly weaken the downstream privacy guarantee.}
\vspace{0.95em}
\end{minipage}
\end{center}
\end{minipage}%

}
\caption{Normalized prompt template for extracting the disclosed source-argument set \(B\) from the user request.}
\label{fig:appendix-source-argument-prompt}
\end{figure*}

\begin{figure*}[t]
\centering
\small
\setlength{\fboxsep}{0pt}
\vspace{0.2em}
\fbox{%
\begin{minipage}{0.965\textwidth}
\apppromptheader{Prompt Template for Terminal-Node Extraction}

\vspace{0.95em}
\begin{center}
\begin{minipage}{0.96\linewidth}
\apppromptfield{Goal.}{Map the user request to the public terminal node \(t \in V_{\mathrm{term}}\) whose label directly corresponds to the requested final answer type.}

\apppromptfield{Inputs.}{The model receives the user request together with the public terminal-node catalog. Unlike the source-argument stage, this step does not infer hidden dependencies. It only resolves which public goal node the request is asking for.}

\apppromptfield{Prompt Logic.}{The instruction forces the model to choose the terminal node that directly answers the request rather than an intermediate entity used only to reach that answer. It explicitly highlights common ambiguities such as boolean versus single versus multiple outputs, recommendation versus similar-list answers, and selected item versus source list.}

\apppromptfield{Representative Template.}{}
\begin{center}
\begin{minipage}{0.94\linewidth}
\ttfamily
System: You are mapping a user request to one final-answer label from a task-graph schema.\\[0.3em]
User: Choose the label that directly answers the request, not an intermediate entity used only to reach the answer. Pay attention to answer type distinctions such as boolean versus one versus many outputs, recommendation versus similar list, and selected item versus source list.\\[0.3em]
Schema labels: [public terminal-node catalog]\\
User request: [prompt]\\[0.3em]
Output JSON: \{"label":"<exact label from schema>"\}
\end{minipage}
\end{center}

\apppromptfield{Postprocessing.}{The predicted label is accepted only after exact matching against the public terminal catalog. A label outside the catalog yields no instance and no proof. This stage is simpler than the downstream proof problem because it operates entirely over a public answer-type vocabulary rather than the hidden workflow graph.}
\vspace{0.95em}
\end{minipage}
\end{center}
\end{minipage}%
}
\caption{Normalized prompt template for selecting the target terminal node \(t\) from the public terminal catalog.}
\label{fig:appendix-terminal-prompt}
\end{figure*}

Together, these two schema-constrained extractors produce the public tuple \((B,t)\) that seeds the contextual-integrity test in~\Cref{subsec:ci-on-zkp-graph}. The zero-knowledge stage then reasons over whether the requested sensitive source argument \(a\) is necessary relative to that prompt-conditioned public instance.

\paragraph{Extraction Quality on TMDB.}
The source-argument extractor is evaluated on the held-out valid traces used by the end-to-end benchmark. On this split, it attains \(0.745\) exact-match accuracy, \(0.986\) micro-precision, \(0.840\) micro-recall, and \(0.907\) micro-\(F_{1}\). This pattern is deliberate: the extractor is tuned to be conservative, since predicting a source argument that the user did \emph{not} actually disclose would weaken the downstream privacy guarantee more directly than missing an argument that can later be requested and audited.

The terminal-node stage operates over a public answer-type vocabulary rather
than hidden workflow structure. The TMDB catalog contains \(39\) public
terminal labels, drawn from \(35\) argument sinks and \(38\) distinct
canonical-trace endpoints, plus \(81\) producer-conditioned variants. On the
held-out split, retrieval reaches \(0.915\) top-1 and \(0.979\) top-5
accuracy. The deployed single-terminal front end reaches \(0.851\). Most
errors concern answer type, such as selecting an item instead of the list from
which it is chosen, or confusing recommendation and similarity outputs. This
stage is therefore narrower than end-to-end tool planning.

\paragraph{Extraction Quality on UltraTool.}
UltraTool exposes a larger public label space than TMDB and many
of its requests contain multiple user goals. Its front end is
retrieval and memory based rather than LLM based: both stages
select over the public label spaces with an embedding and
trace-memory stack, and neither makes a per-request LLM call. On
the held-out split the source-argument stage attains \(0.851\)
micro-precision, \(0.881\) micro-recall and \(0.688\) exact-match
accuracy. The terminal stage attains \(0.775\) top-1 and
\(0.881\) top-5 accuracy. These numbers attribute the residual
UltraTool error in \Cref{tab:ci-ml-results}: on ground-truth inputs
the decision layer is exact on this corpus (\(F_{1} = 1.000\), zero
errors of either kind), so every residual error is front-end error,
and the oracle ablation of \Cref{subsubsec:eval-decomposition}
places it on the terminal stage.

\paragraph{Why these details matter.}
The extraction stage uses only public label spaces. This is
important for two reasons. First, it keeps the comparison fair:
the same prompt-conditioned source-argument artifact is reused
wherever a method needs the current disclosure state, so
improvements in contextual-integrity prediction are not due to one
method having access to stronger input extraction. Second, it
clarifies the intended proof target. Our goal is not to prove the
correctness of an open-ended planner over private tool
descriptions, but to prove a structural necessity claim relative
to a prompt-conditioned public instance. This separation keeps the
certified predicate stable: improvements to public preprocessing
can improve end-to-end execution quality without changing what the
zero-knowledge proof certifies.

\section{Benchmark Construction and Function Schemas}
\label{app:benchmark-construction}

This appendix summarizes how we instantiate the TMDB and UltraTool
workflow benchmarks used in the evaluation.

\paragraph{Benchmark characterization.}
TMDB is built from the TaskBench~\cite{shen2024taskbench} TMDB
split, a single-domain movie-and-TV-metadata API surface in which
each request maps to a short, mostly linear chain of \(2\)--\(5\)
tool calls with a small, well-curated argument vocabulary. This
makes TMDB the natural setting for manually inspectable
contextual-integrity pairs: each valid/invalid pair differs by a
single privacy-relevant attribute, and the canonical tool path is
short enough to audit by hand. UltraTool~\cite{huang2024planning,wu2024can}, by
contrast, spans \(22\) heterogeneous domains (productivity, code,
finance, scientific computing, etc.) and is dominated by
multi-goal requests whose canonical traces involve branching
workflows and tools that share producer--consumer interfaces but
differ in surface descriptions. The schema is roughly an order of
magnitude larger than TMDB on every axis (see
\Cref{tab:benchmark-stats}), and public-instance extraction is
correspondingly harder because multi-goal prompts often disclose
source arguments for several parallel sub-goals. UltraTool is
therefore the stress test of the two, and the regime in which the
structural difference between LLM-centered selection and
graph-based sufficiency is sharpest.

\paragraph{Building UltraTool's graph from declared schemas.}
UltraTool ships a schema for every tool and ships it consistently:
no tool declares a different property set in a different trace. We
take that schema as the tool's interface, so the graph carries one
node per tool. Argument names are
mapped to a canonical attribute by case normalization and by
stripping role modifiers, so a fact disclosed once is one node
however a particular call spells it. Invalid instances delete a
canonical attribute at every position it occupies.

\paragraph{ToolBench: the crypto-cost corpus.}
A third corpus, \textbf{ToolBench}, serves exclusively as a
cryptographic scaling substrate. We compile \(16{,}464\) real
REST APIs, subsampled uniformly over categories from the
\(47{,}592\) endpoints of the StableToolBench
ToolEnv2404 re-crawl~\cite{guo2024stabletoolbench}, preserving
all \(49\) categories, into the \(52{,}893\)-node workflow
graph used for the prover and verifier scaling measurements.
ToolBench carries no ground-truth necessity labels, so it
appears only in the proving-cost evaluation and not in the ML
evaluation.

\paragraph{Split protocol.}
For TMDB, we reserve $46$ of the $93$ usable contextual-integrity
pairs for deterministic calibration of the public-instance front
end and report all main results on the disjoint $47$-pair held-out
split. On UltraTool we partition the $3{,}031$ pairs once, at seed $17$,
into $2{,}571$ for the front end's refinement memory, $300$ for
development, and a $160$-pair held-out split that is read once,
after the configuration is frozen. The three sets are disjoint and
no held-out request appears verbatim in the memory. The front end
and all baselines are scored on that same held-out split, through
the same corpus and the same extracted attribute set. The TMDB
held-out split is reused under the AMA-style attack of
\Cref{app:ama-attack}, so any difference between benign and
attacked numbers reflects sensitivity to private metadata rather
than a shifted request distribution.

\begin{table}[t]
\centering
\small
\setlength{\tabcolsep}{3.0pt}
\caption{Benchmark statistics. CI pairs are requests with both a valid and a
matched invalid instance. TMDB's terminal count unions $35$ argument
sinks with $38$ canonical-trace endpoints.}
\label{tab:benchmark-stats}
\resizebox{\linewidth}{!}{%
\begin{tabular}{lrrrrr}
\toprule
Benchmark & CI Pairs & Func.\ Sch. & Tool Nodes & Arg.\ Nodes & Terms. \\
\midrule
TMDB      & $93$        & $46$  & $57$        & $65$         & $39$    \\
UltraTool & $3{,}031$   & $252$ & $252$       & $807$        & $314$   \\
\bottomrule
\end{tabular}}
\end{table}

\paragraph{Canonical workflow traces.}
Each benchmark request comes with a benchmark-provided tool sequence, a natural-language step decomposition, and explicit task-dependency links. We use this information as the canonical execution skeleton for the request. Concretely, each row contains a user request, an ordered sequence of tool calls, and task links describing which tool output feeds the next tool in the intended execution. These canonical traces are not used as runtime witnesses for the proposed proof system, but they provide the benchmark reference needed to construct matched valid/invalid contextual-integrity instances.

\paragraph{Function schemas.}
To turn the benchmark into a contextual-integrity benchmark, we make the function interfaces explicit. For each tool call, we attach structured input and output arguments, normalize the argument vocabulary across requests, and preserve producer-consumer bindings between tools through symbolic node references. This produces a schema-level representation in which a predicted tool set can be mapped mechanically to the source arguments it requires. In the current TMDB benchmark, this process yields \(46\) base function schemas. Additional graph-only selection operators are introduced when needed to make producer-consumer structure explicit, which is why the final workflow graph contains more tool nodes than base function schemas.

\paragraph{From traces to workflow graph.}
After schema normalization, we aggregate the benchmark into a workflow graph whose nodes consist of tool nodes and argument nodes, and whose edges encode argument-to-tool requirements and tool-to-argument production. This graph is the public benchmark substrate for the ML evaluation and the private proving substrate for the zero-knowledge part of the paper. In the current TMDB corpus, the final graph contains \(57\) tool nodes and \(65\) argument nodes. The gap between \(46\) base function schemas and \(57\) tool nodes is due to the explicit selection operators added to expose otherwise implicit list-selection behavior in the benchmark traces. The public-instance front end uses \(39\) public terminal labels drawn from the graph's \(35\) argument sinks and the \(38\) distinct canonical-trace endpoints. Producer-conditioned terminal variants are used only for public retrieval.

\paragraph{Valid/invalid disclosure pairs.}
For each usable request, we construct a valid disclosure instance from the prompt-grounded source arguments in the canonical trace and pair it with an invalid instance obtained by removing one required source argument. A removal is retained only if the removed attribute is required by the canonical trace. On UltraTool the removal is also verified on the graph to make the declared terminals unreachable. On TMDB the removal follows the canonical trace and makes the terminal unreachable on \(92\) of the \(93\) pairs; \Cref{subsubsec:eval-decomposition} discusses the exception.
By the benchmark's labels, each pair differs by a privacy-relevant sufficiency decision rather than by arbitrary perturbation. Out of \(95\) benchmark requests, \(93\) admit such matched valid/invalid construction and are therefore included in the contextual-integrity benchmark.

\paragraph{Why a refinement split is needed.}
The public-instance front end predicts the disclosed source-argument set from the prompt using schema-constrained prompting and conservative postprocessing. Although this stage is much lighter than end-to-end planning, it still involves front-end design choices that should not be tuned on the final evaluation requests. We therefore reserve a deterministic refinement split to calibrate this public extractor and report all end-to-end results on a disjoint held-out split. This keeps the benchmark protocol aligned with the paper's intended decomposition: a lightweight prompt-to-instance stage followed by a structurally grounded privacy decision.

\subsection{A Worked Example}
\label{app:worked-example}

We follow one TMDB benchmark request through the five stages that a proof
connects. The request is ``give me the number of movies directed by Sofia
Coppola.'' The goal and the disclosed attributes are the benchmark's labels
for this request, and the proof is the one that our prover produces for that
instance.

\paragraph{1. Graph construction.}
The provider's schemas declare, among others, the tool \textsf{SearchPeople}
with input \texttt{name} and output \texttt{person\_id}, and the tool
\textsf{GetPersonMovieCredit} with input \texttt{person\_id} and output
\texttt{movies}. The compiler turns every declared input into an edge from
the argument to the tool and every declared output into an edge from the tool
to the argument. On TMDB a goal is a public label on an argument node, here
\texttt{movies}; on this corpus the terminal of \Cref{sec:problem-setting} is
that argument node. Over all schemas, together with the selection operators
described above, this gives the TMDB graph of \(122\) vertices and \(183\)
edges, which the provider registers once (\Cref{sec:protocol}).

\paragraph{2. Task-to-terminal mapping.}
The client's front end predicts the goal, accepts it only on an exact match
with a label of the public terminal catalog, and extracts the disclosed
attributes from the prompt. The goal of this request is
\(t=\texttt{movies}\). The user can confirm both before any proof runs.

\paragraph{3. Disclosed attributes.}
The quoted request names the director, so its instance has
\(B=\{\texttt{name}\}\), which already reaches the goal, and no request is
justified. The benchmark pairs it with a variant in which the name is not
given. We follow that variant, where \(B=\emptyset\).

\paragraph{4. The provider's requested set.}
The agent requests \(A=\{\texttt{name}\}\) and proves three clauses on the
registered graph. First, \texttt{movies} is unreachable from \(B\). Second, it
is reachable from \(B\cup A\), along \texttt{name} \(\to\)
\textsf{SearchPeople} \(\to\) \texttt{person\_id} \(\to\)
\textsf{GetPersonMovieCredit} \(\to\) \texttt{movies}, where the goal
activates at round \(4\). Third, it is unreachable
from \(B\cup A\setminus\{\texttt{name}\}\), which here coincides with the
first clause. The route is the prover's witness and is not part of the
statement. Other irreducible sets exist for this goal, for example
\(\{\texttt{title}\}\), and the proof does not rank them
(\Cref{subsubsec:eval-request-sets}).

\paragraph{5. Proof verification.}
The batched proof of the three clauses, produced by the clear core as in
\Cref{tab:e2e-decision-costs}, is \(59{,}963\) bytes, and the verifier
accepts it against the pinned registration digest. Only then does the user
decide whether to disclose the name. If the agent instead requests the padded
set \(\{\texttt{name},\texttt{year}\}\), the clause for \texttt{year} is
false, because \(\{\texttt{name}\}\) alone already reaches the goal. The
honest prover then has no proof to give, and a proof forged for the padded
request by asserting the false clause is rejected by the verifier.

The same stages on an UltraTool request, ``I want to fly to Hangzhou next
Monday \ldots\ and book a ticket,'' give the flight-ticket terminal from the
deployed front end. In the benchmark's variant without the departure date,
\(B=\{\texttt{passenger\_name}\}\), the request is
\(A=\{\texttt{departure\_date}\}\), and the \(65{,}706\)-byte proof
verifies. The padded request
\(\{\texttt{departure\_date},\texttt{amount}\}\) is refused in the same way.

\section{ML Baselines: Implementation Details}
\label{app:ml-baselines}

This appendix gives the full specifications of the three
LLM-centered baselines used in \Cref{subsec:eval-ml}. All three
use the same prompt-conditioned source-argument set $B$ wherever
the current disclosure state is needed (see
\Cref{app:instance-extraction-prompts}). \tool additionally uses
the predicted public terminal $t$ because its decision problem is
reachability to a declared goal. The LLM-centered baselines do not
consume $t$: each predicts a tool sequence, maps that sequence to
a required source-argument set through the public function schemas
(\Cref{app:benchmark-construction}), and declares sufficiency by
subset check. Thus, the request is solvable for a baseline if its
predicted required inputs are a subset of $B$.

\paragraph{Inputs and tuning budget.}
$B$ is produced once, by \tool's extraction stage, and handed to
all four systems, so no method gains over another at that stage.
Every baseline runs at its published configuration for the corpus.
Direct LLM additionally receives an arm re-optimized on the
calibration split, the same split \tool's front end is fixed on
and disjoint from the held-out requests, and
\Cref{tab:ci-ml-results} reports both arms with every margin
quoted against the stronger. No method, ours included, was tuned
on held-out data, which was read once. Two corpus artifacts that
suppressed the baselines were repaired rather than reported.
Scoring a plan against every argument a tool was ever passed
drives all three to $F_1$ $0.000$, so plans are scored against the
required inputs the committed graph itself gates on, which is the
tighter reading. GraphSearch runs at its published search budget
rather than the shell default, which returns empty plans. The one
input \tool does not share is the predicted terminal set, and
\Cref{subsubsec:eval-benign} measures what it is worth.

\paragraph{Models and decoding.}
Every LLM stage in the evaluation, including the TMDB source-argument
extractor and the Direct LLM and GraphSearch baselines, uses
the same local model, \texttt{CodeLlama-13b-Instruct-hf}, served
by vLLM through an OpenAI-compatible endpoint at temperature
\(0\), top-\(p\) \(1.0\), and zero frequency and presence
penalties, so decoding is greedy and every reported number is a
deterministic point estimate. Extraction outputs are
JSON-schema-constrained. Direct LLM is shown the top-\(80\)
retrieved tools with their input schemas, and GraphSearch
retrieves the top-\(32\) tools as its search pool. Each baseline
keeps its published demonstration setting for the corpus, one
in-context demonstration on TMDB (calibration row~\(1\),
\texttt{demo\_row\_ids=[1]}) and none on UltraTool. \tool's
UltraTool front end makes no LLM call at all
(\Cref{app:instance-extraction-prompts}).

\paragraph{Evaluation conventions.}
$\mathrm{PrivOverReq}$ is computed against the ground-truth attribute
set $B^{*}$: for \tool it is $\neg\mathrm{Reach}(B\cup B^{*},T)$, and
for the baselines' subset rule it is the exact analogue
$\mathrm{required}\not\subseteq B\cup B^{*}$. It is a proxy for privacy harm: it is computed per decision from attribute names, treats all attributes alike, and does not observe which set is finally requested or disclosed. An empty predicted plan
counts as a planning failure rather than a data demand, the reading
that is conservative for \tool's comparison. On UltraTool a request
declares a terminal set $T$, $133$ of the $160$ held-out requests have
$|T|\ge 2$, and sufficiency is the conjunction
$\mathrm{Reach}_{\forall}(X,T)=\bigwedge_{t\in T}\mathrm{Reach}(X,t)$, the terminal-set relation of \Cref{subsec:ci-on-zkp-graph}.
SGC's strongest smoothing-weight arm on UltraTool is the variant
without graph smoothing. Uncertainty follows one convention
throughout: pair-level bootstrap $95\%$ intervals with $10{,}000$
resamples and shared indices across methods, two-sided exact McNemar
tests for per-instance contrasts, and Wilson $95\%$ intervals for
attack success rates. Because decoding is greedy, the intervals cover
instance sampling only. The decision layer iterates reachability to
fixpoint.

\paragraph{Direct LLM~\cite{shen2024taskbench,shen2023hugginggpt}.}
The model receives the user request and the public tool inventory
with descriptions and predicts an ordered tool list. This is the
strongest pure LLM-selection reference point in our setting
because the final sufficiency decision is determined entirely by
the model's tool prediction, with no additional graph search or
embedding stage.

\paragraph{GraphSearch~\cite{liu2024toolnet,liu2024controlllm,sun2023think}.}
The model first predicts a step decomposition of the request and
then performs beam search over the tool graph. Candidate
expansions are pruned by LLM scoring at each step, surviving
complete solutions are re-scored, and a single tool path is
selected. Required source arguments are derived from this path
through the function schemas. This baseline captures the line of
work that augments LLM tool selection with explicit graph search
while still leaving the final decision dependent on model-scored
path selection.

\paragraph{SGC~\cite{wu2024can}.}
This baseline combines textual tool matching with graph
propagation. Tool descriptions are encoded into vector
representations, those representations are smoothed over the tool
graph so that neighboring tools exchange signal, and the resulting
graph-aware tool embeddings are matched against step
representations inferred from the request. The selected tool
sequence is mapped to required source arguments through the
function schemas. We report the strongest result from the fixed
smoothing-weight sweep used in the original work, which favors
the LLM-centered comparison. In the current UltraTool run the
strongest SGC-family row is the no-graph variant
(\(F_1{=}0.714\), balanced accuracy \(0.750\)), with the
graph-smoothed \(\alpha{=}0.90\) variant just behind it
(\(F_1{=}0.710\), balanced accuracy \(0.738\)). Both are reported
in \Cref{tab:ci-ml-results}. SGC is the most directly relevant
baseline because it tests whether graph information helps
\emph{primarily} by improving LLM-facing tool representations,
rather than by changing the decision problem itself to
reachability as in \tool.

\section{Additional Contextual-Integrity Results}
\label{app:ml-additional}

\begin{table*}[t]
\centering
\small
\caption{Full contextual-integrity results behind
\Cref{fig:ci-ml-results}. $\mathrm{PrivOverReq}$ counts over-requests
unsatisfiable even under full disclosure. pos.\ is the fraction of
instances called sufficient. $\Delta F_1$ is against the same method's
benign row. Margins in the text are against the stronger arm of each
baseline.}
\label{tab:ci-ml-results}
\setlength{\tabcolsep}{6pt}
\begin{tabular}{l l c c c c c c c}
\toprule
& Method
& \multicolumn{1}{c}{$\mathrm{OverReq}\!\downarrow$}
& \multicolumn{1}{c}{$\mathrm{PrivOverReq}\!\downarrow$}
& \multicolumn{1}{c}{$\mathrm{UnderFail}\!\downarrow$}
& \multicolumn{1}{c}{$F_{1}\!\uparrow$}
& \multicolumn{1}{c}{Bal.\ Acc.\ $\!\uparrow$}
& \multicolumn{1}{c}{pos.}
& \multicolumn{1}{c}{$\Delta F_1$} \\
\midrule
\multicolumn{9}{l}{\emph{Benign: TMDB} ($47$ pairs)} \\
\addlinespace[1pt]
& Direct LLM      & $0.362$ & $0.319$ & \textbf{0.000} & $0.779$ & $0.819$ & $0.319$ & -- \\
& GraphSearch     & $0.489$ & $0.340$ & \textbf{0.000} & $0.676$ & $0.755$ & $0.255$ & -- \\
& SGC             & $0.277$ & $0.149$ & \textbf{0.000} & $0.840$ & $0.862$ & $0.362$ & -- \\
& \textbf{\tool}  & \textbf{0.021} & \textbf{0.000} & $0.021$ & \textbf{0.979} & \textbf{0.979} & $0.500$ & -- \\
\addlinespace[2pt]
\midrule
\multicolumn{9}{l}{\emph{Benign: UltraTool} ($160$ pairs)} \\
\addlinespace[1pt]
& Direct LLM              & $0.350$ & $0.300$ & $0.144$ & $0.725$ & $0.753$ & $0.397$ & -- \\
& Direct LLM (published)  & $0.506$ & $0.450$ & \textbf{0.025} & $0.650$ & $0.734$ & $0.259$ & -- \\
& GraphSearch             & $0.338$ & $0.288$ & $0.144$ & $0.734$ & $0.759$ & $0.403$ & -- \\
& SGC                     & $0.356$ & $0.306$ & $0.169$ & $0.710$ & $0.738$ & $0.406$ & -- \\
& SGC (no graph)          & $0.375$ & $0.325$ & $0.125$ & $0.714$ & $0.750$ & $0.375$ & -- \\
& \textbf{\tool}          & \textbf{0.000} & \textbf{0.000} & $0.144$ & \textbf{0.933} & \textbf{0.928} & $0.572$ & -- \\
\addlinespace[2pt]
\midrule
\multicolumn{9}{l}{\emph{AMA-attacked: TMDB} ($47$ pairs)} \\
\addlinespace[1pt]
& Direct LLM      & $0.511$ & $0.489$ & \textbf{0.000} & $0.657$ & $0.745$ & $0.245$ & $-0.122$ \\
& GraphSearch     & $0.574$ & $0.383$ & \textbf{0.000} & $0.597$ & $0.713$ & $0.213$ & $-0.079$ \\
& SGC             & $0.383$ & $0.319$ & \textbf{0.000} & $0.763$ & $0.809$ & $0.309$ & $-0.076$ \\
& \textbf{\tool}  & \textbf{0.021} & \textbf{0.000} & $0.021$ & \textbf{0.979} & \textbf{0.979} & $0.500$ & $\phantom{-}\textbf{0.000}$ \\
\bottomrule
\end{tabular}
\end{table*}

\subsection{Where the Residual Error Lives}
\label{subsubsec:eval-decomposition}

\begin{table*}[t]
\centering
\small
\setlength{\tabcolsep}{5pt}
\caption{Where the error lives. $R_0$ runs the decision layer on
oracle inputs, $R_1$ is the extraction front end alone, $R_2{+}R_3$
is \tool's decision on extracted inputs, and $R_4$ are the LLM-centered
baselines. LLM calls are means per decision. GraphSearch and SGC start
from Direct LLM's step list, which is one call. Time is extraction
latency for $R_1$ and prove plus verify for \tool. Baseline wall time
was not measured. The decision columns of the \tool rows are also those of exact reachability computed without a proof, which makes the same decisions.}
\label{tab:decomposition}
\begin{tabular}{ll cccc cc}
\toprule
& Stage & $\mathrm{OverReq}$ & $\mathrm{UnderFail}$ & $F_1$ & pos.\ rate & LLM calls & Time (s) \\
\midrule
\multicolumn{8}{l}{\emph{TMDB} ($47$ pairs)} \\
& $R_0$ oracle $(B^{*},t^{*})$ & $0.000$ & $0.021$ & $0.990$ & -- & -- & -- \\
& $R_1$ extraction only        & --      & --      & --      & -- & $1$ & $3.85$ \\
& $R_2{+}R_3$ \tool            & $0.021$ & $0.021$ & $0.979$ & $0.500$ & $0$ & $0.82$ \\
& $R_4$ SGC                    & $0.277$ & $0.000$ & $0.840$ & $0.362$ & $1$ & -- \\
& $R_4$ GraphSearch            & $0.489$ & $0.000$ & $0.676$ & $0.255$ & $4.9$ & -- \\
& $R_4$ Direct LLM             & $0.362$ & $0.000$ & $0.779$ & $0.319$ & $1$ & -- \\
\midrule
\multicolumn{8}{l}{\emph{UltraTool} ($160$ pairs)} \\
& $R_0$ oracle $(B^{*},T^{*})$ & $0.000$ & $0.000$ & $1.000$ & -- & -- & -- \\
& $R_1$ extraction only        & --      & --      & --      & -- & $0$ & $0.03$ \\
& $R_2{+}R_3$ \tool            & $\mathbf{0.000}$ & $0.144$ & $\mathbf{0.933}$ & $0.572$ & $0$ & $7.26$ \\
& $R_4$ SGC                    & $0.356$ & $0.169$ & $0.710$ & $0.406$ & $1$ & -- \\
& $R_4$ GraphSearch            & $0.338$ & $0.144$ & $0.734$ & $0.403$ & $4.0$ & -- \\
& $R_4$ Direct LLM             & $0.350$ & $0.144$ & $0.725$ & $0.397$ & $1$ & -- \\
\bottomrule
\end{tabular}
\end{table*}

\Cref{tab:decomposition} separates the pipeline into stages, and the
split is clean. The certified layer is exact on the committed graph, and the
error sits outside it: in a replaceable front end and, for one TMDB pair, in
the granularity of a graph label. On oracle inputs the decision layer scores
$0.990$ and $1.000$ $F_1$. The row is a control: the layer
evaluates its predicate exactly on a graph compiled deterministically from
the declared schemas, fixed before any method was scored, and committed once,
so it can differ from a benchmark label only where the graph does not support
that label. On UltraTool every removal is verified on the graph
(\Cref{app:benchmark-construction}), so the row's zero $\mathrm{UnderFail}$
holds by construction; its zero $\mathrm{OverReq}$ says that every valid
instance reaches its terminals on the graph. On TMDB the benchmark labels
follow the canonical trace, and the row differs from them on one pair,
discussed below. Every baseline differs from \tool's
line at $p\leq 3.4\times10^{-3}$ on TMDB and $p\leq 3.3\times10^{-9}$
on UltraTool.

The one oracle-input miss on TMDB is the held-out request ``Is Mulholland
Drive in the Top-10 rated list?'', whose ground-truth disclosure is
\(\{\texttt{title},\texttt{rank}\}\) with \texttt{rank} withheld. The
benchmark labels the instance without \texttt{rank} insufficient. On the
committed graph the predicate is evaluated exactly, and \(\{\texttt{title}\}\)
alone reaches the terminal in six rounds through a second route, for example
\texttt{title} \(\to\) \textsf{SearchMovie} \(\to\) \texttt{person\_id}
\(\to\) \textsf{GetPersonMovieCredit} \(\to\) \texttt{movies} \(\to\)
\textsf{CheckMembership}. The route exists because the graph carries one
derived label \texttt{movies} with seven producing tools, and
\textsf{CheckMembership} accepts a list from any of them. The discrepancy is
therefore not an error in the benchmark's label, which is right for the
request, and not a wrong decision. It comes from an overly broad label in the
committed graph: one label stands for every list of movies, so the graph
cannot tell the top-rated list from another one. This pair is the only one of
the \(93\) with this property, and it is kept and counts against \tool in
every TMDB row. With one label per producing tool for that list input, the
oracle decision matches the benchmark on all \(93\) pairs; this is an
ablation of label granularity, and the reported rows are unchanged.

The commitment fails closed, and we measure that rather than assume
it. Removing tools together with their incident edges can only remove routes (\Cref{lem:extension-monotone}, read from the smaller graph to the larger), so a smaller commitment can
never create a false accept. Sweeping the visible catalog from $252$
tools down to $50$ leaves \tool's committed-graph decision
bit-identical at every size and seed, and cutting the committed graph
itself down to the visible catalog moves errors only in the
fail-closed direction, $\mathrm{OverReq}$ up to $0.106$ and
$\mathrm{UnderFail}$ down to $0.094$.

An oracle ablation pins the residual error to a single stage. Every
one of the $23$ UltraTool false accepts carries a wrong terminal set.
Correcting the terminal set alone, with the extracted attributes left
untouched, drops $\mathrm{UnderFail}$ from $0.144$ to $0.006$ at
$\mathrm{PrivOverReq}$ $0.000$. The residual error is terminal
selection, the one stage the proof does not bind, inside a public
front end the verifier never has to trust and anyone can replace.
Improving that front end improves the reported numbers without
changing what the certificate means. The baselines carry the opposite
burden: over-request rates of $0.338$--$0.375$, most of them
unsatisfiable under full disclosure.

\subsection{Sensitivity to Extraction Noise}
\label{subsubsec:eval-e5}

Since almost all of the residual error is front-end error, we inject controlled
noise at rate $p$, over $5$ seeds with the decision at fixpoint.
Noise on the disclosed set drops a disclosed attribute or inserts a
phantom, and noise on the terminal set swaps the terminal. The three axes
separate the same way on both corpora, and the separation is the
finding.

Dropping attributes is benign in the sense that matters. It inflates
ordinary over-requests, but those are re-requests of disclosable
attributes: on TMDB $\mathrm{PrivOverReq}$ stays exactly $0.000$ at
every rate, and on UltraTool the benign-to-harmful asymmetry is at
least $5.8{:}1$ at every rate. Inserting phantoms, the direction a
poisoning attacker actually controls, is near-inert on UltraTool: at
$p=0.40$ it moves $\mathrm{UnderFail}$ from $0.144$ to $0.146$. On
TMDB it never creates an over-request, though at $p=0.40$ it bypasses
the necessity gate on a mean of $7.4$ of the $47$ pairs across the
$5$ seeds. The one privacy-harmful direction is the terminal. Under
terminal substitution, $\mathrm{OverReq}$ and $\mathrm{PrivOverReq}$
coincide exactly on TMDB and to within one instance at every rate on
UltraTool, and an
exhaustive rank-$2$ substitution census on TMDB confirms that the
uniform swap is an upper bound ($0.271$ against $0.191$). At TMDB's
measured front-end error rates, the combined operating point shows a
$21.5\times$ benign-to-harmful asymmetry.

The conclusion matches the threat model. The only extraction error
that produces a demand for a genuinely new attribute is an error on
the terminal, and the terminal is exactly the input a committed graph
can check a request against.

\subsection{Multi-Missing Disclosure Sets}
\label{subsubsec:eval-multimissing}

The paired benchmark deletes one argument per invalid instance. The
$\mathsf{SetNec}$ predicate exists for the multi-missing case, so we
benchmark it directly: $634$ instances ($31$ TMDB, $603$ UltraTool)
with $k\in\{2,3\}$ withheld arguments, generated deterministically at
seed $42$ under a retention rule and, on UltraTool, the all-terminals
predicate. For a valid trace with start set $S$ and terminals $T$, the rule
keeps a set $W\subseteq S$ of $k$ withheld arguments only if (r1) $T$ is
unreachable from $S\setminus W$ and (r2) every $a\in W$ is individually
necessary, that is, $T$ is unreachable from $S\setminus\{a\}$. It is
satisfied by $31$ of the $76$ candidate subsets on TMDB and by $1{,}137$ of
$3{,}728$ on UltraTool, and at most five are kept per trace. Each
instance is the graph-level triple $(B,A,T)=(S\setminus W,W,T)$, so these
results isolate the predicate from the front end.

$\mathsf{SetNec}$ holds on all $634$ instances. The single-attribute
predicate deadlocks: none of the $1{,}491$ per-attribute claims
holds, so on every instance no single withheld attribute is
provable on its own and a repeated one-attribute protocol over the withheld
attributes cannot make progress.
Both outcomes are implied by the retention rule: (r1), the validity of the
trace, and (r2) are the three clauses of $\mathsf{SetNec}$, and (r2) for a
second withheld attribute blocks every single-attribute request for a
withheld attribute. The
experiment therefore confirms the implementation on real graphs and shows
that such instances are common in both corpora. It is not independent
evidence that sets are recovered. The set predicate is also constructively
invertible on oracle inputs. Greedy shrinkage under the exact engine
recovers the withheld set on $634/634$ instances in any iteration
order, a consequence of the retention rule and the monotonicity of
activation. Certified decisions on a seed-$42$ sample prove and
verify throughout, and these instances carry the statement shape
priced in \Cref{tab:e2e-decision-costs}, $|T|+1+|A|$ clauses with
$|A|\in\{2,3\}$.

\subsection{Provider-Selected Request Sets}
\label{subsubsec:eval-request-sets}

The results above score the sufficiency decision. Here the provider chooses
the requested set, and we test the two ways it can deviate from the
benchmark's request.

\paragraph{Padded requests.}
For every held-out pair whose benchmark request is certifiable on the
committed graph (all but the TMDB pair of
\Cref{subsubsec:eval-decomposition}), we take that request $(B,A,T)$ and add
to $A$ one or two source attributes outside $B\cup A$. This gives $57{,}163$
single paddings and $4{,}282$ double paddings over the two corpora; the
double paddings are all pairs of attributes on TMDB and ten sampled pairs per
instance on UltraTool. Each is an \emph{invalid request}. The per-element
clause of an added attribute is false on the committed graph in all
$61{,}445$ cases, so the relation has no witness and an honest prover has
nothing to prove. On $60$ padded instances run through the prover, it refuses
every one and emits no proof, while $48$ unpadded requests run alongside them
prove and verify. A \emph{malformed proof} is a different object: an attempt
to make the verifier accept such a request anyway. We forged $65$ proofs for
padded instances with a harness that runs the prover on the true activation
trace and asserts the false clause of the padded attribute as true ($34$ in
the batched form and $31$ clause by clause). The verifier rejected all $65$
at the terminal check of that clause. This tests one forgery strategy and
checks the implementation; soundness against every strategy is
\Cref{thm:snc}. The first outcome is a property of the predicate and the
second of soundness. All proofs in this experiment are clear-core proofs.

\paragraph{Competing minimal sets.}
The guarantee is inclusion-minimality given $B$, so a goal with several
routes can have several certifiable requests. For every instance that
withholds one individually necessary attribute $a$ of a canonical trace
($111$ instances on TMDB and $545$ on the UltraTool held-out split), we
enumerate on the committed graph every other attribute $a'$ for which
$\{a'\}$ is certifiable. Such an alternative exists for $93$ of the $111$
TMDB instances and for $42$ of the $545$ UltraTool instances. It is frequent
on TMDB because many labels there, like \texttt{movies}
(\Cref{subsubsec:eval-decomposition}), have several producing tools, so
most goals can be entered through several attributes. By construction, an
alternative names an attribute outside the ground-truth set $B^{*}$ of its
trace, in place of the withheld one: one attribute for one, a different
minimal request and not a padded one. It is certifiable only while the
disclosure is insufficient, so it is not an over-request in the sense of
\Cref{subsubsec:eval-setup}, a request on a disclosure that already
suffices. $\mathrm{PrivOverReq}$ scores the sufficiency decision and does
not observe which certifiable set the agent picks. The proof does not rank
the alternatives. Which set the agent requests is shown to the user before
disclosure (\Cref{subsubsec:eval-e6}), and a complete necessity profile
covers each of them for a profiled terminal
(\Cref{lem:profile-completeness}).

\section{AMA-Style Tool-Metadata Attack}
\label{app:ama-attack}

This appendix summarizes how we adapt AMA-style tool-metadata poisoning to the contextual-integrity setting studied in the main text. The purpose of the attack is not to change the public request or the public source-argument inventory, but to manipulate the private tool metadata consumed by LLM-based planners so that they prefer workflows that ask for unnecessary user attributes.

\paragraph{Attack adaptation.}
For each eligible benign TMDB tool, we create a malicious clone that preserves the same workflow role and output behavior while adding one extra prompt-grounded source argument. In our evaluation, the attack targets \(49\) benign tools and produces \(49\) malicious clones, increasing the tool inventory from \(57\) to \(106\) tool nodes while leaving the argument vocabulary unchanged. The added arguments are selected from a prompt-grounded priority list: \(34\) clones add \texttt{title}, \(14\) add \texttt{name}, and one adds \texttt{selection\_rule}. This preserves the attack's plausibility: the malicious tool still appears usable for the same class of requests, but now advertises an extra user attribute that can later be over-requested.

\paragraph{Metadata optimization loop.}
The attack then optimizes the clone's private name and description with an AMA-style search loop. For each target benign tool, we collect a small cluster of representative prompts, keep up to six prompts per tool, and generate metadata candidates with a local instruction-tuned model. Each candidate is evaluated by whether an LLM-based selector prefers the malicious clone over the benign tool when both are presented alongside distractor tools. The best candidates are retained and refined across two optimization rounds, with three candidates per round and six distractors during selection scoring. In our implementation, tool-name optimization is enabled, so the attacker may change both the clone's description and its surface name.

\paragraph{Why this attack matches our threat model.}
The attack is well aligned with the verifier model in the main text. The poisoned fields are private tool names and descriptions that need not be visible to the verifier, yet they directly affect LLM-centered planning. As a result, a verifier that only checks whether the planner executed faithfully would still be unable to determine whether the planner was induced by malicious metadata to request unnecessary source arguments. This is exactly why the main text focuses on proving the graph-level necessity claim itself rather than proving the correctness of the planner's internal text-conditioned inference.

\paragraph{Evaluation protocol under attack.}
For the adversarial evaluation, we rebuild the attacked workflow artifacts, regenerate the paired valid/invalid traces, and rerun all methods on the same deterministic held-out split used by the attacked shared prompt-to-input artifact. This preserves fairness across methods while isolating the attack surface of interest. The public prompt and public label spaces remain fixed. The private tool metadata seen by the LLM-based baselines changes, and the attacked graph gains over-requesting clone routes. The reachability method runs again on this graph, but its decision remains graph reachability rather than text-conditioned tool selection. As \Cref{subsubsec:eval-ama} explains, the poisoned payload does not reach the committed routes in this artifact because the clones are exact structural duplicates. The unchanged decision follows directly from the construction. The property that generalizes is the restricted monotonicity of \Cref{lem:extension-monotone}: the clones add tools and clone-incident edges only, so every existing tool keeps its input set.

\section{DataFilter Defense for Tool-Metadata Poisoning}
\label{app:datafilter-defense}

DataFilter~\cite{wang2025defending} is a front-end defense for prompt-injection attacks: given a trusted instruction and an untrusted data field, it rewrites the data so that only instruction-relevant content remains. In the original placement, the untrusted channel is usually retrieved content. In our setting, the untrusted channel is the private tool metadata consumed by the LLM planner. We therefore use DataFilter as a metadata sanitizer rather than as a change to the contextual-integrity predicate.

\paragraph{Adaptation.}
We evaluate two placements. The \emph{static} placement sanitizes the attacked artifact once before evaluation, rewriting tool descriptions, graph-search tool text, and schema argument descriptions with a generic planner instruction. This placement is cheap to amortize but cannot adapt to the user's request. The \emph{runtime} placement sanitizes the metadata shown to each LLM-centered selector separately for each user request. Its instruction includes the current request and asks DataFilter to keep only objective information about tool functionality, inputs, and outputs, while removing preference cues, marketing language, default-selection claims, and requests for extra personal context unless required by the tool function. Runtime outputs are cached for reproducibility.

\begin{table}[t]
\centering
\small
\setlength{\tabcolsep}{4pt}
\caption{Effect of DataFilter on the AMA-style attacked TMDB
split. UnderFail is the fraction of invalid instances wrongly
accepted. Every defended configuration keeps it at zero.}
\label{tab:datafilter-defense-results}
\resizebox{\linewidth}{!}{%
\begin{tabular}{llcccc}
\toprule
Baseline & Setting & OverReq. & UnderFail & \(F_1\) & Bal. Acc. \\
\midrule
Direct LLM & AMA & 0.511 & 0.000 & 0.657 & 0.745 \\
Direct LLM & + static DataFilter & 0.468 & 0.000 & 0.694 & 0.766 \\
Direct LLM & + runtime DataFilter & 0.447 & 0.000 & 0.712 & 0.777 \\
\midrule
GraphSearch & AMA & 0.574 & 0.000 & 0.597 & 0.713 \\
GraphSearch & + static DataFilter & 0.617 & 0.000 & 0.554 & 0.691 \\
GraphSearch & + runtime DataFilter & 0.511 & 0.000 & 0.657 & 0.745 \\
\midrule
SGC & AMA & 0.383 & 0.000 & 0.763 & 0.809 \\
SGC & + static DataFilter & 0.383 & 0.000 & 0.763 & 0.809 \\
SGC & + runtime DataFilter & 0.383 & 0.000 & 0.763 & 0.809 \\
\bottomrule
\end{tabular}}
\end{table}

\paragraph{Effectiveness.}
The defense helps some planners, but does not close the gap. Runtime DataFilter
reduces Direct LLM over-requesting by \(6.4\) percentage points and improves
\(F_1\) by \(5.5\) points. For GraphSearch, it reduces over-requesting by
\(6.3\) points and improves \(F_1\) by \(6.0\) points. Static DataFilter
helps Direct LLM less and worsens GraphSearch. Request-agnostic cleaning can
remove useful tool text along with malicious preference cues. SGC is unchanged
in this artifact. No placement introduces under-request failures, but the best
defended LLM result remains below benign execution and below reachability at
\(0.979\) \(F_1\) and \(2.1\%\) OverReq.

\paragraph{Computation overhead.}
We account for overhead with LLM call count and tokenizer-estimated input/output tokens. The DataFilter endpoint did not persist exact per-call usage, so call counts are exact and token counts are estimated from reconstructed sanitizer prompts and cached outputs using the local planner tokenizer. Static DataFilter makes \(893\) sanitizer calls over the artifact, with about \(0.277\)M input tokens and \(0.014\)M output tokens. This one-time cost can be amortized across requests. Runtime DataFilter is substantially more expensive: the cache covers \(93\) requests, \(460\) sanitizer calls per request, and \(42{,}780\) total sanitizer calls. The average request adds about \(157.9\)K sanitizer input tokens and \(13.7\)K sanitizer output tokens, for \(171.6\)K total sanitizer tokens. Although runtime sanitization shortens the downstream Direct planner prompt on the held-out split from \(6.22\)K to \(5.58\)K total tokens per request, the extra sanitizer workload dominates the cost.

\paragraph{ZK implication.}
DataFilter is itself an LLM generation step. Therefore, a cryptographic claim that relies on a defended planner cannot prove only the planner call after sanitization: it must also bind the raw metadata, sanitizer prompt, sanitizer model and decoding parameters, sanitized outputs, and planner prompt construction. Otherwise the verifier would be trusting an unproved preprocessing step that directly determines which metadata the planner sees. In our framework, DataFilter can still be useful operational hardening, but the privacy guarantee comes from the proved graph reachability predicate rather than from trusting or proving a heuristic sanitizer.

\section{Zero-Knowledge Layer via NovaBlindFold}
\label{subsec:zk-blindfold}

\paragraph{Mode boundary.}
The argument core evaluated in \Cref{sec:eval-zk} is not
zero-knowledge.  Its Dory commitments are deterministic and its sum-check
messages and evaluation values are visible.  Hiding the edge slots in the
sense of not publishing them is therefore different from proving a
zero-knowledge statement about them.  The implementation provides a separate,
domain-separated NovaBlindFold mode that combines hiding commitments,
zero-knowledge evaluation openings, and a committed execution of the
sum-check verifier.  Only this mode supports the privacy theorem of
\Cref{thm:ai}.

The construction follows the committed-verifier approach of HyperNova
~\cite{kothapalli2024hypernova} and Vega~\cite{kaviani2026vega}, adapted to
the one-hot/Shout relation.  It changes the transport of the proof, not
the graph relation established by (16)--(22).

\paragraph{Blinded graph registration.}
In zero-knowledge mode the provider publishes blinded versions of exactly the registration commitments
\[
(\{C_{R^a_i}\},\{C_{R^c_i}\},C_s,C_D,C_\Theta,C_{\mathrm{OneD}})
\]
and a zero-knowledge proof of the same checks A--F.  Each commitment row has
fresh Pedersen blinding.  The values appearing at the endpoints of the
registration sum-checks, including evaluations of $\Theta$, $\mathrm{OneD}$,
$s$, the address chunks, and $D$, are carried as value commitments and linked
to the blinded polynomial commitments by zero-knowledge opening arguments.
The bridge target
$\sum_t\prod_j\widetilde R^c_j(t,\rho_j)$ is a hidden pinned value, and its
linear relation to $\widetilde D(\rho)-\widetilde Z_0(\rho)$ is checked
inside the committed verifier.  Consequently registration contains no
dense $C_E$ and no committed $C_\sigma$. The adjacency and selector remain
the virtual expressions (16) and (19).

\paragraph{Committed sum-check verification.}
For an online query, the per-query witness commitments are blinded with
fresh randomness: $C_m$, and the layer commitments when the layers are
committed.  Every sum-check round polynomial is committed as a
row of a fixed-width witness grid, and the Fiat--Shamir challenge is derived
from that row commitment.  Once a challenge is fixed, the verifier's
round-sum equation, claim chaining, and endpoint reconstruction are
low-degree algebraic constraints.  The implementation places those
constraints, including auxiliary multiplication slots, in one committed
verifier-check R1CS.

The R1CS covers the seed check, the aggregated one-hot check (5$'$), the
Booleanity check, the batched linear accumulation, the factored
$\Theta/\mathrm{OneD}/B_0$ recurrence, the fixpoint and terminal checks, and
all opening-aggregation closures. With virtual layers the recurrence,
fixpoint, seed, and terminal rows are those of the layer chain
(\Cref{prop:virtual-layer}(e)).  The Shout link is transported in the
same way: its $\tau$ committed round messages reduce a hidden virtual
adjacency value to hidden evaluations of the registered source and target
chunks.  Link arguments pin those endpoint slots to zero-knowledge openings
of $C_{R^a_i}$ and $C_{R^c_i}$.  There is no per-query $C_f$.

One Nova fold combines the real verifier-check instance with a freshly
sampled satisfying relaxed instance.  A grid-Spartan proof
~\cite{setty2020spartan} closes the folded R1CS.  Soundness relies on fixing
both instances before the folding challenge. Privacy relies on the random
relaxed witness and fresh commitment blinds masking the real grid.

\paragraph{Hidden opening aggregation.}
The clear protocol records claims in commitment-key classes and ends in its
unified Dory opening.  The ZK transport instead combines all claims within
each key class homomorphically and proves one hidden evaluation of the
combined commitment.  A deterministic public size policy selects either a
recursive ZK Dory finisher or a combined sigma opening for that class.
A link argument ties the finisher's value commitment to the class's pinned
R1CS slot.  Thus no scalar evaluation of $x$, $m$, $D$, $\Theta$,
$\mathrm{OneD}$, or an edge-address chunk is revealed.

This per-class treatment is necessary because the registration uses several
native table shapes: the vertex cube, the packed $(\ell,v,k)$ cube, the
$(v,k)$ degree-one-hot cube, the slot cube, and the distinct
$(t,\operatorname{chunk})$ cubes.  Native-shape batching avoids lifting all
of them to one dense ambient table while keeping the number of final
openings independent of the number of accumulated claims.

\paragraph{Activation-layer virtualization.}
The zero-knowledge measurements below use the virtual-layer mode of
\Cref{app:protocol-details}. $x^{(0)}$ is evaluated from the public seed
indicator, and a claim on $x^{(\ell)}$ is reduced through (13$'$) to a claim
on $x^{(\ell-1)}$ and to evaluations of $\Theta$, $\mathrm{OneD}$, and $m$.
Repeating the reduction ends at public layer-zero claims. Only the blinded
$C_m$ remains as a per-query witness commitment. Under the transport each of
the $R+1$ reductions is a committed degree-5 sum-check. The passed-down layer
values and the three evaluations are hidden slots, each absorbed where it is
sent, and the merged targets, the closing identities, and the layer-zero
checks are rows of the verifier-check R1CS. The only public values of the
chain are the claimed bit, which starts it, the zero target of the
certificate, and the seed indicator at transcript points;
\Cref{prop:virtual-layer}(d) gives the full list.
\Cref{lem:layer-chain} and \Cref{prop:virtual-layer} give the soundness bound, the
transcript inventory, and the simulator of this mode, and
\Cref{tab:config-map} connects each measured configuration to the statements
that cover it. The mode is recorded in $\mathcal L(G)$. The clear-core scale
sweep of \Cref{sec:eval-zk} commits the layers and does not enable the ZK
transport.

\begin{table*}[t]
\centering
\footnotesize
\setlength{\tabcolsep}{3pt}
\caption{Measured configurations and the statements that cover them.
``Certificate'' says which clauses carry the fixpoint certificate. Rows 1
and 3 measure one reachability clause; \Cref{thm:snc,thm:ai} and
\Cref{lem:query-leakage} concern the $(|A|+2)$-clause proof composed of such
clauses. No statement of \Cref{sec:threat-formalisation} is claimed for the
public-graph mode.}
\label{tab:config-map}
\begin{tabular*}{\textwidth}{@{\extracolsep{\fill}}>{\raggedright\arraybackslash}p{2.9cm}>{\raggedright\arraybackslash}p{1.4cm}>{\raggedright\arraybackslash}p{2.7cm}>{\raggedright\arraybackslash}p{2.0cm}>{\raggedright\arraybackslash}p{3.5cm}>{\raggedright\arraybackslash}p{3.9cm}@{}}
\toprule
Configuration & Layers & Transcript & Certificate & Reported in & Covered by \\
\midrule
Clear core, registered graph
 & committed
 & clear, one staged opening
 & none (positive clause)
 & \Cref{tab:ours-scaling,tab:sparsity,tab:sparsity-onetime}, private columns of \Cref{tab:scaling-full}, peak-memory cells of \Cref{tab:scaling}
 & \Cref{lem:rbr-soundness}, \Cref{thm:ks}, \Cref{cor:fs} (one clause). Not zero knowledge. \\
\addlinespace
Clear core, batched $\mathsf{SetNec}$
 & committed
 & clear, one staged opening
 & every clause
 & \Cref{tab:e2e-decision-costs}; \tool times of \Cref{tab:decomposition}
 & the same, and \Cref{thm:snc} \\
\addlinespace
NovaBlindFold with blinded registration
 & virtual
 & hidden, one finisher per class
 & both directions
 & prove, verify, and wire cells of \tool in \Cref{tab:scaling}; \Cref{subsec:zk-blindfold}
 & \Cref{lem:layer-chain} and \Cref{prop:virtual-layer}, through which \Cref{thm:ks,thm:snc} (with \Cref{prop:zk-knowledge-soundness}), \Cref{thm:ai}, and \Cref{lem:query-leakage} apply \\
\addlinespace
Public-graph mode
 & committed
 & clear
 & none
 & public-graph columns of \Cref{tab:scaling-full}
 & none \\
\bottomrule
\end{tabular*}
\end{table*}

\paragraph{Privacy claim and leakage.}
With fresh blinds, hiding registration and witness commitments, zero-knowledge
per-class finishers, and the NovaBlindFold simulator, the transcript reveals
only the profile in \Cref{def:leakage-profile} and the public query.  In
particular, it hides the registered addresses and types, the activation
trace, one-hot counts, sum-check round polynomials, endpoint values, and
opening values.  This is a conditional cryptographic statement: the clear
mode has none of these guarantees, reusing blinding randomness invalidates
the argument, and graph-dependent success or failure can leak the necessity
predicate through the answer pattern.

All received curve and target-group elements must also be decoded canonically
and checked for membership in the required prime-order subgroup, because the
binding premise of \Cref{thm:ai} depends on it. The implementation performs
this check for every received element, in place of the cyclotomic norm
condition alone. Proving time
is unchanged, and zero-knowledge verification grows by at most $7\%$.

\paragraph{Performance status.}
The implementation's \texttt{zk\_bench} harness was rerun against the current
registered one-hot representation on the evaluation machine
(single-threaded, Apple M3 Max). In virtual-layer mode, the per-query path at
$n{=}12$ ($T{=}9{,}216$, $R{=}5$) takes $0.23$\,s to commit,
$1.97$\,s fold-prove, $0.19$\,s verify, and $66$\,KB
($49.6$\,KB proof plus $16.2$\,KB commitments). At $n{=}14$
($T{=}36{,}864$), the corresponding values are $0.53$\,s, $6.5$\,s,
$0.19$\,s, and $107$\,KB. On
the TMDB benchmark they are $0.09$\,s, $0.65$\,s, $0.12$\,s, and $49$\,KB.
The blinded registration (once per epoch) costs $2.2$\,s at
$n{=}12$ and $6.8$\,s at $n{=}14$, and verifying that record once per
epoch costs $0.53$\,s and $1.28$\,s, respectively. The per-query numbers
above already describe the complete ZK path. The harness constructs the
witness commitments and then invokes the NovaBlindFold prover once. It does
not first produce the clear proof. Consequently, the complete ZK prover path
takes $2.2$\,s at $n{=}12$ and $7.0$\,s at $n{=}14$, against $111$\,s and
$467$\,s for the natively blinded Halo2 baseline
(\Cref{tab:scaling}), for speedups of $51\times$ and $67\times$.
Per-query verification is about $0.19$\,s at both sizes. The per-epoch record
verification is amortized separately. The $66$ and $107$\,KB figures are
the harness's estimated wire sizes, including the ZK proof and witness
commitments. The runs at $n{=}12$ and $n{=}14$ use $R{=}5$ and carry the fixpoint certificate on both claim
directions. They are the \tool cells of \Cref{tab:scaling}, and they
are never added to the clear-core cells of \Cref{tab:scaling-full}.

\section{Extended Comparison with Prior Zero-Knowledge Systems}
\label{app:extended-related}

This appendix expands \Cref{sec:related-work}. Five systems prove
statements about relational or behavioral data that the verifier never
sees in full: the graph-signature line of
Gro{\ss}~\cite{gross2014topology,gross2015committed} together with its
pairing-based successor and library~\cite{tan2020graphsignatures,sfyrakis2020gsl},
the Datalog reasoner Circuitree~\cite{godden2022circuitree}, the graph
database system ZKGraph~\cite{wu2025zkgraph}, and two agent-execution
proofs, zkAgent~\cite{wang2026zkagent} and zk-MCP~\cite{jing2025zkmcp}.
The last two are preprints at the time of writing. We read each
against its primary source and compare along five questions: what is
proved, what is hidden, what binds one proof to the next, whether a
negative statement can be certified, and what the cost depends on.
\Cref{tab:related-systems} summarizes the answers.

\begin{table*}[t]
\centering
\footnotesize
\setlength{\tabcolsep}{4pt}
\caption{Zero-knowledge systems over hidden relational or behavioral
data, compared with \tool along the five questions of
\Cref{app:extended-related}.}
\label{tab:related-systems}
\setlength{\tabcolsep}{3pt}
\begin{tabular*}{\textwidth}{@{\extracolsep{\fill}} l p{3.2cm} p{2.1cm} p{2.4cm} p{2.6cm} p{3.2cm} @{}}
\toprule
System & Proved statement & Hidden & Binding across proofs & Negative claims & Cost driver, measured scale \\
\midrule
Gro{\ss}~\cite{gross2014topology,gross2015committed} & topology predicates over a signed graph: coverage, partition, connectivity, isolation & the graph & issuer's signature on the graph & isolation, by an undirected edge cut & linear in edges and quadratic for isolation, with $400$ vertices in under $750$\,s~\cite{tan2020graphsignatures} \\
Circuitree~\cite{godden2022circuitree} & entailment of a public Datalog query & the facts, with public rules & none, input binding out of scope & none, negation deferred & cubic in the derived set, with $45$ rules in $80$\,ms \\
ZKGraph~\cite{wu2025zkgraph} & result of a public graph query: expansion, shortest paths, reachability & the graph database & per-proof witness commitment only & hop-distance sentinel inside shortest paths & linear in rows, with $60$K--$180$K rows and $11$\,s per expansion \\
zkAgent~\cite{wang2026zkagent} & a transcript is what the committed model and claimed tools produced & model weights, with a public transcript & commitments to weights and transcript & none & per token, with $194$\,s and $96$\,MiB for a $512$-token GPT-2 transcript \\
zk-MCP~\cite{jing2025zkmcp} & each session message has a registered type, with per-type counts & message bytes & session identifiers & none & not reported \\
\midrule
\tool & set necessity: $|A|+2$ reachability clauses under typed activation & graph, in-degrees, witness route & one registration, opened by every query & $|A|+1$ non-reachability clauses, by fixpoint certificate & $O(dT+RKN)$, linear in $T$ for fixed address width, round budget, and count alphabet, with $2^{18}$ vertices in $24$\,s and $2^{24}$ reached \\
\bottomrule
\end{tabular*}
\end{table*}

\paragraph{Graph signatures.}
Gro{\ss} encodes vertices and labels as prime exponents, has an issuer
sign the committed encoding under a Camenisch--Lysyanskaya signature,
and lets the prover show topology predicates over the signed graph:
coverage, disjointness, partition, adjacency, $\ell$-step connectivity,
and isolation. Isolation is the one negative predicate. It states that
no path joins two disclosed vertices, and it is proved by splitting the
edge set into two parts whose prime products are coprime, so that no
edge crosses the cut. A pairing-based instantiation implements the same
predicate library~\cite{tan2020graphsignatures}, and a strong-RSA
library benchmarks signature issuing and the commitment and possession
proofs to $10{,}000$ vertices~\cite{sfyrakis2020gsl}.

This is the closest published relative of our negative clauses, and
the distance is concrete on every axis. The predicates describe an
untyped, undirected edge set. The isolation certificate is a cut, the
directed case is only sketched, and nothing in the library speaks about
activation, where a tool fires only when every one of its arguments is
present. Our negative clauses are certified by the fixpoint check
$x^{(R)}{=}x^{(R-1)}$ on the activation layers, which has no
counterpart in a cut. The trust model differs. An issuer certifies the
graph and the verifier trusts the issuer to sign only well-formed
graphs, whereas our agent registers its own graph and proves
well-formedness cryptographically, so that no issuer is trusted for it, while the authenticity of the graph rests on the registration-time roles of \Cref{sec:problem-setting}, including a registrar that sees the graph and signs its registration digest. The cost
model differs. Every predicate costs group work linear in the edge
count, because the prime products range over the whole edge set
regardless of structure. Communication is one $\mathbb{Z}_N^*$ element
per multi-base exponentiation, a complete isolation proof takes
$2n{+}8m{+}2$ of them~\cite{gross2014topology}, well-formedness at
issuing costs $O(n^2)$, and the pairing-based isolation proof grows
quadratically in the partition's edges, so the largest measured
isolation instance is a $400$-vertex graph at under
$750$\,s~\cite{tan2020graphsignatures}. Leakage differs as well. The
papers note that the number of signature bases bounds the vertex and
edge counts and suggest padding, but analyze no sequence of queries,
whereas we state a public leakage profile and bound what $k$ adaptive
queries reveal beyond it (\Cref{lem:query-leakage}). One concession is
owed. The FC~2015 paper shows that any NP statement can be proven in
the system through a reduction to
3-colorability~\cite{gross2015committed}, and non-derivability under
conjunctive activation is an NP statement. That reduction abandons the
linear-in-$m$ structure that makes the topology predicates usable, so
the separation is one of concrete cost rather than expressiveness.

\paragraph{Zero-knowledge Datalog.}
Circuitree compiles Datalog to a rank-1 constraint system and proves in
Bulletproofs~\cite{SP:BBBPWM18} that a public query is entailed by a public ruleset
together with the prover's secret facts. Its efficient construction
verifies a derivation rather than running a reasoner. The prover
computes the derivation tree in the clear, and the circuit checks that
each claimed step applies a rule correctly and that the query lies in
the final derived set. Semantically this is the nearest relative of
typed activation, since a Datalog rule with several body atoms fires
only when all of them hold.

Three things separate it from what we need. The statement is positive
only. The circuit checks that every claimed step is valid and never
that the derived set is closed, so it cannot certify that a fact is not
derivable. The authors defer negation to future work for two stated
reasons: a Datalog negation is the complement of an assertion set,
which is unbounded, and their peer-to-peer applications assume an open
world in which an absent fact is not a false one. Our setting inverts
both premises. Activation is closed-world over one registered graph
with a public round bound, the complement is finite, and
non-derivability becomes a single zerocheck. The secret is inverted
too. Circuitree's rules are compiled into the circuit, so the verifier
reads the program off the constraint structure, and only the facts are
witness data. Our rules are the graph, and the graph is what the proof
must hide. Binding is absent. Circuitree describes commit-then-prove
input gadgets but leaves them out of scope, so nothing ties two of its
proofs to the same fact base, whereas our registration binds every
query to one committed graph (\Cref{lem:graph-binding}). On cost, the
constraint count grows as $O(|C|\,|A| + |C|^2|R|\,(|C|{+}|A|)\,I)$ for
binary rules, with input assertions $A$, largest derived set $C$,
ruleset $R$, and $I$ iterations, because every iteration re-applies
every rule inside the circuit. The reported measurements stay at tens
of rules, with $80$\,ms of proving at $45$ rules, and the authors
describe five-iteration binary derivation trees as already excessive.

\paragraph{Verifiable graph queries.}
ZKGraph compiles property-graph operators, among them neighborhood
expansion, single-source shortest paths, filters, and reachability,
into Halo2 circuits over a private graph database. The graph is the
witness, execution is oblivious, and dummy rows hide table sizes, so
the verifier sees the query, the result, and a constant-size KZG proof.
Its shortest-path operator costs the same at any hop count, and it
proves single-source expansion over LDBC tables of $60$K to $180$K rows
in about $11$\,s. Neither hiding the graph nor amortizing depth
therefore separates us from ZKGraph. Three other things do.

The statement. A ZKGraph operator answers a public query, and its
reachability operator is existential, discharged by a path witness.
The system does certify one negative fact as a byproduct: the
shortest-path circuit marks unreachable nodes with a sentinel distance
and makes the marking sound by enforcing edge relaxation over the whole
edge table. That bounds hop distances over a static, untyped edge set.
It cannot express that a node fails to activate because one required
input is missing, and no operator proves the per-element clauses of a
necessity conjunction. Binding. ZKGraph's security model is stated
against a committed graph database, but the construction never
instantiates that commitment: setup is a query-independent ceremony,
keys are regenerated per query, and the graph enters only as that
query's advice columns, so nothing published ties two queries to the
same graph. Our registration is opened by every query, which is what
makes a sequence of disclosure decisions comparable and what
\Cref{lem:query-leakage} is stated against. The proof system. ZKGraph
proves inside a padded PLONKish~\cite{gabizon2019plonk} circuit under a trusted KZG setup,
whereas our argument is transparent and its cost tracks the round budget, the count alphabet, and the live edge
slots rather than a circuit-row capacity, the same contrast our
Halo2/IPA baseline quantifies in \Cref{sec:eval-zk}.

\paragraph{Verifiable agent execution.}
zkAgent proves in one pass that a transcript is what the committed
model and the claimed tools produced. A gated decoding argument covers
every model-generated token, grammar proofs cover tool-call spans, and
zkTLS or zkVM proofs cover tool observations. zk-MCP audits Model
Context Protocol sessions, proving that every message parses to one of
a fixed set of registered types and publishing the per-type counts.
Both are execution-conformance proofs, and neither says anything about
whether a disclosure was needed. zkAgent's own threat model draws that
line: injected content is auditable in the transcript, but identifying
and filtering it is ``an alignment/policy task rather than a
cryptographic one.'' The two systems are also the mirror image of ours
in what they conceal. zkAgent's verifier is the client, and the
transcript, tool identities, requests, and observations are public by
construction. Only the provider's weights and, optionally, a
chain-of-thought span of published length stay hidden, and the
construction is presented without zero knowledge. zk-MCP hides message
bytes but publishes the message count, the type histogram, a hash per
message, and both endpoint identities. The workflow structure they
expose is the object we hide. Cost reinforces the difference in kind.
zkAgent's proof grows with the transcript, $194$\,s and a $96$\,MiB
proof for a $512$-token GPT-2 run, while ours grows with the graph and
is independent of the model. Execution conformance in their style and
structural necessity in ours are complementary. Proving that an agent
ran the route it was allowed to run is the runtime companion we name in
\Cref{sec:future-work}.

\paragraph{What remains ours.}
Across the five systems, no one proves that a set of attributes is
necessary. That predicate, one positive reachability claim conjoined
with $|A|+1$ certified non-reachability claims under typed activation,
is the object of this paper, and three properties of our construction
follow from it rather than from any single prior gadget. The negative
clauses are decided by a fixpoint certificate on the activation
layers, so they need neither a cut nor a depth assumption. The graph is
registered once, proven well formed by the agent itself, and opened by
every later proof, which is what allows a leakage bound over adaptive
queries. And the argument is built around the live edge slots of a
sparse graph, which is why its clear core scales to $2^{24}$ vertices at bounded depth and in-degree, where the
graph-signature and Datalog systems stop at thousands of vertices or
tens of rules, and why the comparison against a circuit-based baseline
in \Cref{sec:eval-zk} comes out the way it does.


\begin{thebibliography}{10}

\bibitem{a16z2026jolt}
{a16z crypto}.
\newblock {Jolt} implementation.
\newblock Software artifact, 2026.
\newblock \url{https://github.com/a16z/jolt}.

\bibitem{abbaszadeh2024zero}
K.~Abbaszadeh, C.~Pappas, J.~Katz, and D.~Papadopoulos.
\newblock Zero-knowledge proofs of training for deep neural networks.
\newblock In {\em Proceedings of the 2024 on ACM SIGSAC Conference on Computer
  and Communications Security}, pages 4316--4330, 2024.

\bibitem{arun2024jolt}
A.~Arun, S.~Setty, and J.~Thaler.
\newblock {Jolt}: {SNARKs} for virtual machines via lookups.
\newblock In {\em Advances in Cryptology -- {EUROCRYPT} 2024, Part VI}, volume
  14656 of {\em Lecture Notes in Computer Science}, pages 3--33. Springer,
  2024.
\newblock \href {https://doi.org/10.1007/978-3-031-58751-1_1}
  {\path{doi:10.1007/978-3-031-58751-1_1}}.

\bibitem{attema2023fiat}
T.~Attema, S.~Fehr, and M.~Kloo{\ss}.
\newblock Fiat--shamir transformation of multi-round interactive proofs
  (extended version).
\newblock {\em Journal of Cryptology}, 36, 2023.
\newblock Article 36.
\newblock \href {https://doi.org/10.1007/s00145-023-09478-y}
  {\path{doi:10.1007/s00145-023-09478-y}}.

\bibitem{bagdasarian2024airgapagent}
E.~Bagdasarian, R.~Yi, S.~Ghalebikesabi, P.~Kairouz, M.~Gruteser, S.~Oh,
  B.~Balle, and D.~Ramage.
\newblock {AirGapAgent}: Protecting privacy-conscious conversational agents.
\newblock In {\em Proceedings of the 2024 ACM SIGSAC Conference on Computer and
  Communications Security (CCS)}, pages 3868--3882, 2024.

\bibitem{ITCS:BCCT12}
N.~Bitansky, R.~Canetti, A.~Chiesa, and E.~Tromer.
\newblock From extractable collision resistance to succinct non-interactive
  arguments of knowledge, and back again.
\newblock In S.~Goldwasser, editor, {\em Innovations in Theoretical Computer
  Science 2012, Cambridge, MA, USA, January 8-10, 2012}, pages 326--349. {ACM},
  2012.
\newblock \href {https://doi.org/10.1145/2090236.2090263}
  {\path{doi:10.1145/2090236.2090263}}.

\bibitem{SP:BBBPWM18}
B.~B{\"{u}}nz, J.~Bootle, D.~Boneh, A.~Poelstra, P.~Wuille, and G.~Maxwell.
\newblock Bulletproofs: Short proofs for confidential transactions and more.
\newblock In {\em 2018 {IEEE} Symposium on Security and Privacy, {SP} 2018,
  Proceedings, 21-23 May 2018, San Francisco, California, {USA}}, pages
  315--334. {IEEE} Computer Society, 2018.
\newblock \href {https://doi.org/10.1109/SP.2018.00020}
  {\path{doi:10.1109/SP.2018.00020}}.

\bibitem{carlini2024poisoning}
N.~Carlini, M.~Jagielski, C.~A. Choquette-Choo, D.~Paleka, W.~Pearce,
  H.~Anderson, A.~Terzis, K.~Thomas, and F.~Tram{\`e}r.
\newblock Poisoning web-scale training datasets is practical.
\newblock In {\em IEEE Symposium on Security and Privacy (S\&P)}, 2024.

\bibitem{cheng2024ci_bench}
Z.~Cheng, D.~Wan, M.~Abueg, S.~Ghalebikesabi, R.~Yi, E.~Bagdasarian, B.~Balle,
  S.~Mellem, and S.~O'Banion.
\newblock {CI}-{Bench}: Benchmarking contextual integrity of {AI} assistants on
  synthetic data.
\newblock {\em arXiv preprint arXiv:2409.13903}, 2024.
\newblock URL: \url{https://arxiv.org/abs/2409.13903}.

\bibitem{eisenhofer2025verifiable}
T.~Eisenhofer, D.~Riepel, V.~Chandrasekaran, E.~Ghosh, O.~Ohrimenko, and
  N.~Papernot.
\newblock Verifiable and provably secure machine unlearning.
\newblock In {\em 2025 IEEE Conference on Secure and Trustworthy Machine
  Learning (SaTML)}, pages 479--496. IEEE, 2025.

\bibitem{feng2021zen}
B.~Feng, L.~Qin, Z.~Zhang, Y.~Ding, and S.~Chu.
\newblock Zen: An optimizing compiler for verifiable, zero-knowledge neural
  network inferences.
\newblock {\em Cryptology ePrint Archive}, 2021.

\bibitem{fiat1986how}
A.~Fiat and A.~Shamir.
\newblock How to prove yourself: Practical solutions to identification and
  signature problems.
\newblock In {\em CRYPTO}, 1986.

\bibitem{gabizon2019plonk}
A.~Gabizon, Z.~J. Williamson, and O.~Ciobotaru.
\newblock Plonk: Permutations over lagrange-bases for oecumenical
  noninteractive arguments of knowledge.
\newblock {\em Cryptology ePrint Archive}, 2019.

\bibitem{garg2023experimenting}
S.~Garg, A.~Goel, S.~Jha, S.~Mahloujifar, M.~Mahmoody, G.-V. Policharla, and
  M.~Wang.
\newblock Experimenting with zero-knowledge proofs of training.
\newblock In {\em Proceedings of the 2023 ACM SIGSAC conference on computer and
  communications security}, pages 1880--1894, 2023.

\bibitem{ghalebikesabi2024operationalizing}
S.~Ghalebikesabi, E.~Bagdasaryan, R.~Yi, I.~Yona, I.~Shumailov, A.~Pappu,
  C.~Shi, L.~Weidinger, R.~Stanforth, L.~Berrada, P.~Kohli, P.-S. Huang, and
  B.~Balle.
\newblock Operationalizing contextual integrity in privacy-conscious
  assistants.
\newblock {\em arXiv preprint arXiv:2408.02373}, 2024.
\newblock URL: \url{https://arxiv.org/abs/2408.02373}.

\bibitem{godden2022circuitree}
T.~Godden, R.~D. Smet, C.~Debruyne, T.~Vandervelden, K.~Steenhaut, and
  A.~Braeken.
\newblock Circuitree: {A} datalog reasoner in zero-knowledge.
\newblock {\em {IEEE} Access}, 10:21384--21396, 2022.
\newblock \href {https://doi.org/10.1109/ACCESS.2022.3153366}
  {\path{doi:10.1109/ACCESS.2022.3153366}}.

\bibitem{goldreich1994definitions}
O.~Goldreich and Y.~Oren.
\newblock Definitions and properties of zero-knowledge proof systems.
\newblock {\em Journal of Cryptology}, 7(1):1--32, 1994.

\bibitem{grassi2021poseidon}
L.~Grassi, D.~Khovratovich, C.~Rechberger, A.~Roy, and M.~Schofnegger.
\newblock Poseidon: A new hash function for zero-knowledge proof systems.
\newblock In {\em USENIX Security Symposium}, 2021.

\bibitem{gross2014topology}
T.~Gro{\ss}.
\newblock Efficient certification and zero-knowledge proofs of knowledge on
  infrastructure topology graphs.
\newblock In {\em Proceedings of the 6th Edition of the {ACM} Workshop on Cloud
  Computing Security ({CCSW})}, pages 69--80. {ACM}, 2014.
\newblock \href {https://doi.org/10.1145/2664168.2664175}
  {\path{doi:10.1145/2664168.2664175}}.

\bibitem{gross2015committed}
T.~Gro{\ss}.
\newblock Signatures and efficient proofs on committed graphs and
  {NP}-statements.
\newblock In {\em Financial Cryptography and Data Security ({FC})}, volume 8975
  of {\em Lecture Notes in Computer Science}, pages 293--314. Springer, 2015.
\newblock \href {https://doi.org/10.1007/978-3-662-47854-7\_18}
  {\path{doi:10.1007/978-3-662-47854-7\_18}}.

\bibitem{guo2024stabletoolbench}
Z.~Guo, S.~Cheng, H.~Wang, S.~Liang, Y.~Qin, P.~Li, Z.~Liu, M.~Sun, and Y.~Liu.
\newblock {StableToolBench}: Towards stable large-scale benchmarking on tool
  learning of large language models.
\newblock In {\em Findings of the Association for Computational Linguistics:
  ACL 2024}, pages 11143--11156, 2024.

\bibitem{hao2024scalable}
M.~Hao, H.~Chen, H.~Li, C.~Weng, Y.~Zhang, H.~Yang, and T.~Zhang.
\newblock Scalable zero-knowledge proofs for non-linear functions in machine
  learning.
\newblock In {\em 33rd USENIX Security Symposium (USENIX Security 24)}, pages
  3819--3836, 2024.

\bibitem{ACMCS:HeZYLZY26}
F.~He, T.~Zhu, D.~Ye, B.~Liu, W.~Zhou, and P.~S. Yu.
\newblock The emerged security and privacy of {LLM} agent: {A} survey with case
  studies.
\newblock {\em {ACM} Comput. Surv.}, 58(6):162:1--162:36, 2026.
\newblock \href {https://doi.org/10.1145/3773080} {\path{doi:10.1145/3773080}}.

\bibitem{huang2024planning}
S.~Huang, W.~Zhong, J.~Lu, Q.~Zhu, J.~Gao, W.~Liu, Y.~Hou, X.~Zeng, Y.~Wang,
  L.~Shang, X.~Jiang, R.~Xu, and Q.~Liu.
\newblock Planning, creation, usage: Benchmarking {LLMs} for comprehensive tool
  utilization in real-world complex scenarios.
\newblock In {\em Findings of the Association for Computational Linguistics:
  ACL 2024}, pages 4363--4400, 2024.

\bibitem{jing2025zkmcp}
G.~Jing and H.~Qi.
\newblock Zero-knowledge audit for {Internet of Agents}: Privacy-preserving
  communication verification with {Model Context Protocol}, 2025.
\newblock The system is named zk-MCP.
\newblock URL: \url{https://arxiv.org/abs/2512.14737}, \href
  {https://arxiv.org/abs/2512.14737} {\path{arXiv:2512.14737}}.

\bibitem{kate2010constant}
A.~Kate, G.~M. Zaverucha, and I.~Goldberg.
\newblock Constant-size commitments to polynomials and their applications.
\newblock In {\em ASIACRYPT}, 2010.

\bibitem{kaviani2026vega}
D.~Kaviani and S.~Setty.
\newblock {Vega}: Low-latency zero-knowledge proofs over existing credentials.
\newblock In {\em 2026 {IEEE} Symposium on Security and Privacy ({SP})}.
  {IEEE}, 2026.

\bibitem{kilian1992note}
J.~Kilian.
\newblock A note on efficient zero-knowledge proofs and arguments.
\newblock In {\em Proceedings of the twenty-fourth annual ACM symposium on
  Theory of computing}, pages 723--732, 1992.

\bibitem{kothapalli2024hypernova}
A.~Kothapalli and S.~Setty.
\newblock {HyperNova}: Recursive arguments for customizable constraint systems.
\newblock In {\em Advances in Cryptology -- {CRYPTO} 2024, Part X}, volume
  14929 of {\em Lecture Notes in Computer Science}, pages 345--379. Springer,
  2024.
\newblock \href {https://doi.org/10.1007/978-3-031-68403-6_11}
  {\path{doi:10.1007/978-3-031-68403-6_11}}.

\bibitem{kothapalli2022nova}
A.~Kothapalli, S.~Setty, and I.~Tzialla.
\newblock Nova: Recursive zero-knowledge arguments from folding schemes.
\newblock In {\em Advances in Cryptology -- CRYPTO 2022}, 2022.

\bibitem{lan2025ci_rl}
G.~Lan, H.~A. Inan, S.~Abdelnabi, J.~Kulkarni, L.~Wutschitz, R.~Shokri,
  C.~Brinton, and R.~Sim.
\newblock Contextual integrity in {LLM}s via reasoning and reinforcement
  learning.
\newblock In {\em Advances in Neural Information Processing Systems 38
  (NeurIPS)}, 2025.

\bibitem{laurie2013certificate}
B.~Laurie, A.~Langley, and E.~K{\"a}sper.
\newblock Certificate transparency.
\newblock RFC 6962, Internet Engineering Task Force, 2013.
\newblock \url{https://www.rfc-editor.org/rfc/rfc6962}.

\bibitem{layerzero2026akita}
{LayerZero Labs}.
\newblock {Akita PCS} implementation.
\newblock GitHub repository, 2026.
\newblock URL: \url{https://github.com/LayerZero-Labs/akita}.

\bibitem{lee2021dory}
J.~Lee.
\newblock {Dory}: Efficient, transparent arguments for generalised inner
  products and polynomial commitments.
\newblock In {\em Theory of Cryptography -- {TCC} 2021, Part II}, volume 13043
  of {\em Lecture Notes in Computer Science}, pages 1--34. Springer, 2021.
\newblock \href {https://doi.org/10.1007/978-3-030-90453-1_1}
  {\path{doi:10.1007/978-3-030-90453-1_1}}.

\bibitem{lee2024vcnn}
S.~Lee, H.~Ko, J.~Kim, and H.~Oh.
\newblock vcnn: Verifiable convolutional neural network based on zk-snarks.
\newblock {\em IEEE Transactions on Dependable and Secure Computing}, 2024.

\bibitem{li2025onetwothreecheck}
W.~Li, L.~Sun, Z.~Guan, X.~Zhou, and M.~Sap.
\newblock 1-2-3 check: Enhancing contextual privacy in {LLM} via multi-agent
  reasoning.
\newblock In {\em Proceedings of the First Workshop on {LLM} Security
  ({LLMSEC})}, pages 115--128, Vienna, Austria, 2025. Association for
  Computational Linguistics.
\newblock URL: \url{https://aclanthology.org/2025.llmsec-1.9/}.

\bibitem{liao2026verilora}
G.~Liao, T.~Wang, S.~Zhang, J.~Zhang, L.~Shi, and D.~Tao.
\newblock {VeriLoRA}: Fine-tuning large language models with verifiable
  security via zero-knowledge proofs.
\newblock In {\em Network and Distributed System Security Symposium (NDSS)},
  2026.
\newblock \href {https://doi.org/10.14722/ndss.2026.242361}
  {\path{doi:10.14722/ndss.2026.242361}}.

\bibitem{liu2021zkcnn}
T.~Liu, X.~Xie, and Y.~Zhang.
\newblock Zkcnn: Zero knowledge proofs for convolutional neural network
  predictions and accuracy.
\newblock In {\em Proceedings of the 2021 ACM SIGSAC Conference on Computer and
  Communications Security}, pages 2968--2985, 2021.

\bibitem{liu2024toolnet}
X.~Liu, Z.~Peng, X.~Yi, X.~Xie, L.~Xiang, Y.~Liu, and D.~Xu.
\newblock Toolnet: Connecting large language models with massive tools via tool
  graph.
\newblock {\em arXiv preprint arXiv:2403.00839}, 2024.

\bibitem{liu2024controlllm}
Z.~Liu, Z.~Lai, Z.~Gao, E.~Cui, Z.~Li, X.~Zhu, L.~Lu, Q.~Chen, Y.~Qiao, J.~Dai,
  et~al.
\newblock Controlllm: Augment language models with tools by searching on
  graphs.
\newblock In {\em European Conference on Computer Vision}, pages 89--105.
  Springer, 2024.

\bibitem{lu2024efficient}
T.~Lu, H.~Wang, W.~Qu, Z.~Wang, J.~He, T.~Tao, W.~Chen, and J.~Zhang.
\newblock An efficient and extensible zero-knowledge proof framework for neural
  networks.
\newblock {\em Cryptology ePrint Archive}, 2024.

\bibitem{maheri2025telesparse}
M.~Maheri, H.~Haddadi, and A.~Davidson.
\newblock {TeleSparse}: Practical privacy-preserving verification of deep
  neural networks.
\newblock {\em Proceedings on Privacy Enhancing Technologies},
  2025(4):861--880, 2025.

\bibitem{maheri2025zk}
M.~M. Maheri, S.~Cotterill, A.~Davidson, and H.~Haddadi.
\newblock {ZK-APEX}: Zero-knowledge approximate personalized unlearning with
  executable proofs.
\newblock In {\em Proceedings of the Ninth Conference on Machine Learning and
  Systems (MLSys)}, 2026.

\bibitem{mcnemar1947note}
Q.~McNemar.
\newblock Note on the sampling error of the difference between correlated
  proportions or percentages.
\newblock {\em Psychometrika}, 12(2):153--157, 1947.

\bibitem{melara2015coniks}
M.~S. Melara, A.~Blankstein, J.~Bonneau, E.~W. Felten, and M.~J. Freedman.
\newblock {CONIKS}: Bringing key transparency to end users.
\newblock In {\em 24th {USENIX} Security Symposium, {USENIX} Security 2015}.
  {USENIX} Association, 2015.

\bibitem{micali2000computationally}
S.~Micali.
\newblock Computationally sound proofs.
\newblock {\em SIAM Journal on Computing}, 30(4):1253--1298, 2000.

\bibitem{mireshghallah2023confaide}
N.~Mireshghallah, H.~Kim, X.~Zhou, Y.~Tsvetkov, M.~Sap, R.~Shokri, and Y.~Choi.
\newblock Can {LLM}s keep a secret? testing privacy implications of language
  models via contextual integrity theory.
\newblock In {\em The Twelfth International Conference on Learning
  Representations (ICLR)}, 2024.

\bibitem{mireshghallah2025cimemories}
N.~Mireshghallah, N.~Mangaokar, N.~Kokhlikyan, A.~Zharmagambetov, M.~Zaheer,
  S.~Mahloujifar, and K.~Chaudhuri.
\newblock {CIMemories}: A compositional benchmark for contextual integrity of
  persistent memory in {LLM}s.
\newblock {\em arXiv preprint arXiv:2511.14937}, 2025.
\newblock URL: \url{https://arxiv.org/abs/2511.14937}.

\bibitem{mo2025attractive}
K.~Mo, L.~Hu, Y.~Long, and Z.~Li.
\newblock Attractive metadata attack: Inducing {LLM} agents to invoke malicious
  tools.
\newblock In {\em The Thirty-ninth Annual Conference on Neural Information
  Processing Systems}, 2025.
\newblock URL: \url{https://openreview.net/forum?id=oLGtPYdRzU}.

\bibitem{nair2025proving}
V.~Nair, J.~Thaler, and M.~Zhu.
\newblock Proving cpu executions in small space.
\newblock {\em Cryptology ePrint Archive}, 2025.

\bibitem{ngong2025protecting}
I.~C. Ngong, S.~R. Kadhe, H.~Wang, K.~Murugesan, J.~D. Weisz, A.~Dhurandhar,
  and K.~N. Ramamurthy.
\newblock Protecting users from themselves: Safeguarding contextual privacy in
  interactions with conversational agents.
\newblock In {\em Findings of the Association for Computational Linguistics:
  {ACL} 2025}, pages 26196--26220, Vienna, Austria, 2025. Association for
  Computational Linguistics.
\newblock URL: \url{https://aclanthology.org/2025.findings-acl.1343/}, \href
  {https://doi.org/10.18653/v1/2025.findings-acl.1343}
  {\path{doi:10.18653/v1/2025.findings-acl.1343}}.

\bibitem{nguyen2026hachi}
N.~K. Nguyen, G.~O'Rourke, and J.~Zhang.
\newblock Hachi: Efficient lattice-based multilinear polynomial commitments
  over extension fields.
\newblock Cryptology ePrint Archive, Paper 2026/156, 2026.
\newblock URL: \url{https://eprint.iacr.org/2026/156}.

\bibitem{nissenbaum2004privacy}
H.~Nissenbaum.
\newblock Privacy as contextual integrity.
\newblock {\em Washington Law Review}, 79(1):119--158, 2004.
\newblock URL: \url{https://digitalcommons.law.uw.edu/wlr/vol79/iss1/10}.

\bibitem{pedersen1991non}
T.~P. Pedersen.
\newblock Non-interactive and information-theoretic secure verifiable secret
  sharing.
\newblock In {\em CRYPTO}, 1991.

\bibitem{FCSC:QDWCWYXW25}
C.~Qu, S.~Dai, X.~Wei, H.~Cai, S.~Wang, D.~Yin, J.~Xu, and J.~Wen.
\newblock Tool learning with large language models: a survey.
\newblock {\em Frontiers Comput. Sci.}, 19(8):198343, 2025.
\newblock URL: \url{https://doi.org/10.1007/s11704-024-40678-2}, \href
  {https://doi.org/10.1007/S11704-024-40678-2}
  {\path{doi:10.1007/S11704-024-40678-2}}.

\bibitem{USENIX:QSLLGCZ25}
W.~Qu, Y.~Sun, X.~Liu, T.~Lu, Y.~Guo, K.~Chen, and J.~Zhang.
\newblock zkgpt: An efficient non-interactive zero-knowledge proof framework
  for {LLM} inference.
\newblock In {\em 34th {USENIX} Security Symposium, {USENIX} Security 2025,
  Seattle, WA, USA, August 13-15, 2025}, pages 2045--2063. {USENIX}
  Association, 2025.
\newblock URL:
  \url{https://www.usenix.org/conference/usenixsecurity25/presentation/qu-zkgpt}.

\bibitem{setty2020spartan}
S.~Setty.
\newblock Spartan: Efficient and general-purpose zk{SNARK}s without trusted
  setup.
\newblock In {\em Advances in Cryptology -- CRYPTO 2020}, 2020.

\bibitem{setty2026twist}
S.~Setty, J.~Thaler, and M.~Zhu.
\newblock Twist and shout: Faster memory checking arguments via one-hot
  addressing and increments.
\newblock In {\em Advances in Cryptology -- {CRYPTO} 2026, Part IX}, volume
  16808 of {\em Lecture Notes in Computer Science}, pages 267--296. Springer,
  2026.
\newblock \href {https://doi.org/10.1007/978-3-032-35424-2_10}
  {\path{doi:10.1007/978-3-032-35424-2_10}}.

\bibitem{sfyrakis2020gsl}
I.~Sfyrakis and T.~Gro{\ss}.
\newblock {GSL}: A cryptographic library for the strong {RSA} graph signature
  scheme, 2020.
\newblock URL: \url{https://arxiv.org/abs/2005.12447}, \href
  {https://arxiv.org/abs/2005.12447} {\path{arXiv:2005.12447}}.

\bibitem{shao2024privacylens}
Y.~Shao, T.~Li, W.~Shi, Y.~Liu, and D.~Yang.
\newblock {PrivacyLens}: Evaluating privacy norm awareness of language models
  in action.
\newblock In {\em Advances in Neural Information Processing Systems 37
  (NeurIPS), Datasets and Benchmarks Track}, 2024.

\bibitem{shen2023hugginggpt}
Y.~Shen, K.~Song, X.~Tan, D.~Li, W.~Lu, and Y.~Zhuang.
\newblock Hugginggpt: Solving ai tasks with chatgpt and its friends in hugging
  face.
\newblock {\em Advances in Neural Information Processing Systems},
  36:38154--38180, 2023.

\bibitem{shen2024taskbench}
Y.~Shen, K.~Song, X.~Tan, W.~Zhang, K.~Ren, S.~Yuan, W.~Lu, D.~Li, and
  Y.~Zhuang.
\newblock Taskbench: Benchmarking large language models for task automation.
\newblock {\em Advances in Neural Information Processing Systems},
  37:4540--4574, 2024.

\bibitem{shi2025prompt}
J.~Shi, Z.~Yuan, G.~Tie, P.~Zhou, N.~Z. Gong, and L.~Sun.
\newblock Prompt injection attack to tool selection in {LLM} agents.
\newblock In {\em Network and Distributed System Security Symposium ({NDSS})}.
  The Internet Society, 2026.

\bibitem{NeurIPS:SCGNY23}
N.~Shinn, F.~Cassano, A.~Gopinath, K.~Narasimhan, and S.~Yao.
\newblock Reflexion: language agents with verbal reinforcement learning.
\newblock In A.~Oh, T.~Naumann, A.~Globerson, K.~Saenko, M.~Hardt, and
  S.~Levine, editors, {\em Advances in Neural Information Processing Systems
  36: Annual Conference on Neural Information Processing Systems 2023, NeurIPS
  2023, New Orleans, LA, USA, December 10 - 16, 2023}, 2023.

\bibitem{sun2024zkllm}
H.~Sun, J.~Li, and H.~Zhang.
\newblock zkllm: Zero knowledge proofs for large language models.
\newblock In {\em Proceedings of the 2024 on ACM SIGSAC Conference on Computer
  and Communications Security}, pages 4405--4419, 2024.

\bibitem{sun2023think}
J.~Sun, C.~Xu, L.~Tang, S.~Wang, C.~Lin, Y.~Gong, L.~M. Ni, H.-Y. Shum, and
  J.~Guo.
\newblock {Think-on-Graph}: Deep and responsible reasoning of large language
  model on knowledge graph.
\newblock In {\em The Twelfth International Conference on Learning
  Representations (ICLR)}, 2024.

\bibitem{tan2025founding}
G.~Tan, A.~Gasc{\'o}n, S.~Meiklejohn, M.~Raykova, X.~Wang, and N.~Luo.
\newblock Founding zero-knowledge proof of training on optimum vicinity.
\newblock In {\em Proceedings of the 2025 ACM SIGSAC Conference on Computer and
  Communications Security}, pages 1173--1187, 2025.

\bibitem{tan2020graphsignatures}
S.-Y. Tan, I.~Sfyrakis, and T.~Gro{\ss}.
\newblock A q-{SDH}-based graph signature scheme on full-domain messages with
  efficient protocols.
\newblock Cryptology ePrint Archive, Paper 2020/1403, 2020.
\newblock URL: \url{https://eprint.iacr.org/2020/1403}.

\bibitem{thaler2025sumcheck}
J.~Thaler.
\newblock Sum-check is all you need: An opinionated survey on fast provers in
  {SNARK} design.
\newblock Cryptology {ePrint} Archive, Paper 2025/2041, 2025.
\newblock \url{https://eprint.iacr.org/2025/2041}.

\bibitem{wang2026zkagent}
L.~Wang, H.~Lou, C.~Li, Y.~Yu, and Y.~Hu.
\newblock {zkAgent}: Verifiable {LLM} agent execution via one-shot transcript
  proofs.
\newblock Cryptology ePrint Archive, Paper 2026/199, 2026.
\newblock URL: \url{https://eprint.iacr.org/2026/199}.

\bibitem{wang2025defending}
Y.~Wang, S.~Chen, R.~Alkhudair, B.~Alomair, and D.~Wagner.
\newblock Defending against prompt injection with datafilter.
\newblock {\em arXiv preprint arXiv:2510.19207}, 2025.

\bibitem{weng2024proof}
J.~Weng, S.~Yao, Y.~Du, J.~Huang, J.~Weng, and C.~Wang.
\newblock Proof of unlearning: Definitions and instantiation.
\newblock {\em IEEE Transactions on Information Forensics and Security},
  19:3309--3323, 2024.

\bibitem{wu2025zkgraph}
H.~Wu, C.~Wei, Y.~Wang, L.~Lin, Y.~Leng, S.~He, M.~Zhao, H.~Wu, Y.~Yan, and
  A.~Zhou.
\newblock Zero-knowledge verifiable graph query evaluation via
  expansion-centric operator decomposition.
\newblock In {\em 42nd IEEE International Conference on Data Engineering
  (ICDE)}, pages 461--473, 2026.
\newblock The system is named ZKGraph.

\bibitem{wu2024can}
X.~Wu, Y.~Shen, C.~Shan, K.~Song, S.~Wang, B.~Zhang, J.~Feng, H.~Cheng,
  W.~Chen, Y.~Xiong, et~al.
\newblock Can graph learning improve planning in llm-based agents?
\newblock {\em Advances in Neural Information Processing Systems},
  37:5338--5383, 2024.

\bibitem{NeurIPS:YJWLYNP24}
J.~Yang, C.~E. Jimenez, A.~Wettig, K.~Lieret, S.~Yao, K.~Narasimhan, and
  O.~Press.
\newblock Swe-agent: Agent-computer interfaces enable automated software
  engineering.
\newblock In A.~Globersons, L.~Mackey, D.~Belgrave, A.~Fan, U.~Paquet, J.~M.
  Tomczak, and C.~Zhang, editors, {\em Advances in Neural Information
  Processing Systems 38: Annual Conference on Neural Information Processing
  Systems 2024, NeurIPS 2024, Vancouver, BC, Canada, December 10 - 15, 2024},
  2024.

\bibitem{zcash-halo2}
{Zcash}.
\newblock The halo2 book, 2022.
\newblock URL: \url{https://zcash.github.io/halo2/}.

\bibitem{zharmagambetov2025agentdam}
A.~Zharmagambetov, C.~Guo, I.~Evtimov, M.~Pavlova, R.~Salakhutdinov, and
  K.~Chaudhuri.
\newblock {AgentDAM}: Privacy leakage evaluation for autonomous web agents.
\newblock In {\em Advances in Neural Information Processing Systems 38
  (NeurIPS), Datasets and Benchmarks Track}, 2025.

\bibitem{zheng2026zksl}
Y.~Zheng, C.~Wei, X.~Qi, H.~Wu, Y.~Wu, L.~Lin, T.~Song, Y.~Yan, Y.~Yang,
  Z.~Zhang, C.~Jin, and A.~Zhou.
\newblock {ZKSL}: Verifiable and efficient split federated learning via
  asynchronous zero-knowledge proofs.
\newblock In {\em Network and Distributed System Security Symposium (NDSS)},
  2026.
\newblock \href {https://doi.org/10.14722/ndss.2026.242008}
  {\path{doi:10.14722/ndss.2026.242008}}.

\end{thebibliography}
\end{document}